\documentclass[review,a4paper,fleqn]{cas-sc}  

\usepackage[authoryear]{natbib}
\usepackage{float}
\usepackage{mathtools}
\usepackage{setspace}
\usepackage{lineno}
\usepackage{epstopdf}
\usepackage{lastpage} 
\AppendGraphicsExtensions{.tiff}

\usepackage{longtable}

\def\tsc#1{\csdef{#1}{\textsc{\lowercase{#1}}\xspace}}
\tsc{WGM}
\tsc{QE}
\tsc{EP}
\tsc{PMS}
\tsc{BEC}
\tsc{DE}

\newcolumntype{L}[1]{>{\raggedright\arraybackslash}p{#1}}
\newcolumntype{T}[1]{>{\raggedright\arraybackslash}m{#1}}
\newcolumntype{P}[1]{>{\centering\arraybackslash}p{#1}}
\newcolumntype{Q}[1]{>{\centering\arraybackslash}m{#1}}

\newcommand{\figref}[1]{Fig.~\ref{#1}}

\newcommand{\secref}[1]{Section~\ref{#1}}

\newcommand{\eqnref}[1]{Eq.~\eqref{#1}}

\newcommand{\Ci}{\ensuremath{C_i}}
\newcommand{\Ca}{\ensuremath{C_a}}
\newcommand{\Ta}{\ensuremath{T_{a}}}
\newcommand{\X}{\ensuremath{\chi}}
\newcommand{\Vcmax}{\ensuremath{V_{\mathrm{cmax}}}}
\newcommand{\Vcmaxst}{\ensuremath{V_{\mathrm{cmax25}}}}

\newcommand{\carbon}{CO$_2$}

\newcommand{\Gone}{\ensuremath{G_1}}
\newcommand{\Gnot}{\ensuremath{G_0}}
\newcommand{\Gveg}{\ensuremath{G_{\mathrm{veg}}}}
\newcommand{\Gsoil}{\ensuremath{G_{\mathrm{soil}}}}
\newcommand{\Gs}{\ensuremath{G_s}}
\newcommand{\GPPDT}{\ensuremath{\mathrm{GPP}_{\mathrm{DT}}}}
\newcommand{\GPPNT}{\ensuremath{\mathrm{GPP}_{\mathrm{NT}}}}

\newcommand{\Tc}{\ensuremath{T_{c}}}
\newcommand{\VPDl}{\ensuremath{\mathrm{VPD}_l}}
\newcommand{\Tsap}{\ensuremath{T_{\mathrm{sap}}}}

\newcommand{\TET}{\ensuremath{T:ET}}
\newcommand{\LAItrue}{\ensuremath{\mathrm{LAI}_{\mathrm{true}}}}
\newcommand{\Vcmaxleaf}{\ensuremath{V_{\mathrm{cmax25}}^{\mathrm{leaf}}}}
\newcommand{\Vcmaxeco}{\ensuremath{V_{\mathrm{cmax25}}^{\mathrm{eco}}}}
\newcommand{\gm}{\ensuremath{g_m}}
\newcommand{\Vunit}{\ensuremath{\mu\mathrm{mol}\,\mathrm{m}^{-2}\,\mathrm{s}^{-1}}}

\newcommand{\paren}[1]{\left( #1 \right)}

\newcommand{\degC}{\,^\circ\mathrm{C}}

\begin{document}
\let\WriteBookmarks\relax
\def\floatpagepagefraction{1}
\def\textpagefraction{.001}
\shorttitle{From Fluxes to Traits: estimating ecosystem-scale Vcmax25}
\shortauthors{J. Han et~al.}

\title [mode = title]{From Fluxes to Traits: Uncertainty-aware one-point estimation of ecosystem-scale maximum carboxylation rate}
\tnotemark[1]

\tnotetext[1]{}

\author[1]{Jisu Han}[orcid=0000-0003-1974-0706]
\cormark[1]
\ead{jh4147@columbia.edu}
\fnmark[1]

\author[1]{Weiwei Zhan}[orcid=0000-0002-6561-8042]
\ead{wz2483@columbia.edu}

\author[2]{Jiangong Liu}[orcid=0000-0002-4148-9522]
\ead{jiangongliu@hkust-gz.edu.cn}

\author[3, 4]{Youngryel Ryu}[orcid=0000-0001-6238-2479]
\ead{yryu@snu.ac.kr}

\author[5]{Francesco Giardina}[orcid=0000-0002-8359-809X]
\ead{fgiardina@ethz.ch}

\author[1,6]{Pierre Gentine}[orcid=0000-0002-0845-8345]
\ead{pg2328@columbia.edu}

\address[1]{Department of Earth and Environmental Engineering, Columbia University, New York, NY, United States of America}
\address[2]{Carbon Neutrality and Climate Change Thrust, Society Hub, The Hong Kong University of Science and Technology (Guangzhou), Guangzhou, China}
\address[3]{Department of Landscape Architecture and Rural Systems Engineering, Seoul National University, Seoul, South Korea}
\address[4]{SNU Energy Initiative, Seoul National University, Seoul, South Korea}
\address[5]{Institute for Atmospheric and Climate Science, Department of Environmental Systems Science, ETH Zurich, Zürich, Switzerland}

\address[6]{Center for Learning the Earth with Artificial Intelligence and Physics (LEAP), Columbia University, New York, NY, USA}

\cortext[cor1]{Corresponding author}


\maketitle
\doublespacing 

\section*{Abstract}
\begin{itemize}
    \item The maximum carboxylation rate (\Vcmax) is a key plant functional trait for modeling terrestrial carbon and water cycling. Eddy-covariance (EC) networks provide opportunities to estimate its spatiotemporal variability at ecosystem scale, but such estimates are sensitive to methodological uncertainties and measurement errors. 
    
    \item We propose an ensemble framework to estimate daily leaf- and ecosystem-level \Vcmaxst{} (standardized at $25\degC$) using the "one-point method". We tested out various modeling options associated with the cross-scale (leaf to ecosystem) application of the one-point method. \Vcmaxst{} estimates could be highly sensitive to model configurations. The proposed weighted ensemble framework provides a robust final estimate through local quality evaluation of individual ensemble estimates.
    
    \item We estimated 1328 site-years of \Vcmaxst{} across 135 EC sites. Ensemble one-point estimates reproduce patterns across plant functional types (PFTs) observed from the TRY database. Comparison with an optimality-based model (p-model) showed that the estimates can differ in both peak magnitude and seasonal dynamics, particularly under water stress. 
    
    \item Our results highlight the need to move beyond static, PFT-based global \Vcmax{} scaling toward harnessing dynamic, site-level trait estimates in land surface models. The proposed uncertainty-aware framework provides a parsimonious tool for process-based trait inversion, with potential extensions to other ecophysiological traits.

\end{itemize}

\section*{Keywords}
\noindent maximum carboxylation rate at $25\degC$ (\Vcmaxst), one-point method, ecosystem trait, eddy-covariance (EC) tower, uncertainty-aware

\newpage
\section{Introduction}
Land surface models have increasingly adopted mechanistic photosynthesis schemes to predict terrestrial carbon uptake, most commonly through the Farquhar--von Caemmerer--Berry (FvCB) model \citep{farquhar1980b} and its canopy-scale extensions \citep{depury1997, rogers2017}. Coupled with stomatal conductance modeling, this has substantially improved the representation of carbon, water, and energy fluxes, yet estimates of global photosynthesis remain highly uncertain \citep{anav2015, baldocchi2016, ryu2019}, especially in projections under future climate scenarios \citep{IPCC2023}. A major source of this uncertainty is the maximum Rubisco carboxylation rate, \Vcmax, a key leaf trait that defines Rubisco-limited photosynthetic capacity and is among the most sensitive parameters in terrestrial biosphere models \citep{Dietze2014}. Current global applications commonly scale \Vcmax{} using plant-functional-type relationships derived from meta-analyses of leaf-level measurements, often through its association with leaf nitrogen \citep{kattge2009}. However, \Vcmax{} exhibits large within-PFT variation and is strongly regulated by environmental conditions and nutrient limitation \citep{walker2014, peng2021, dong2020}. \citet{walker2017} showed that alternative global \Vcmax{} scaling schemes produce a wide range of simulated GPP, accounting for up to 65\% of the spread reported in a recent model intercomparison \citep{anav2015}, with PFT-based scaling performing particularly poorly in boreal and tropical forests. This highlights the need to move beyond traditional PFT-based approaches, calling for large-scale observational constraints on the spatiotemporal distribution of \Vcmax{} \citep{he2019, jiang2020}.

Eddy-covariance (EC) measurements provide direct, long-term observations of ecosystem-scale carbon and water fluxes, together with co-located environmental drivers \citep{baldocchi2014, baldocchi2024}. The rapid expansion of the global EC network therefore offers a promising observational basis for large-scale, process-based inference of \Vcmax{}. A common approach is model inversion, in which \Vcmax{} is calibrated to achieve optimal agreement between model predictions and observed fluxes \citep{bonan2012, zheng2017, dutta2019}. However, inversion based on land surface models remains challenging due to the high dimensionality of the parameter space and the coupling of multiple processes operating across timescales, from rapid stomatal responses to slow soil carbon dynamics, leading to the inherent equifinality problem \citep{fang2026}. In addition, LSM-based inversion is constrained by the prescribed representation of \Vcmax{} dynamics. \Vcmax{} is known to respond to environmental drivers such as temperature \citep{kumarathunge2019}, \carbon{} \citep{kelly2016}, and soil moisture \citep{zhou2014}, as well as phenological (e.g., length of photoperiod) changes \citep{bauerle2012}. Such responses are not always included in LSMs, or, when accounted for, are implemented as simplified empirical forms that may differ from the true response \citep{rogers2017}. To improve our understanding of global \Vcmax{} dynamics, there is a need for a more direct, yet still process-based, inference framework that can be applied consistently across large-scale observations.

A parsimonious alternative is the one-point method proposed by \citet{deKauwe2015b}, which estimates \Vcmax{} from leaf gas-exchange measurements under light-saturated conditions. By combining measurements of \carbon{} assimilation and stomatal conductance, the method infers intercellular \carbon{} concentration and inverts \Vcmax{} from the Rubisco-limited FvCB model. Compared to labor-intensive $A-C_i$ curve measurements, the one-point method provides \Vcmax{} estimate from each steady-state leaf-gas exchange measurements, and can also be used retrospectively for existing datasets. The approach typically assumes daytime respiration as a fixed fraction of \Vcmax{} and is therefore sensitive to the representation of respiration and potential co-limitation by RuBP regeneration \citep{burnett2019, deKauwe2015b, conte2026}. Nevertheless, it provides a fast and effective framework for post hoc estimation of \Vcmax{} and for capturing its first-order temporal dynamics. Combining the one-point inversion logic with a big-leaf representation provides a practical pathway to infer spatially integrated, ecosystem-level photosynthetic capacity from EC observations.

However, several challenges arise when applying the one-point method to ecosystem-scale measurements. Importantly, such cross-scale implementation of a leaf-scale method requires consideration of multi-fold scaling effects \citep{anderson2003}. As the spatial scale increases, multiple physical processes associated with both vegetated and non-vegetated components influence the measured fluxes, obscuring the direct physiological responses observed at the leaf scale \citep{jarvis1986, knauer2017, knauer2018}. A well-known challenge is the partitioning of transpirational and non-transpirational water fluxes, commonly referred to as ET partitioning \citep{stoy2019}, which is critical for accurately representing vegetation stomatal conductance. Ecosystem-scale conductance is typically derived as ecosystem conductance (\Gs) from the inverted Penman-Monteith equation \citep{penman1948, monteith1965}. However, the latent and sensible heat fluxes used in this calculation include contributions from both soil and vegetation, such that \Gs{} represents the sum of vegetation (\Gveg) and soil (\Gsoil) conductance. Partitioning of \Gveg{} and \Gsoil{} is therefore required for accurate inference of \Ci{}; otherwise, using \Gs{} directly leads to systematic overestimation of \Vcmax{}. A similar issue arises in estimating gross primary production (GPP), which must be partitioned from net ecosystem exchange (NEE) into GPP and ecosystem respiration ($R_{eco}$). Both ET and NEE partitioning involve considerable uncertainties \citep{anderson2017, nelson2020, desai2008, wehr2016}, and these methodological uncertainties propagate throughout the ecosystem-scale one-point \Vcmax{} estimation framework.

Moreover, turbulent fluxes measurements from EC towers suffer from lack of energy-balance conservation. Surface energy balance (SEB) closure refers to that at the earth's surface, the available energy---defined as net radiation minus ground heat flux--should equal the sum of turbulent heat fluxes (sensible and latent heat). In practice, however, available energy is often larger than the measured turbulent fluxes, resulting in a residual term and incomplete SEB closure. SEB non-closure has been a long-standing problem for EC network community \citep{foken2008, stoy2013, cui2019, mauder2020}. Large efforts have been made in reducing  measurement errors via improvements in instruments and post-processing techniques, but still the remaining imbalance can be considerable \citep{mauder2024}. The causes of this imbalance include neglected energy storage terms \citep{reed2018, haverd2007, lindroth2010}, and unresolved non-turbulent transport (large-scale secondary circulations or mean flow advection) \citep{foken2006, mauder2010, wanner2024} that leads to systematic underestimation of turbulent fluxes in EC measurements. The implications of SEB non-closure also depend on the temporal scale of the correction, because energy storage term can exhibit temporal lags and thereby amplify SEB residuals at subdaily timescales \citep{reed2018}. \citet{knauer2018} reported that uncertainty from different methods of enforcing SEB closure at subdaily timescales propagates to the measure of intrinsic water use efficiency (i.e., \Gone, stomatal slope paramter), and that unaccounted storage terms and their lagged effect may overcorrect half-hourly fluxes, especially during midday. This result suggests that, if the information is not readily available to quantify the unresolved terms in the SEB, the best baseline practice might be 'not' enforcing SEB closure for the subdaily flux measurements.

Beyond method-specific measurement errors and uncertainties in EC data, extending the one-point method to ecosystem scale introduces conceptual differences between leaf- and ecosystem-scale measurements. One key challenge is estimating the ‘effective’ canopy temperature (\Tc) of a big-leaf canopy, which is required to represent temperature-dependent biochemical processes in photosynthetic models. Since direct measurements of \Tc{} (e.g., from thermal or infrared observations) are not typically available from flux tower networks, air temperature (\Ta{}) is commonly used as a proxy, implicitly assuming canopy poikilothermy (i.e., canopy temperature varies in close equilibrium with \Ta{}, \citep{blonder2018}). While poikilothermy may occur in certain ecosystems \citep{drake2020}, \Tc{} can substantially deviate from \Ta{} and their difference largely varies across ecosystems \citep{guo2023}. Moreover, canopy thermoregulation can vary within the vertical structure of the canopy \citep{miller2021, garen2023}, further complicating the representation of an effective \Tc{} of a big-leaf. It remains unclear to what extent uncertainty in \Tc{} estimation affects model outputs or whether the poikilothermy assumption is appropriate for biochemical trait estimation under a big-leaf framework. Additionally, defining Rubisco-limited photosynthesis at the ecosystem scale poses a challenge. Unlike leaf-scale gas-exchange experiments, where the Rubisco- or RuBP-limited regime can be controlled through incident light, ecosystem-scale observations require identifying and filtering light-limited conditions from EC data. Previous studies have often relied on empirical filtering, such as restricting analyses to midday periods with high incoming shortwave radiation \citep{gourlezdelamotte2020, fu2022a}. However, a more systematic approach is needed to define canopy-scale light saturation, as the one-point method is sensitive to assertion on RuBP saturation \citep{burnett2019}.

Here, we propose a generalized ensemble one-point framework that explicitly accounts for multiple sources of uncertainty in ecosystem-scale \Vcmax{} inference, including scaling effects and associated methodological choices. The framework integrates alternative representations of key processes to generate a weighted ensemble time series of both leaf- and ecosystem-level \Vcmaxst{} from EC measurements. It additionally provides estimates of complementary ecophysiological variables at daily resolution as byproducts, including ET partitioning and the \Ci{}/\Ca{} ratio (\X). The objectives of this study are to (i) develop an ensemble framework for EC-based \Vcmax{} inference that quantifies associated methodological uncertainty, (ii) systematically evaluate the performance of one-point \Vcmax{} estimation under different methodological configurations, and (iii) quantify the relative importance of individual methodological choices and their interactions in contributing to uncertainty in ecosystem-scale estimates.

\section{Materials and Methods}
\subsection{Eddy covariance measurements and auxiliary dataset}
The eddy covariance (EC) technique offers direct measurements of ecosystem-scale carbon, water, and energy fluxes as a response to environmental and biological forcings. Over the past two decades, the growing global network of EC towers has become a well-established tool for providing continuous measurements of gas exchange at the site level \citep{baldocchi2024}. In this work, we collected EC observations from five datasets (FLUXNET2015 \citep{pastorello2020}, Ameriflux FLUXNET \citep{baldocchi2024}, Ameriflux BASE \citep{chu2023}, ICOS \citep{rebmann2018}, and OzFlux \citep{beringer2022}). We selected C3 plant-dominated sites and excluded croplands to avoid any irrigation effects. In addition to the fluxes, climatological information and soil moisture content (SWC) were extracted from these datasets. If the in-situ SWC was missing or of low quality, simulated SWC from three different bucket-type models was used instead \citep{stocker2018} (see Supporting Information S1.3 for the details on SWC data selection). We collected canopy height ($h_c$) and measurement height ($h_m$) from BADM data for estimating ecosystem conductance.

Leaf area index (LAI) was obtained from the MODIS LAI product (MCD15A3H), which is provided at a 4-day temporal resolution with a 500 m spatial resolution. LAI was denoised at its original temporal resolution and downscaled into daily resolution by linearly interpolating seven-composite (i.e. 28 days) moving window average. Sites with poor quality LAI were omitted from the analysis (see Section S1.1 for the details). We also used emissivity product (MOD21C2) and vegetation fraction ($f_{plant}$, MOD44B) from MODIS satellite data. MODIS provide 8-day $0.05^\circ$ ($\approx 5,\mathrm{km}$) land surface emissivity and annual 250m $f_{plant}$. Emissivity was linearly interpolated to daily scale, and we used mean annual $f_{plant}$ to calculate the plant-level LAI (\LAItrue) from the landscape-level LAI from MODIS; \LAItrue=LAI/$f_{plant}$.

After filtering out sites with insufficient information for this analysis, we selected 135 sites across the globe. All sites were preprocessed with standardized data screening and quality control. Throughout the analysis, we focused on daytime observations during the growing season. Daytime was defined as hours between 5 AM and 20 PM local standard time that satisfy $SW_{in} \geq 20~\mathrm{W,m^{-2}}$. The growing season (GS) was defined using a comprehensive site-specific GPP-based GS detection algorithm (see Section S1.2). From this algorithm, we obtained peak-GS (i.e., phenological summer) and prepeak/postpeak-GS (i.e., phenological spring/fall) periods for each growing season.

We additionally processed the SAPFLUXNET database \citep{poyatos2021} to obtain daily stand-level transpiration (\Tsap), upscaled from sub-daily sap flow measurements. The upscaling procedure followed \citep{nelson2020} but focused on the daytime sap flow. We used \Tsap{} from five forest sites with sufficient temporal overlap with the EC dataset and used these data to validate the weighted ensemble mean transpiration product derived from the present method. For detailed upscaling procedure and validation results, see Section S1.10.

\begin{figure}[h!]
    \centering
    \includegraphics[width=1\linewidth]{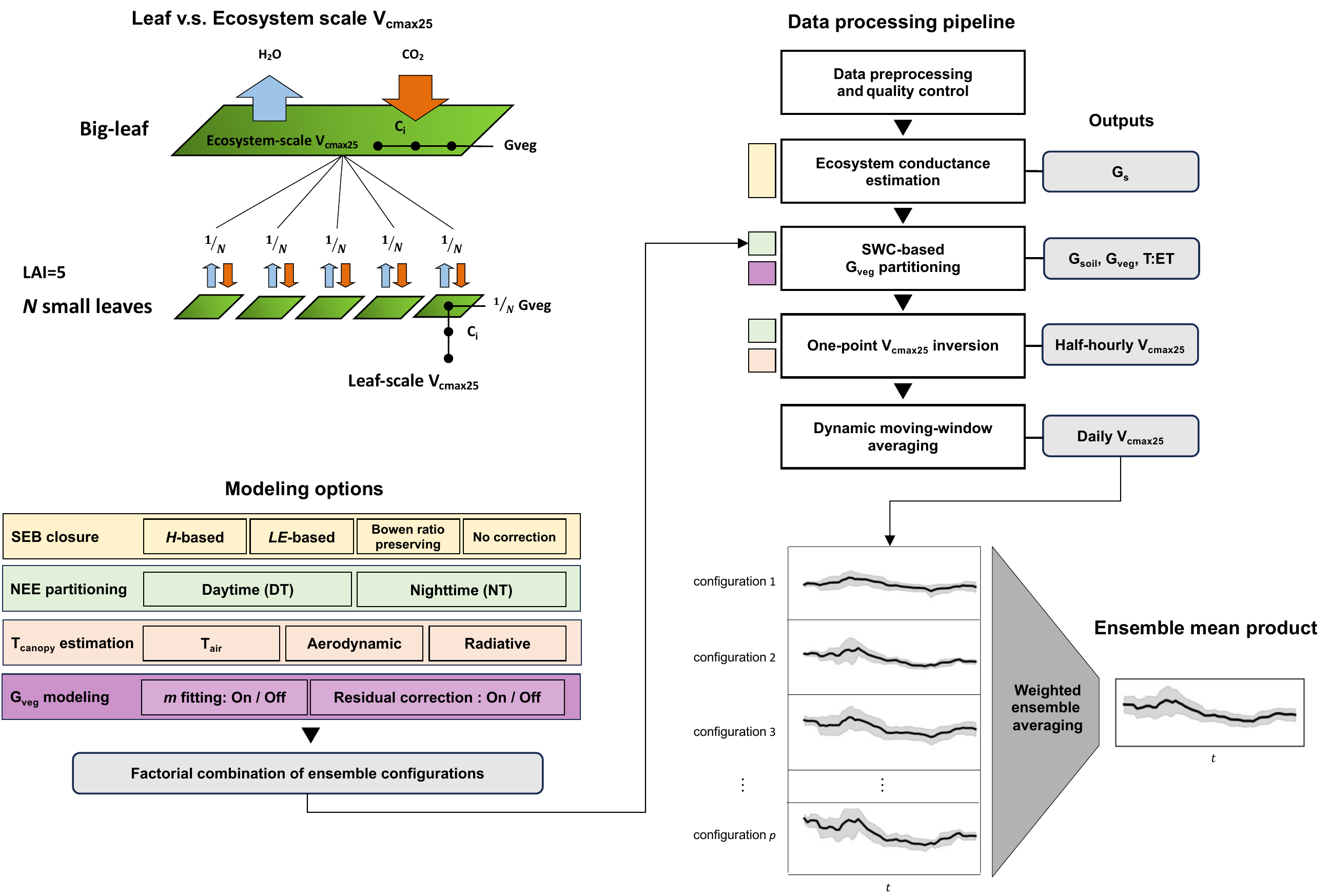}
    \caption{Schematic of the ensemble framework for leaf- and ecosystem-scale \Vcmaxst{} estimation using the one-point method. (Top left) Conceptual scaling in the one-point method linking ecosystem- and leaf-scale \Vcmaxst. Ecosystem-scale \Vcmaxst{} is retrieved by estimating leaf-intercellular \carbon{} concentration (\Ci) from bulk vegetation conductance (\Gveg) under the big-leaf assumption, using observed ecosystem carbon and water fluxes. When it scales down to the leaf-level, \Gveg{} and the scalar fluxes are normalized by leaf area index (LAI), yielding the same \Ci{} as in the big-leaf approach. Consequently, leaf-scale \Vcmaxst scales linearly to the ecosystem-scale by LAI. See 2.2 for the details. (Top right) Pipeline for the one-point estimation of daily \Vcmaxst{} using eddy covariance (EC) measurements. Ecosystem conductance (\Gs) is first partitioned into \Gveg{} and soil conductance ($G_{soil}$). The one-point method is then applied to derive half-hourly \Vcmaxst{}  which is subsequently aggregated to daily \Vcmaxst{} using dynamic moving-window averaging. Colored boxes denote the alternative modeling configurations considered at each step of the framework. (Bottom left) Ensemble configuration options. Alternative modeling choices for surface energy balance closure, NEE partitioning, canopy temperature ($T_{c}$) estimation, and \Gveg{} modeling are factorially combined to generate up to 96 ensemble configurations. (Bottom right) Half-hourly estimates from all ensemble configurations are weighted-averaged to produce the final daily \Vcmaxst{} product and associated uncertainty.
}
    \label{fig:schematic_ensemble_Vcmax}
\end{figure}

\subsection{One-point \Vcmaxst{} retrieval in daily resolution}

\subsubsection*{One-point method}
We calculated half-hourly \Vcmaxst{} at leaf- and ecosystem-level using the ‘one-point method’ \citep{dekauwe2016}. The one-point method assumes that when the ecosystem is at saturated irradiance, photosynthesis is Rubisco-limited \citep{rogers2000, wilson2000}, and \Vcmax{} can be directly inverted from the FvCB C3 photosynthesis model for the Rubisco-limited condition, provided that leaf intercellular \carbon{} concentration is accurately inferred from observations of carbon and water fluxes. The FvCB model for Rubisco carboxylation-limited photosynthesis reads:
\begin{equation}
    A_n=\Vcmax  \frac{(C_i-\Gamma^*)}{(C_i+K_c (1+O_i/K_o))}-R_d \label{eq:Rubisco-limited_An}
\end{equation}
where $C_i$ (umol/mol) and $O_i$ (mmol/mol) are leaf intercellular \carbon{} and $O_2$ concentrations at ecosystem scale, respectively, $\Gamma^*$ (umol/mol) is the \carbon\ compensation point, $K_c$ (umol/mol) and $K_o$ (mmol/mol) are the Michaelis–Menten constants for \carbon{} and $O_2$, respectively, and $R_d$ (umol/mol) is daytime respiration. At ecosystem scale, atmospheric $O_2$ concentration is nearly spatiotemporally uniform. Thus, we simplify \eqnref{eq:Rubisco-limited_An} by neglecting the oxygen dependence in the denominator, which is consistent with common practice in large-scale applications \citep{bonan2011, rogers2017}. 

The one-point method is applied to EC measurements using the big-leaf canopy model, but we start by scaling the ecosystem-scale fluxes and vegetation traits to their leaf-level counterparts (\figref{fig:schematic_ensemble_Vcmax}). This is to maintain conceptual consistency with the original one-point method, which is designed for leaf gas-exchange measurements. The big-leaf is segmented into $N$ equal smaller leaves in parallel, where $N$ equals \LAItrue. This is conceptually equivalent to vertically segmented $N$ identical leaves (because \Vcmax{} is per unit area), but with a uniform vertical profile of fluxes and environmental variables (e.g., incident light, humidity, wind velocity). Given that we can estimate the stomatal conductance of the vegetation (\Gveg) from EC measurements (which is a non-trivial problem; see \secref{sec:Gveg_partitioning} for methods), then $C_i$ can be directly estimated from the Fickian diffusion model:
\begin{align}
    C_i &= C_a - \frac{\mathrm{GPP/LAI}}{1.6 (\Gveg/LAI)} \\        
        &= C_a - \frac{\mathrm{GPP}}{1.6 \Gveg}\label{eq:Fickian_Ci}
\end{align}
Here, GPP and \Gveg{} are scaled by LAI to obtain leaf-scale carbon flux and conductance, but the scaling effect cancels out in the second term on the right-hand side. In other words, $C_i$ estimated from the big-leaf model at ecosystem scale and leaf scale is identical. We applied the one-point method at leaf scale and upscaled the leaf-level \Vcmaxst{} to ecosystem scale by multiplying by LAI. Although we used leaf-to-ecosystem scaling for conceptual consistency, the reverse scaling (from ecosystem to leaf) would yield the same result.

The physiological parameters used in \eqnref{eq:Rubisco-limited_An} are modeled as follows: all parameters, \Vcmax, $\Gamma^*$, $K_c$, and $R_d$, have temperature dependence as a response to photosynthetic enzyme activity. The temperature response is described by the Arrhenius function. The temperature response function for parameter $X$ standardized at $25\degC$, $f_X (T_c)$, is
\begin{equation}
    f_X(T_c)=\exp \left[ \frac{\Delta H_{a,X}}{T_0 R}\left( 1- \frac{T_0}{T_c} \right) \right].\label{eq:Arrhenius_f}
\end{equation}
In \eqnref{eq:Arrhenius_f}, $T_c$ (K) is canopy temperature, $\Delta H_{a,X}$ (J/mol) is the activation energy of $X$, $T_0=298.15$ K, and $R$ (8.314 J K$^{-1}$ mol$^{-1}$) is the universal gas constant. The parameter at temperature $T$ is obtained as:
\begin{equation}
    X(T)=X_{25} f_X (T).
\end{equation}
For \Vcmax, a temperature inhibition function $f_H (T_c)$ is additionally multiplied to represent its peaked response:
\begin{equation}
    f_H(T_c) = \frac{1+\exp\left(\frac{298.15\Delta S-\Delta H_{d}}{298.15R}\right)}
    {1+\exp\left(\frac{T_c\Delta S-\Delta H_{d}}{T_c R}\right)},\label{eq:temperature_inhibition_func}
\end{equation}
where $\Delta S$ (J K$^{-1}$ mol$^{-1}$) is the entropy factor of \Vcmax{} and $\Delta H_d$ (J/mol) is the deactivation energy of \Vcmax. In turn, \Vcmax{} is standardized at $25\degC$ as $\Vcmaxst = \Vcmax / (f_{\Vcmax}(T_c) f_H (T_c)).$
We use literature values for $\Gamma_{25}^*$, $K_{c25}$, $\Delta H_a$, $\Delta H_d$, and $\Delta S$ \citep{bernacchi2001, bernacchi2003, kattge2007}. The parameter values are summarized in Table S6 (Supporting Information) Finally, we use the common assumption that $R_{d25}=0.015\Vcmaxst$ \citep{collatz1991, bonan2019}, and plugging in \eqnref{eq:Fickian_Ci} and the temperature response functions with rearrangement yields the leaf-level \Vcmaxst:
\begin{equation}
    \Vcmaxst
    =
    \frac{\mathrm{GPP}/\mathrm{LAI}}
        {
        \left(
        \frac{
        C_a - \dfrac{\mathrm{GPP}}{1.6\,\Gveg} - \Gamma_{25}^{*} f_{\Gamma^{*}}
        }{
        C_a - \dfrac{\mathrm{GPP}}{1.6\,\Gveg} + K_{c25} f_{K_c}
        }
        \right)
        f_{V_{c\max}} f_H
        - 0.015 f_{R_d}
        }\label{eq:final_onepoint_Vcmax}
\end{equation}

It should be noted that the method assumes infinite mesophyll conductance (\gm), i.e., the \carbon{} concentration at the chloroplast satisfies $C_c \approx \Ci$. However, laboratory studies have reported that \gm{} is finite, can respond rapidly to environmental variables, and thus can substantially limit \carbon{} diffusion from intercellular airspace to leaf cells \citep{flexas2008, flexas2012}. Therefore, \Vcmax{} calculated here represents an ‘apparent’ carboxylation capacity, with observed changes potentially reflecting the combined effects of true biochemical changes and variations in \gm.

\subsubsection*{Data filtering}
After retrieving \Vcmaxst{} from \eqnref{eq:final_onepoint_Vcmax}, we applied a multi-step filtering procedure to ensure physically meaningful estimates. First, data points were removed when the \Ci{} was lower than the \carbon{} compensation point \(\Gamma^*\), indicating unphysical conditions arising from unreliable \Gveg{} partitioning or noisy measurements. Second, only observations under light-saturated conditions, as defined in Section 2.5, were retained to ensure the validity of the Rubisco-limited Farquhar photosynthesis model. Then, we calculated the $C_i$ to $C_a$ ratio (=\X) and imposed a physical constraint based on global leaf-level isotopic measurements \citep{wang2017}. Data points falling outside the range of 0.4--0.95 were removed. Finally, extreme values were excluded by removing the top 1st percentile of the remaining \Vcmaxst.

\subsubsection*{Scaling one-point method: from leaf measurements to EC data}
Two key considerations arise when extending the leaf-level formulation of \eqnref{eq:Rubisco-limited_An} to EC measurements. First, the light-saturated regime (Rubisco-limited) must be defined at the ecosystem scale. In leaf gas exchange measurements, light saturation is ensured by imposing high photosynthetically active radiation \citep{dekauwe2016}. In contrast, for EC data, these conditions are identified from periods when the bulk ecosystem response, represented under a big-leaf assumption, approaches photosynthetic saturation. To identify such conditions, we determine a weekly \(SW_{\text{in}}\) threshold, above which observations are considered light-saturated. This threshold is derived from the maximum photosynthetic assimilation rate (\(A_{\max}\)) estimated by fitting a rectangular hyperbolic light-response curve. Further details are provided in the Section S1.6.

Second, estimation of canopy temperature (\Tc{}) is required as key physiological parameters in the FvCB model are strongly temperature dependent. In practice, leaf poikilothermy \(i.e., \Tc = \Ta\) is often assumed due to the limited availability of direct \Tc{} measurements. Flux tower observations provide air temperature (\Ta{}) at the measurement height, typically located 0.5--1~\(h_c\) above the canopy. However, the actual canopy surface temperature can deviate substantially from \Ta{}, typically by \(\pm 5~\degC\) or more \citep{drake2020, still2022, marchin2023, posch2024, gauthey2024, lian2026} where different thermoregulation behaviors could exist for upper and lower canopies \citep{garen2023, miller2021}. Thus, it is needed to model 'effective' \Tc{} that represents the thermal status of the canopy as a bulk. Failure to model \Tc{} can introduce significant uncertainty in \Vcmaxst{} retrieval, from both \Vcmax{} estimation process and the standardization step. To account for this uncertainty, we considered three \Tc{} modeling approaches, as described in \secref{sec:model_config} and Section S1.9.

\subsubsection*{Daily aggregation of \Vcmaxst}
\Vcmaxst{} is known to acclimate on seasonal timescales \citep{wang2004, wang2008, jin2012, jiang2020}, while also exhibiting responses to shorter-term environmental forcing such as soil water stress \citep{zhou2013, wang2018, kelly2016}. In this study, we hypothesized that \Vcmaxst{} responds rapidly to change in soil water stress, adjusting without a detectable lag to changes in plant water status. We also neglect possible subdaily variations in plant water stress and \Vcmaxst{}. Under these assumptions, \Vcmaxst{} is considered to be invariant at subdaily timescales. Following this, the half-hourly estimates were aggregated into daily scale.

Daily \Vcmaxst{} was obtained by applying a centered moving-window average to the filtered half-hourly estimates for each ensemble member. The window size was allowed to vary dynamically between 1 and 7 days based on the temporal evolution of SWC. Specifically, the window size was defined as the maximum number of consecutive days over which the change in SWC bin (see \secref{sec:Gveg_partitioning} regarding SWC binning) remained less than one, subject to an upper limit of seven days (See Fig. S10 for a visualized example of US-MMS).

\subsection{Partitioning vegetation and soil conductance from ecosystem conductance}\label{sec:Gveg_partitioning}
For the one-point method, vegetation conductance (\Gveg) is needed to infer intercellular \carbon\ concentration, \Ci. To do this, we first calculated ecosystem conductance (\Gs) using the inverted Penman-Monteith equation \citep{penman1948, monteith1965}, which reads:
\begin{equation}
    G_s=\frac{\gamma G_a LE}{\Delta (R_{net}-G)+\rho c_p G_a VPD_a-(\Delta+\gamma)LE} \label{eq:inverse_PM}
\end{equation}
where $\gamma$ is the psychrometric constant (kPa/K), $G_a$ is the aerodynamic conductance (m/s), $\Delta$ is the slope of the saturation vapor pressure curve (kPa/K), $\rho$ is air density (kg/$\mathrm{m}^3$), $c_p$ is specific heat capacity of air at constant pressure (J/kg K), $VPD_a$ is the atmospheric vapor pressure deficit defined as the difference between saturated vapor pressure at ambient temperature and actual vapor pressure (kPa). Aerodynamic conductance for scalar ($G_a$) is calculated using Monin-Obukhov similarity theory (MOST) with stability correction (see Section S1.7 for the full equations). 

The Penman-Monteith equation is derived assuming a closed SEB, which is often violated in the turbulent flux measurements. To resolve this issue, (1) we first replace the \( R_{net}-G \) term in the denominator with \( LE+H \). This modification is identical to using the observed sensible heat flux $H$ for the first-order approximation of surface temperature, instead of inference $H$ from SEB equation (i.e., \( H=R_{net}-G - LE\)). (2) We applied four different SEB closure methods on turbulent heeat fluxes (including no-correction; using raw $H$ and $LE$) to assert SEB closure. Detailed method on the SEB closure is described in \secref{sec:model_config} and Section S1.9.

\Gs{} represents the conductance that controls the water vapor flux through plant stomata (transpiration) and from non-stomatal surfaces (evaporation) at the ecosystem scale. Evapotranspiration measured from the flux tower can be expressed as
\begin{equation}
    ET=E_{soil}+E_{canopy}+T
\end{equation}

where $E_{soil}$ and $E_{canopy}$ are soil and canopy interception evaporation, respectively, and $T$ represents transpiration. $E_{canopy}$ from wet canopies can return approximately 15–30\% or more of annual precipitation back to the atmosphere \citep{crockford2000}. In this study, we excluded data during precipitation events and for 12 hours following rainfall events, thereby allowing ET to be approximated as:
\begin{equation}
    ET=E_{soil}+T.
\end{equation}
From this, we conceptualize that ecosystem conductance (\Gs) is composed of soil (\Gsoil) and vegetation (\Gveg) components:
\begin{equation}
    G_s=\Gsoil+\Gveg.
\end{equation}
We adopted the approach of \cite{lin2018} to model ecosystem conductance consistent with existing stomatal conductance models. They used a simplified form that bridges \cite{leuning1995} and \cite{medlyn2011}, which is 
\begin{equation}
    G_s=G_0+G_1 \frac{GPP}{\VPDl^m } \label{eq:Gveg_partitioning}
\end{equation}
where the exponent of \VPDl{} ($m$) can vary between 0.5 (Medlyn model) and 1 (Leuning model). Since soil evaporation should be independent of biochemical signals from vegetation, we refer the abiotic term (i.e., constant) as \Gsoil{} and the biotic term (i.e., term with GPP) as \Gveg. Note that leaf-level VPD (\VPDl) is used instead of VPD measured at the tower level, adopted from \cite{lin2018} where they show \VPDl{} more effectively captures \Gs{} dynamics. Ecosystem-scale \VPDl{} is defined as \( \VPDl=\gamma LE/\rho c_p G_s\). The presented framework is linked to ET partitioning as follows:
\begin{align}
    T &= ET\,\frac{\Gveg}{\Gs}, \\
    E &= ET\,\frac{\Gsoil}{\Gs} \label{eq:ET_partitioning}
\end{align}

It is well documented that both the soil conductance (\Gsoil$\approx$\Gnot) and the stomatal slope parameter (\Gone) are sensitive to the soil/plant water status, respectively (for \Gnot, see \cite{or2013, lin2018, li2019}; for \Gone, see \cite{zhou2013, zhou2014, zhou2016, drake2018}). To assess this dependency, we group the data into six quantile-based bins based on SWC. Within each SWC bin, we determine the parameters of \eqnref{eq:Gveg_partitioning} by curve fitting \eqnref{eq:Gveg_partitioning} to \Gs, GPP and \VPDl. We allow the $m$ parameter to be either fitted or fixed at 0.5 (as in the Medlyn model); this choice is included as a configurable option within the ensemble modeling framework. See Section S1.8 and S1.9 for more details.

\subsection{Ensemble model configuration options}\label{sec:model_config}
Throughout the one-point \Vcmaxst{} estimation pipeline, several methodological choices must be made at different stages of the workflow. Rather than adopting a single, fixed configuration, we systematically explored these choices by factorially combining available modeling options to construct an ensemble of configurations. Each unique combination defines an ensemble member, allowing us to explicitly account for structural and methodological uncertainty in the estimation process. In this section, we summarize the four major methodological categories considered in the ensemble construction, along with the corresponding modeling options within each category. Detailed formulations are provided in Section S1.9. Here, we summarize the methodological categories and their options as shown in \figref{fig:schematic_ensemble_Vcmax}.

\begin{itemize}
    \item Surface energy balance (SEB) correction: Four options for allocating the daily SEB residual to $H$ and $LE$: $H$-based correction, $LE$-based correction, Bowen-ratio-preserving correction, and no correction.
    \item NEE partitioning: Two algorithms for partitioning NEE into gross primary production (GPP) and ecosystem respiration ($R_{eco}$): daytime (DT) and nighttime (NT) partitioning.
    \item \Tc{} estimation: Three options: assuming \Tc{} equals \Ta{} (poikilothermy), aerodynamic estimation, and radiative estimation.
    \item \Gveg{} modeling: Four combinations of two binary choices: allowing the VPD factor $m$ to vary among SWC bins or holding it fixed, and applying or omitting daily residual correction for \Gveg{} partitioning.
\end{itemize}

All modeling options are factorially combined across the four categories, resulting in up to 96 ensemble configurations.

\subsection{Weighted ensemble averaging}
Throughout the \Vcmaxst{} estimation workflow, multiple sources of methodological and observational uncertainty were explicitly considered, including alternative model configurations and parameter assumptions, resulting in up to 96 ensemble members. Daily \Vcmaxst{} was evaluated independently for each ensemble member, and a weighted ensemble averaging approach was then applied to derive the final daily \Vcmaxst{} product. The same weighting framework was subsequently used to aggregate associated byproducts from the ET partitioning, including vegetation transpiration ($T$), soil evaporation ($E$), and their intermediate components (\Gveg{} and \Gsoil{}).

We propose a statistical metric to evaluate the quality of daily \Vcmaxst{}, designed to balance accuracy and data support. For the $i^{th}$ day of the $p^{th}$ ensemble member, the weight is defined as
\begin{equation}
w_i^p = \frac{\paren{n_i^p}^{0.5}}{\sigma_i^p},
\end{equation}
where $n_i^p$ is the number of half-hourly \Vcmaxst{} data points within the rolling window for that day, and $\sigma_i^p$ is the standard deviation of \Vcmaxst{} within the window. While a smaller $\sigma_i^p$ indicates higher precision, the inclusion of $n_i^p$ ensures that estimates based on larger sample sizes are assigned greater weight. A higher $w_i^p$ therefore indicates better \Vcmaxst{} quality for that day.

The proposed metric was applied to the ensemble of daily \Vcmaxst{}. For a given variable $X$, the ensemble-averaged estimate for the $i^{th}$ day from $M$ ensemble members is computed as
\begin{equation}
\hat{X}_i = \frac{\sum_{p=1}^{M} w_i^p X_i^p}{\sum_{p=1}^{M} w_i^p}.
\end{equation}
Same weighted ensemble averaging can be applied to the upstream variables, e.g. \TET{} as a byproduct of estimating \Gveg. See Section S1.10 for more details.

\subsection{Sensitivity analysis on methodological choices}\label{sec:sensitivity_analysis}
Methodological sensitivity was quantified using a factorial variance decomposition based on an analysis of variance (ANOVA) framework. For each site, sensitivity was evaluated with respect to the normalized ensemble member weights, i.e., $w_i^p/\left( \sum_{p=1}^{M}w_i^p \right)$, which serve as an evaluation metric reflecting the relative contribution of each model configuration to the final ensemble output. For each site, the time series of $w_i^p$ were first normalized in time and averaged to obtain a site-level performance score for each configuration. A higher site-level performance score corresponds to a configuration that consistently exerts greater influence on the final output over time. These scores were then expressed as a function of the four categorical methodological choices (SEB closure, NEE partitioning, \Gveg{} modeling, and \Tc{} estimation) using an ordinary least squares model including main effects and pairwise interactions. The ANOVA decomposition was used to partition the total variance in ensemble scores into contributions attributable to each category and their interactions (up to second order). The fraction of variance explained by each factor was interpreted as the direct sensitivity of a methodological category, and interaction terms were equally distributed among participating factors to obtain total sensitivity indices.

As a Supporting analysis, we investigated the drivers of methodological sensitivity by training gradient-boosted tree models (eXtreme Gradient Boosting, XGBoost) \citep{chen2016} and performed SHAP (SHapley Additive exPlanations) analysis \citep{lundberg2020} to quantify the feature importance, i.e., to identify which site characteristics are associated with higher sensitivity to each methodological category for robust \Vcmaxst{} estimation. Model fitting, cross-validation (CV) procedures, and the results are described in Section S1.11. This provides additional context on the spatial drivers of methodological sensitivity, with modest CV performance limiting the scope of interpretation.

\subsection{Comparison with optimality-based \Vcmaxst}
For comparison, we also derived \Vcmaxst{} using optimality theory following \cite{jiang2020}, where they estimated plant-average \Vcmaxst{} of EC tower sites using the optimality hypothesis to predict \X{} from the environmental forcings measured at the tower. Plants are assumed to regulate their stomatal conductance to set \X{} to a value that minimizes the combined unit costs of water and maintaining photosynthetic capacity with respect to carbon gain \citep{wright2003, prentice2014}. With this, optimality theory predicts \X{} as:
\begin{equation}
    \X_{\mathrm{optimality}} = \frac{\sqrt{\beta \frac{K+\Gamma^*}{1.6 \eta^*}} + \frac{\Gamma^* \sqrt{\mathrm{VPD}}}{C_a}}{\sqrt{\beta \frac{K+\Gamma^*}{1.6 \eta^*}} + \sqrt{\mathrm{VPD}}} \label{eq:chi_optimality}
\end{equation}
where $\eta^*$ is viscosity of water standardized to its value at $25\degC$. $\beta=146$ was used following \citep{stocker2020}, a universal value obtained from multivariate regression of global leaf stable carbon isotope data. Further utilizing photosynthetic coordination theory (i.e., at sufficiently large timescale, rate of Rubisco-limited assimilation and rate of RuBP-limited assimilation are equal, \cite{wang2017}), the solution for \Vcmaxst{} becomes:
\begin{equation}
    \Vcmax = \varphi_0 I \frac{\Ci + K_c}{4(\Ci + 2\Gamma^*)} \sqrt{1-\left[ \frac{4c(\Ci + 2\Gamma^*)}{\Ci - \Gamma^*}\right]^{2/3}} \label{eq:Vcmax_optimality}
\end{equation}
where $\varphi_0$ is the canopy-level intrinsic light use efficiency, $I$ is incident photosynthetically active radiation (PAR), and $c=0.103$. $\varphi_0$ is modeled as a function of leaf absorptance, where \cite{jiang2020} estimated the canopy-level absorptance as $F_{\mathrm{PAR}}$ (i.e., fraction of PAR absorbed by canopy):
\begin{equation}
    F_{\mathrm{PAR}} = (1-\rho_{\mathrm{PAR}})(1-\exp(-k_d \Omega \ \LAItrue)) \label{eq:F_par}
\end{equation}
where $\rho_{\mathrm{PAR}}$ is the surface albedo to PAR, $\Omega$ is the clumping index, and $k_d$ is the extinction coefficient under diffuse sky radiation, modeled as a function of \LAItrue{} and $\Omega$ \citep{ryu2014}. We used $\Omega$ and $\rho_{\mathrm{PAR}}$ from MODIS satellite data (global 500 m clumping index product derived from MODIS BRDF data \citep{wei2019} and MCD43A3 daily 500 m albedo product \citep{schaaf2002}, respectively). The environmental forcings used in \eqnref{eq:Vcmax_optimality} (i.e., $I$, $C_a$, VPD, $T_a$) were monthly mean values. After retrieving \Vcmax{}, the optimality-based \Vcmax{} was standardized to $25\degC$ using the same procedure described in Section 2.2. The ecosystem-level \Vcmaxst{} was similarly upscaled from the leaf-level value by multiplying LAI to the plant-average \Vcmaxst{}. We obtained optimality-based \Vcmaxst{} at 101 FLUXNET2015 sites that are classified as woody ecosystem. 

\section{Results}
\subsection{PFT-specific leaf-level \Vcmaxst}\label{sec:pft-leaf-vcmax}

\begin{figure}[h!]
    \centering
    \includegraphics[width=0.7\linewidth]{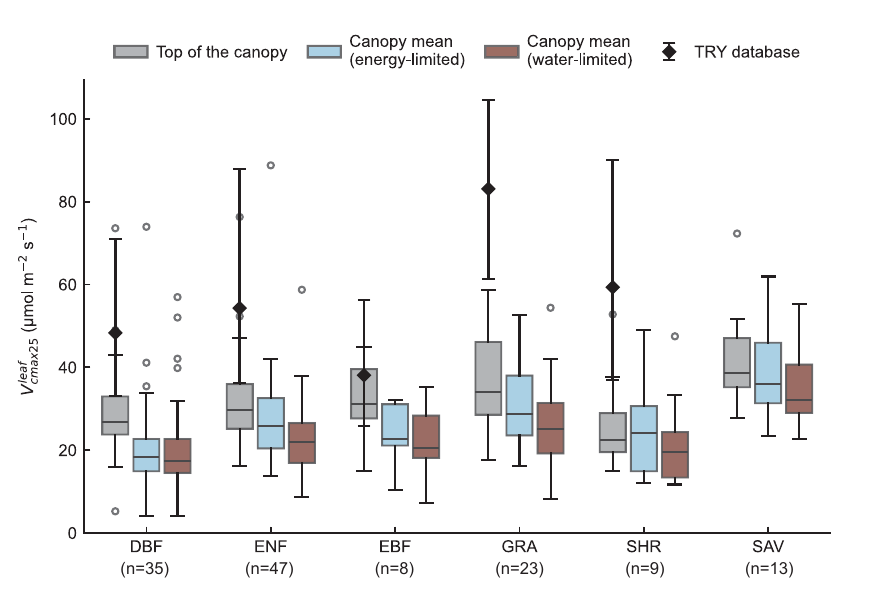}
    \caption{Site-mean leaf-level \Vcmaxst{} across plant functional types (PFTs) from 135 sites. For each site, ensemble one-point \Vcmaxst{} was computed for energy-limited (blue) and water-limited (brown) regimes, and converted to top-of-canopy values (gray). Species-mean \Vcmaxst{} from TRY database is grouped by PFT based on taxa; black diamonds indicate medians and whiskers denote the interquartile range. Mixed forest (n=5) is merged into deciduous broadleaf forest (DBF). SHR denotes shrublands (open and closed), and SAV includes savanna and woody savanna. We did not define TRY mean \Vcmaxst{} for SAV due to limited taxa information.}
    \label{fig:Vcmax_leaf_PFT}
\end{figure}

We first evaluate site-mean \Vcmaxst{} at leaf level (\Vcmaxleaf{}) and group the results by plant functional types (PFTs) (\figref{fig:Vcmax_leaf_PFT}). For each site, \Vcmaxleaf{} is calculated separately under energy-limited (blue) and water-limited (brown) regimes. To provide a benchmark, we compare these estimates against species-level \Vcmaxst{} values from the global TRY trait database \citep{kattge2011}, where 2208 observation points from a total of 494 species are aggregated into PFTs based on taxonomic classification. PFT-level \Vcmaxleaf{} means are broadly consistent with previously reported patterns \citep{kattge2009, walker2017}. Representative TRY mean for savannas (SAV) is not available due to limited taxonomic information.

TRY \Vcmaxleaf{} values are typically measured on sunlit leaves under controlled conditions. In contrast, ensemble one-point \Vcmaxleaf{} represents a plant-averaged quantity derived under the big-leaf assumption. Such plant-averaged estimates are expected to be lower than top-of-canopy values because they include contributions from shaded leaves with lower photosynthetic capacity \citep{friend2001, ran2017}, with pronounced vertical gradient in the canopy in dense forests \citep{ellsworth1993, niinemets2015}. We thus converted the non-water stressed plant-averaged \Vcmaxleaf{} to top-leaf \Vcmaxleaf{} (gray) using a fixed nitrogen distribution coefficient $k_n=0.2$ \citep{simon2005}:
\begin{equation}
    V_{\mathrm{cmax25},\,\text{top-leaf}} = \Vcmaxleaf \frac{\text{LAI} \, k_n}{1-\exp(-\text{LAI}\, k_n)}.
\end{equation}

Across all PFTs, we observe a consistent PFT-wise pattern between TRY (black diamond bullet) and top-leaf one-point \Vcmaxleaf{} (gray box plots), while the median of the top-leaf one-point \Vcmaxleaf{} is still consistently lower than the corresponding TRY-based leaf \Vcmaxst. The spread within each PFT, represented by the interquartile range (IQR), is generally wider in the TRY dataset, reflecting interspecies variability, whereas the spread in \Vcmaxleaf{} reflects intersite variability. 

Across PFTs, site-mean \Vcmaxleaf{} decreases under water-limited conditions relative to energy-limited conditions. This shift in median values is particularly pronounced in ENF, GRA, SHR, and SAV, with reductions of up to approximately 10 \Vunit.

Overall, these results suggest that ecosystem-scale \Vcmaxleaf{} could differ from PFT-specific reference value due to site-specific factors, such as climate, short-term environmental stress, canopy structure, and nutrient availability.

\subsection{Leaf vs.\ ecosystem-level \Vcmaxst}

\begin{figure}[h!]
    \centering
    \includegraphics[width=1\linewidth]{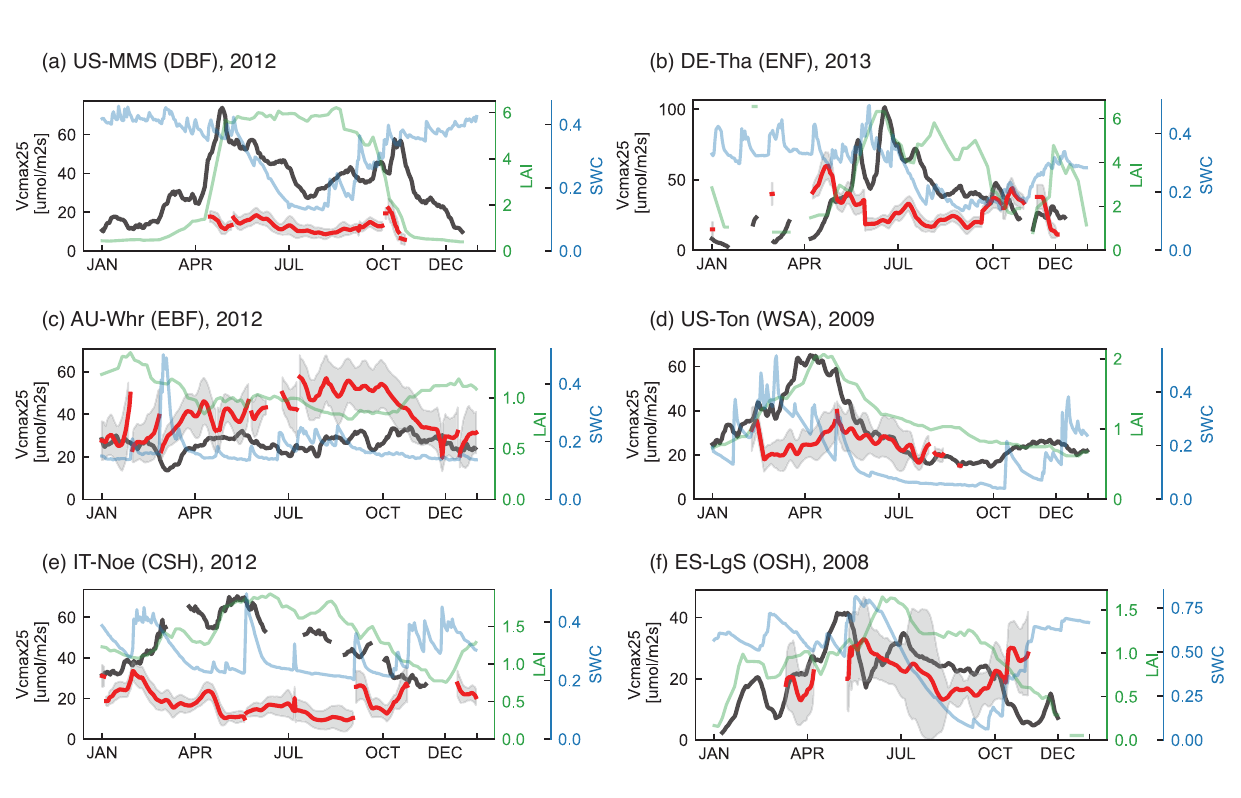}
    \caption{Seasonal time series of estimated leaf-scale \Vcmaxst{} at representative sites spanning six plant functional types (PFTs). Solid black lines denote \Vcmaxst{} estimated from the optimality-based approach, while solid red lines indicate the weighted ensemble estimate derived from the one-point method. The gray envelope represents ±1 standard deviation obtained from the weighted ensemble variance. Blue lines show soil water content (SWC), and green lines indicate leaf area index (LAI).}
    \label{fig:Vcmax_timeseries_leaf}
\end{figure}

\begin{figure}[h!]
    \centering
    \includegraphics[width=1\linewidth]{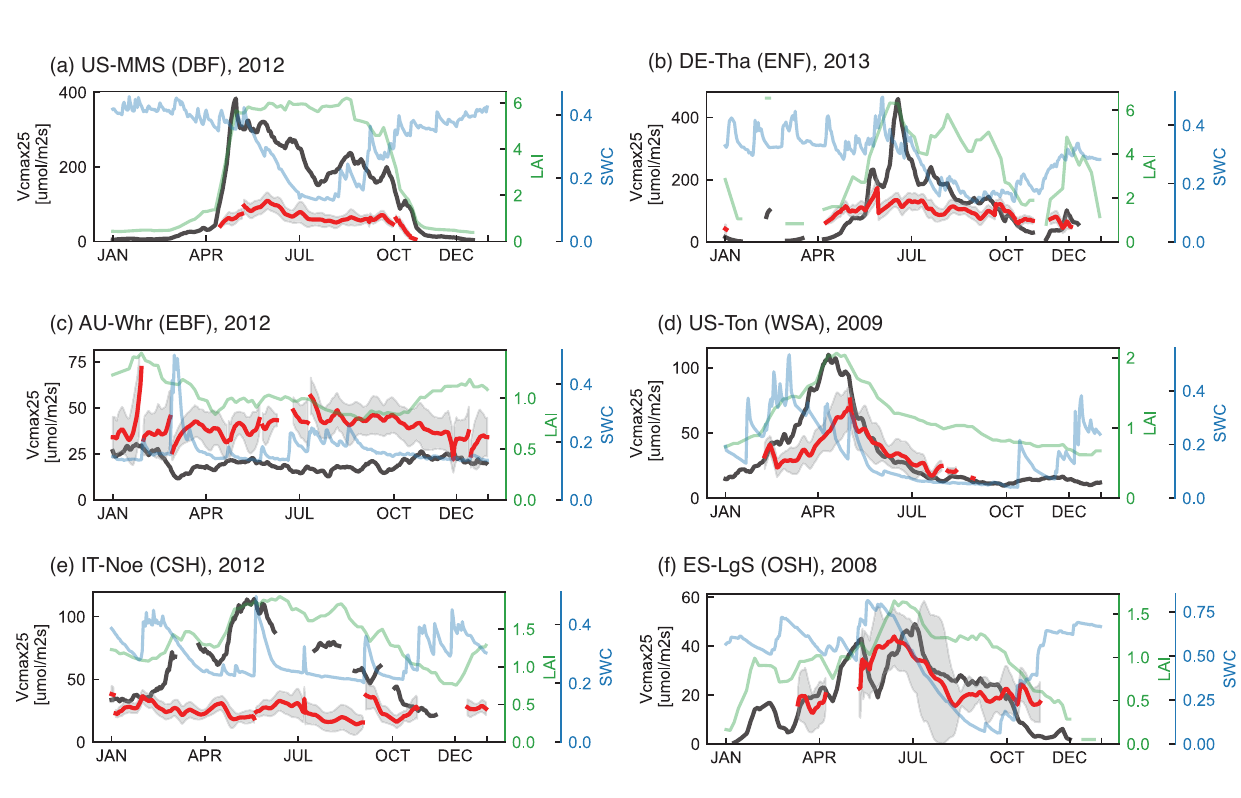}
    \caption{Same as \figref{fig:Vcmax_timeseries_leaf}, but for ecosystem-scale \Vcmaxst{}.}
    \label{fig:Vcmax_timeseries_eco}
\end{figure}

\begin{figure}[h!]
    \centering
    \includegraphics[width=1\linewidth]{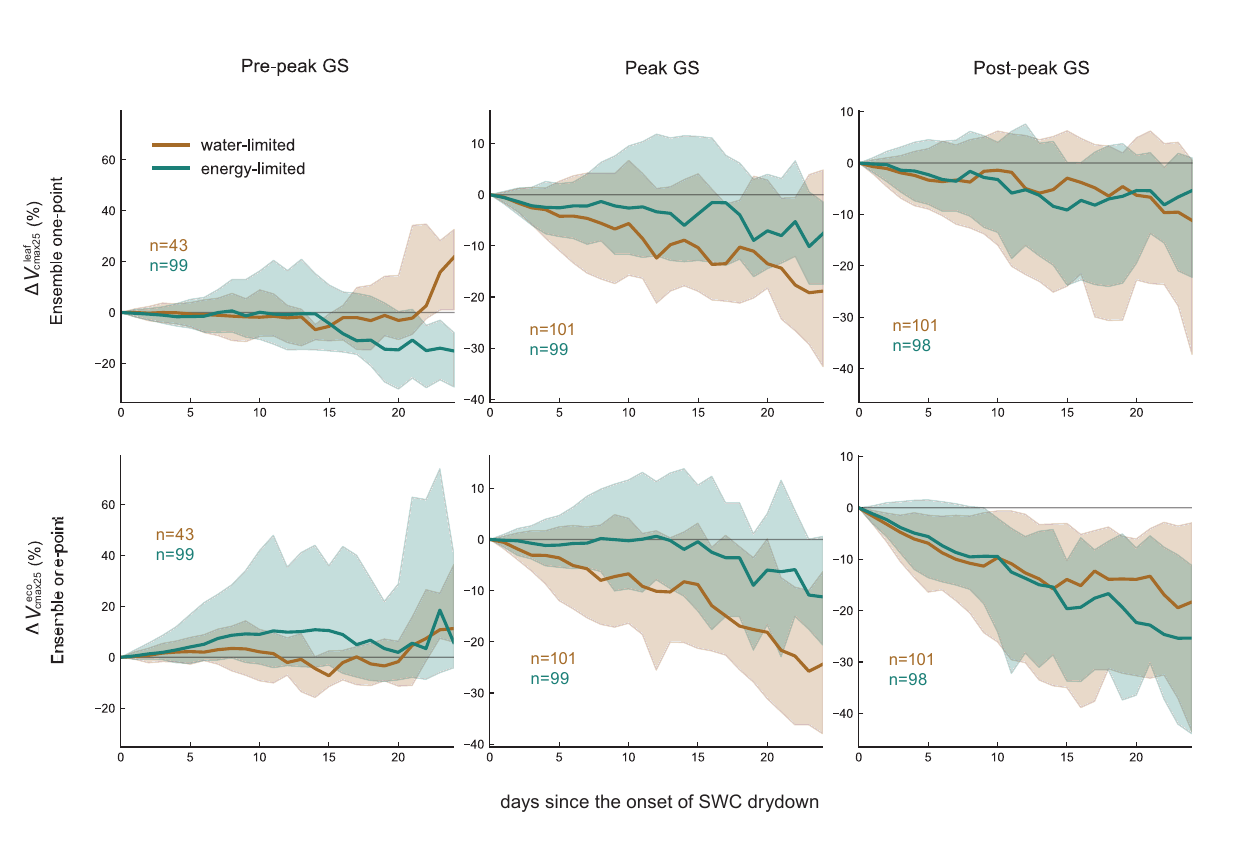}
    \caption{One-point \Vcmaxleaf{} (top row) and \Vcmaxeco{} (bottom row) responses to soil water content (SWC) drydown, grouped by phenological stage (left;pre-peak, middle;peak, and right;post-peak growing season). The x-axis shows days since the onset of SWC drydown, and the y-axis shows the relative change (\%) in \Vcmaxst{} from its value at drydown onset. Curves represent the ensemble of individual drydown events; solid lines denote the median response, and shaded envelopes indicate the interquartile range (25th–75th percentiles). Results are separated into water-limited (brown) and energy-limited (green) regimes. Numbers indicate the sample size (number of drydown events) in each panel.}
    \label{fig:onepoint_Vcmax_drydown}
\end{figure}

Using the presented one-point framework, we derive site-level \Vcmaxleaf{} and \Vcmaxeco{} at daily resolution, where \(\Vcmaxeco = \LAItrue\times \Vcmaxleaf\). To illustrate their temporal dynamics, \figref{fig:Vcmax_timeseries_leaf} and \figref{fig:Vcmax_timeseries_eco} show time series of ensemble-derived \Vcmaxleaf{} and \Vcmaxeco{} at six representative sites spanning major PFTs.

All six sites show distinct characteristics in terms of \Vcmaxst{} seasonality, short-term \Vcmaxst{} responses to SWC, and the relationship between \Vcmaxleaf{} and \Vcmaxeco{}. Sites with moderate to weak LAI seasonality (green lines in \figref{fig:Vcmax_timeseries_eco} and \figref{fig:Vcmax_timeseries_leaf}; DE-Tha, AU-Whr, and IT-Noe) exhibit relatively stable \Vcmaxeco{} throughout the year, except for downregulation during SWC drydowns (\figref{fig:Vcmax_timeseries_eco}b,c,e). In contrast, at sites with clear LAI seasonality (US-MMS, US-Ton, and ES-LgS), \Vcmaxeco{} also exhibits strong seasonality that is largely in phase with LAI. However, \Vcmaxeco{} can be downregulated by as much as 50\% relative to its peak value during prolonged summer soil water limitation, as indicated by the topsoil SWC trends at US-MMS and ES-LgS (\figref{fig:Vcmax_timeseries_eco}a,f); such summer drought conditions at these sites have also been reported in the literature \cite{yi2017,reverter2010}. Different seasonal dynamics, however, emerge at the leaf level across both strongly and weakly seasonal sites. During the peak GS, US-MMS, IT-Noe, and ES-LgS show comparable magnitudes of \Vcmaxleaf{} downregulation in response to declining SWC, while \Vcmaxleaf{} can increase during the early post-peak GS as LAI decreases (\figref{fig:Vcmax_timeseries_leaf}a,e,f). In contrast, the two sites with weakly seasonal \Vcmaxeco{} (DE-Tha and AU-Whr) exhibit strong intraannual variability in \Vcmaxleaf{} (more than 50\% change in magnitude), with changes that are approximately concurrent with but opposite in direction to those in LAI (\figref{fig:Vcmax_timeseries_leaf}b,c). Thus, relatively stable \Vcmaxeco{} can mask substantial leaf-level physiological variation when changes in LAI are accompanied by opposing changes in \Vcmaxleaf{}. US-Ton represents the converse case, where the strong seasonality in \Vcmaxeco{} is driven primarily by strongly seasonal LAI, which amplifies the relatively moderate seasonal variability in \Vcmaxleaf{}. Overall, these examples highlight diverse seasonal patterns in \Vcmaxleaf{} and \Vcmaxeco{}, reflecting substantial site-to-site variability in how leaf-level physiological dynamics and canopy structural changes combine at the ecosystem scale.

To further characterize drought responses, we analyze \Vcmaxst{} dynamics during SWC drydown events by compositing responses as a function of days since drydown onset. The responses are grouped by phenological stage (i.e. seasons) and further separated into energy-limited and water-limited regimes (\figref{fig:onepoint_Vcmax_drydown}), where solid lines represent medians and shaded regions denote the interquartile range.

During the pre-peak growing season (spring), both \Vcmaxleaf{} and \Vcmaxeco{} remain relatively stable during the initial \(\sim\)10 days of drydown. Beyond this period, \Vcmaxleaf{} begins to decline under energy-limited conditions, while \Vcmaxeco{} remains largely unchanged, indicating compensation through increasing LAI. This suggests that drought during the early growing season suppresses the expected increase in ecosystem photosynthetic capacity, with newly emerged leaves exhibiting lower \Vcmaxst{} than under normal conditions. Consequently, springtime soil moisture deficits can have lasting impacts on productivity during the subsequent peak growing season.

During the peak growing season (summer), both \Vcmaxleaf{} and \Vcmaxeco{} decline with increasing drydown duration, with stronger downregulation under water-limited conditions. After approximately three weeks of SWC drydown, the median water-limited response indicated comparable downregulation at the leaf and ecosystem scales (~20\% and ~25\%, respectively), but their distributions differed markedly. While the \Vcmaxleaf{} interquartile range extended above zero, indicating substantial heterogeneity including cases of leaf-level upregulation, \Vcmaxeco{} declined much more consistently, with most of its interquartile range remaining below its initial value. This amplified response at the ecosystem scale reflects the combined effects of physiological downregulation and structural changes, such as leaf shedding to prevent xylem embolism \citep{hochberg2017}.

During the post-peak growing season, the responses under water- and energy-limited conditions were similar, indicating that water stress was not the dominant control on the seasonal decline. Instead, the consistent downregulation of \Vcmaxeco{} under both conditions suggests a stronger phenological control associated with canopy senescence and structural decline. In contrast, \Vcmaxleaf{} showed much weaker and more heterogeneous responses, with a substantial fraction of cases exhibiting little or no downregulation. Thus, the pronounced fall decline in ecosystem-scale photosynthetic capacity appears to be driven primarily by structural phenological changes rather than by uniform downregulation of leaf-level physiology.

\subsection{Comparison of ensemble one-point \Vcmaxst{} and optimality-based \Vcmaxst}

\begin{figure}[h!]
    \centering
    \includegraphics[width=0.9\linewidth]{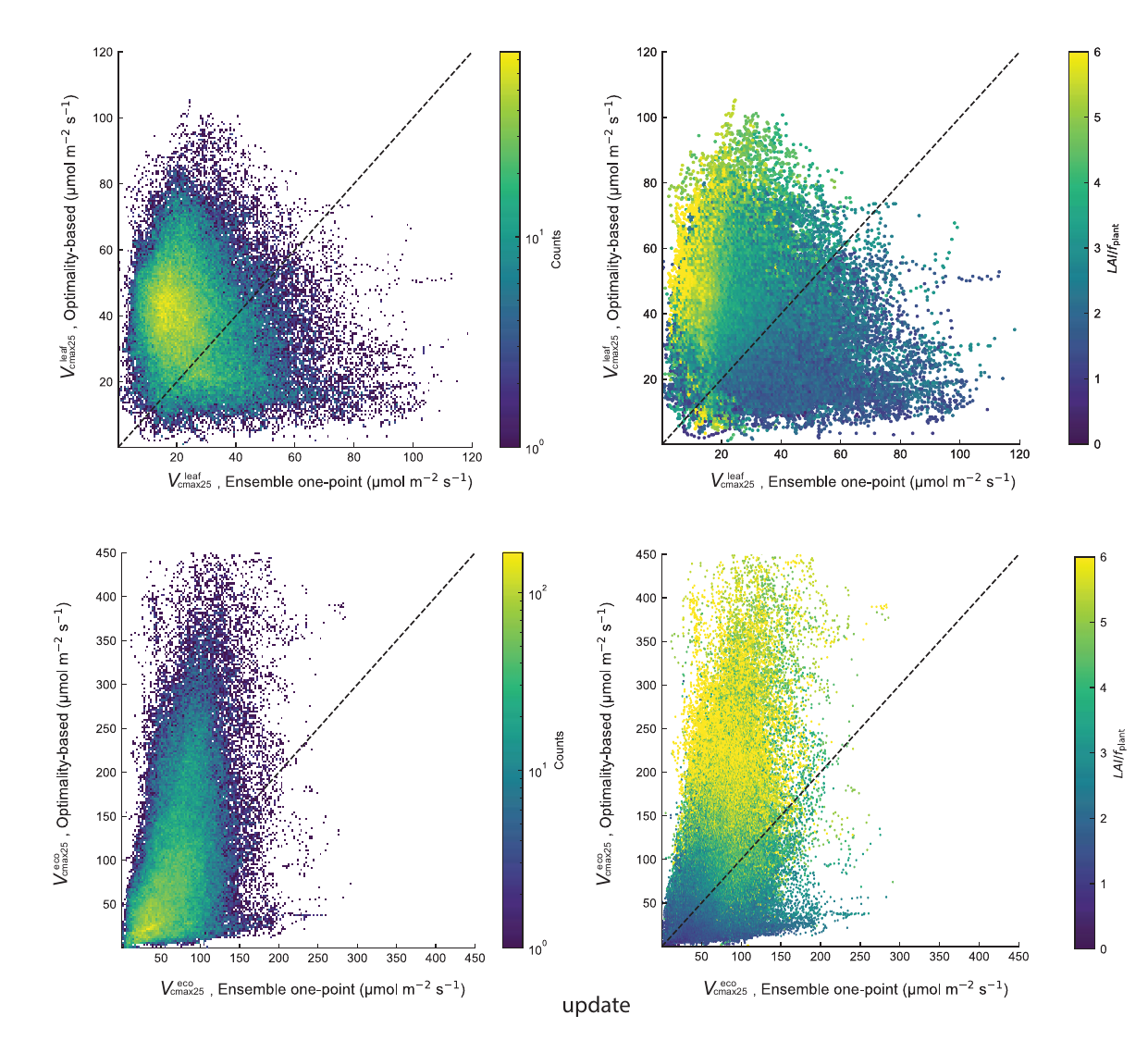}
    \caption{One-point and optimality-based \Vcmaxst{} across 101 woody ecosystem sites. Scatter plots show \Vcmaxst{} derived from the one-point method (x-axis) versus the optimality-based approach (y-axis). The top row (a, b) presents leaf-level estimates, and the bottom row (c, d) shows ecosystem-level estimates. The left column (a, c) is colored by point density (counts), and the right column (b, d) is colored by $\mathrm{LAI}{true}$ $(=\mathrm{LAI}/f{plant})$. The dashed black line denotes the 1:1 line.}
    \label{fig:optimality_vs_one-point}
\end{figure}

\begin{figure}[h!]
    \centering
    \includegraphics[width=1\linewidth]{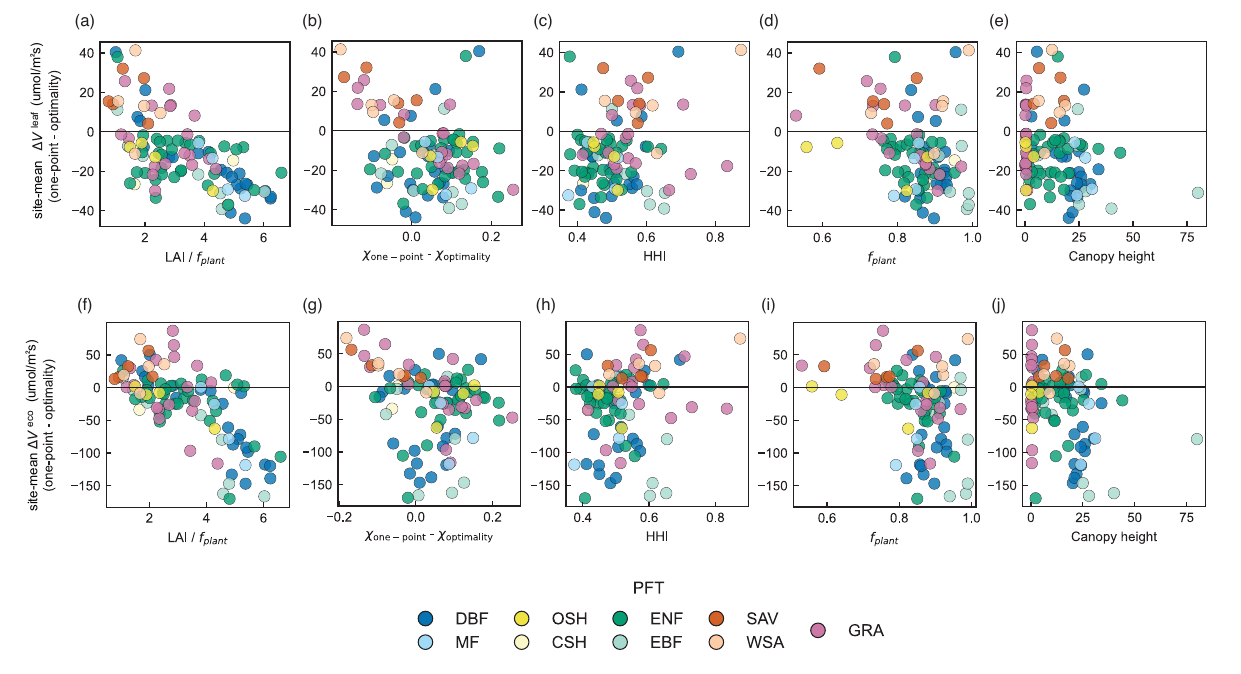}
    \caption{Site mean $\Delta V^{leaf}$(=ensemble one-point \Vcmaxleaf - optimality-based \Vcmaxleaf, top row) and $\Delta V^{eco}$ (bottom row) across 101 woody ecosystem sites, plotted against site characteristics; from left to right, (a, f) mean \LAItrue, (b, g) mean \X{}(=intercellular-to-ambient \carbon{} concentration ratio) difference from ensemble one-point - optimality-based model, (c, h) heterogenity index (HHI, low-heterogeneous, high-homogeneous land cover), (d, i) mean $f_{plant}$, and (e, j) canopy height ($h_c$, in meters). Color shaded by PFT.}
    \label{fig:Vcmax_bias}
\end{figure}

We compared our ensemble one-point \Vcmaxst{} (hereafter, one-point \Vcmaxst{}) with the optimality-based \Vcmaxst{} from \cite{jiang2020} (hereafter, optimality \Vcmaxst{}). At the leaf level, optimality \Vcmaxst{} generally rises toward a spring or early-summer maximum, broadly following the seasonal development of \LAItrue{}, at all sites except AU-Whr, where both \LAItrue{} and optimality \Vcmaxst{} show weak seasonality. ES-LgS is an example where optimality and one-point \Vcmaxst{} follow similar seasonal trends that are consistent with those of \LAItrue{} at both the leaf and ecosystem levels. At several sites, however, the optimality estimates begin to decline while \LAItrue{} remains high, particularly during periods of soil water stress (\figref{fig:Vcmax_timeseries_leaf}a,b; summer 2012 at US-MMS and late summer to fall 2013 at DE-Tha). These declines are not directly represented in the optimality framework and may instead result indirectly from acclimation to high VPD associated with long-term drought \cite{zhou2019}. During these periods, one-point \Vcmaxleaf{} at US-MMS shows a decline of similar magnitude, whereas at DE-Tha it shows no clear decrease. 

At US-Ton, one-point \Vcmaxleaf{} follows a seasonal envelope similar to that of optimality \Vcmaxleaf{}, but the two differ in phase (\figref{fig:Vcmax_timeseries_leaf}d). The one-point estimate peaks about one month later, whereas the optimality estimate peaks with \LAItrue{}. The same phase offset between the estimates is also evident at the ecosystem level (\figref{fig:Vcmax_timeseries_eco}d). At IT-Noe, one-point \Vcmaxleaf{} and \Vcmaxeco{} show pronounced responses to SWC pulses following some precipitation events. Neither estimate peaks in May, unlike optimality \Vcmaxst{} and \LAItrue{}.

The magnitude of the difference between one-point and optimality \Vcmaxst{} varies substantially by site and scale. At peak \LAItrue{}, optimality \Vcmaxst{} is three to four times larger than one-point \Vcmaxst{} in the dense mature forests (US-MMS and DE-Tha, maximum \LAItrue{} $\approx 6$). The greatest difference occurs at IT-Noe despite a relatively low maximum \LAItrue{} of about 2, where optimality \Vcmaxst{} reaches five times the one-point estimate in May. At AU-Whr, one-point \Vcmaxst{} is higher than optimality \Vcmaxst{} through most of the year at both scales. Both leaf-level estimates are considerably lower than the mean top-of-canopy \Vcmaxst{} for 31 Eucalyptus species in the TRY database (93.6 \Vunit). This is consistent with \Vcmaxst{} being a depth-averaged effective parameter for the big-leaf approach, as discussed in \secref{sec:pft-leaf-vcmax}. The result suggests that, at AU-Whr, the proposed one-point method provides a better estimate of this effective value than optimality \Vcmaxleaf{}. At US-Ton, the one-point peak is about 50\% lower at the leaf level; the difference decreases to about 30\% at the ecosystem level. ES-LgS has comparable one-point and optimality \Vcmaxst{} values at both scales, showing the closest agreement between the top-down (one-point) and bottom-up (optimality) estimates over the example year.

We further compared the two \Vcmaxst{} products point by point across 101 woody ecosystem sites (\figref{fig:optimality_vs_one-point}). Their relationship differed markedly between the leaf and ecosystem scales. At the leaf scale (\figref{fig:optimality_vs_one-point}a), the two estimates span broadly comparable ranges, with maxima of approximately 100 \Vunit{} and values near zero. However, their joint distribution is asymmetric around the 1:1 line: the denser region lies where optimality \Vcmaxleaf{} exceeds the one-point estimate, while the opposite regime is less densely populated. Coloring the points by \LAItrue{} shows that the difference, 
\(
\Delta V^{\mathrm{leaf}} = \Vcmaxleaf{}_{\mathrm{one\text{-}point}} - \Vcmaxleaf{}_{\mathrm{optimality}}
\), 
generally becomes more negative as \LAItrue{} increases (\figref{fig:optimality_vs_one-point}b). Specifically, \(\Delta V^{\mathrm{leaf}}\) tends to be positive when \(\LAItrue{}<3\) and negative when \(\LAItrue{}>3\). In addition, one-point \Vcmaxleaf{} is typically below \(20 \Vunit\) when \(\LAItrue{}\geq6\), whereas optimality \Vcmaxleaf{} is typically below this value when \(\LAItrue{}\leq2\).

At the ecosystem scale, the discrepancy is much larger and strongly structured by canopy leaf area. Unlike at the leaf scale, the highest-density region lies near the 1:1 line, but the distribution has a pronounced tail above it, where optimality \Vcmaxeco{} exceeds one-point \Vcmaxeco{} (\figref{fig:optimality_vs_one-point}c). This tail extends farther as \LAItrue{} increases (\figref{fig:optimality_vs_one-point}d), because the negative leaf-scale difference above the 1:1 line is magnified by \LAItrue{} when the leaf-level estimates are scaled to the ecosystem level. The aforementioned leaf-scale pattern explains the difference in upper ranges: at high \LAItrue{}, one-point \Vcmaxleaf{} tends to be low relative to optimality \Vcmaxleaf{}, keeping the corresponding one-point \Vcmaxeco{} lower after scaling. One-point \Vcmaxeco{} typically reaches about 120--200 \Vunit{}, whereas optimality \Vcmaxeco{} reaches as high as 450 \Vunit{}, often while the corresponding one-point estimate remains below 200 \Vunit{}.

To further summarize this difference, we analyzed the site-mean \(\Delta V^{\mathrm{leaf}}\) (\figref{fig:Vcmax_bias}). Across the 101 woody sites, 82\% (78\%) of sites exhibit negative mean \(\Delta V^{\mathrm{leaf}}\) (\(\Delta V^{\mathrm{eco}}\)), with values ranging from approximately \(-40\) to \(40\) \Vunit (\(-180\) to \(100\) \Vunit). We did not find clear associations of variation on mean \(\Delta V^{\mathrm{leaf}}\) and \(\Delta V^{\mathrm{eco}}\) with PFT, landscape components ($f_{plant}$, HHI), and $h_c$. In contrast, site-mean \(\Delta V^{\mathrm{leaf}}\) and \(\Delta V^{\mathrm{leaf}}\) negatively increased as \LAItrue{} increase (\figref{fig:Vcmax_bias}.a,f). Positive \(\Delta V\) is found for site-mean \(\LAItrue < 4\), consistent with the pointwise comparison, in which most low-\LAItrue{} observations fell in the regime where optimality \Vcmaxst{} was lower than one-point \Vcmaxst{} (\figref{fig:optimality_vs_one-point}b,d).

The site-mean difference in \(\X{}=C_i/C_a\) between the one-point and optimality estimates was also negatively associated with both \(\Delta V^{\mathrm{leaf}}\) and \(\Delta V^{\mathrm{eco}}\) (\figref{fig:Vcmax_bias}b,g). This relationship is consistent with how the two methods use \X{}: the optimality approach predicts higher \Vcmaxst{} at higher \X{} from eco-evolutionary optimality hypothesis, whereas the one-point method infers \Vcmaxst{} from observed GPP and yields lower values at higher \X{}. Thus, when one-point \X{} is higher relative to optimality \X{}, one-point \Vcmaxst{} tends to be lower relative to optimality(\Vcmaxst{}. This negative trend is especially clear for grassland and savanna sites, suggesting that differences in the estimated \X{}, or intrinsic water-use efficiency, account for a substantial part of the discrepancy between the methods in these ecosystems. A distinct group of dense-forest sites (\LAItrue{}>4) shows strongly negative mean differences, with \(\Delta V^{\mathrm{leaf}}<-20\) \Vunit{} and \(\Delta V^{\mathrm{eco}}<-50\) \Vunit{}, but two site-mean \X{} estimates for these sites are often similar, and one-point \X{} is not necessarily higher than optimality \X. The large negative \Vcmaxst{} differences in these forests are consistent with a substantially lower effective \Vcmaxleaf{} from the one-point method in dense forests, rather than the difference in ecosystem-scale water use efficiency.

The two estimates also show fundamentally different responses to SWC drydowns (Fig. S14). In spring, optimality \Vcmaxst{} under energy-limited regime increases during drydown events at both leaf and ecosystem level, whereas the spring boost-up rate is flat under water-stressed regime. In the summer, no progressive downregulation is observed in either regime, except when the duration of the drydown exceeds 15 days in the summer. This could be interpreted as the long-term structural response to soil drought induced by leaf shedding to reduce transpirational demand \citep{joshi2022}. In other words, optimality \Vcmaxleaf{} and \Vcmaxeco{} show little short-term downregulation with SWC drydown. This behavior contrasts sharply with one-point \Vcmaxst{}, for which the springtime increase is suppressed and downregulation begins almost immediately after drydown onset (\figref{fig:onepoint_Vcmax_drydown}). In fall, optimality \Vcmaxeco{} decreased during the drydown but with less intensity and larger uncertainty compared to one-point \Vcmaxeco{}. Such response is not shown for optimality \Vcmaxleaf{}. Overall, optimality \Vcmaxst{} can reflect ecosystem-scale water limitation without an empirical soil water stress factor, but its short-term responses to soil drying are generally weaker than the one-point estimates.

\subsection{Sensitivity of methodological options and its spatial drivers}
We first examine the temporal evolution of normalized ensemble weights at the FR-Fon site to diagnose the sensitivity of \Vcmaxst{} retrieval to methodological choices. The normalized weights represent the relative contribution of each ensemble configuration on a given day. As shown in Fig. S15, high weights are consistently associated with configurations using \GPPDT{}, indicating that the model performance is strongly influenced by the choice of NEE partitioning method. In contrast, configurations employing $H$-attributed SEB correction frequently receive zero weight over extended periods, suggesting that the corresponding \Ci{} inversion based on corrected turbulent fluxes yields physically unrealistic $\Ci/C_a$ values. 

However, the methodological sensitivity could change locally (Fig. S15). For example, during July 29\(^{\mathrm{th}}\) to August 3\(^{\mathrm{rd}}\), the configuration combining $H$-attributed SEB correction and \GPPDT{} temporarily attains the highest normalized weights. This results in a pronounced drop in the final ensemble \Vcmaxst{}, as this configuration produces the lowest \Vcmaxst{} estimates among all ensemble members. In contrast, from August 12\(^{\mathrm{th}}\) to August 21\(^{\mathrm{st}}\), ensemble members with $H$-attributed SEB correction \(\times\) \GPPNT{} have the highest \Vcmaxst{} estimates but small normalized weights. The associated weights effectively suppress the contribution of poor-quality estimates exhibiting spuriously large values. These results illustrate that the weighting scheme can both amplify locally well-supported configurations and downweight unreliable ensemble members, thereby enabling robust \Vcmaxst{} estimation.

Although the optimal configuration could vary over time, the mean ranking of normalized ensemble weights (Fig. S16) is consistent with the temporal patterns. The highest-ranked configurations combine \GPPDT{} with $\Tc = T_{c,\mathrm{aero}}$, whereas configurations using \GPPNT{} together with $H$-attributed SEB correction contribute least. Overall, these results indicate that \Vcmaxst{} retrieval at FR-Fon is most sensitive to the NEE partitioning method, with secondary influence from SEB correction and canopy temperature estimation.

\begin{figure}[h!]
    \centering
    \includegraphics[width=\linewidth]{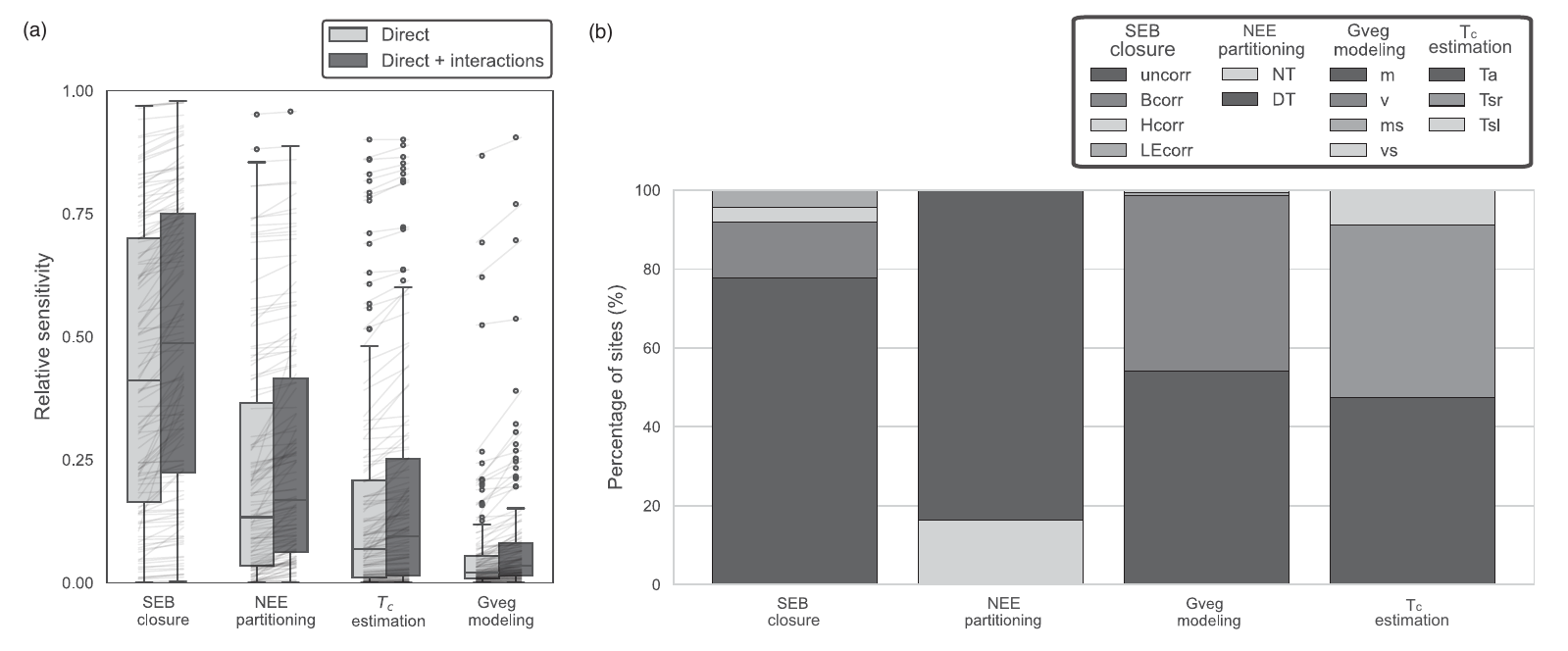}
    \caption{(a) Relative sensitivity of methodological categories across 135 sites. Sensitivities are quantified using ANOVA-based variance decomposition. Light gray boxplots show direct (main-effect) contributions, while dark gray boxplots represent total contributions (direct effects plus pairwise interactions). For each site, direct and total sensitivities are connected by gray lines, illustrating the magnitude of interaction effects. (b) Distribution of best-performing modeling options across sites. For each modeling category--SEB closure, NEE partitioning, \Gveg{} modeling, and \Tc{} estimation--bars show the percentage of sites for which each option (denoted by gray-scale color) yields the highest mean conditional score.}
    \label{fig:relative_sensitivity}
\end{figure}

We next assess the sensitivity of methodological categories across all sites using variance-based decomposition (\figref{fig:relative_sensitivity}a). On average, \Vcmaxst{} retrieval is most sensitive to SEB closure scheme, followed by NEE partitioning, \Tc{} estimation, and \Gveg{} modeling. However, this ranking is not universal, as shown by the outlier points with high relative sensitivity for \Tc{} estimation and \Gveg{} modeling categories. For instance, at AU-Tum, the sensitivity to SEB correction is negligible, whereas NEE partitioning dominates with a relative sensitivity of approximately 0.8 (Fig. S17). Across the 135 sites, the dominant methodological category (defined as relative sensitivity $> 0.5$) varies substantially: 63 sites are dominated by SEB closure, 24 by NEE partitioning, 17 by \Tc{} estimation, and 4 by \Gveg{} modeling. At 14 sites (10.4 \%), the factors with the top two ranks had similar relative sensitivity that differed by no more than 0.1. Interaction effects between methodological categories do not alter the overall ranking but can significantly enhance sensitivity, contributing up to 0.3 in relative sensitivity (e.g., the interaction between SEB correction and NEE partitioning at AU-Wac). 

We further examine which specific options within each category yield the highest mean normalized ensemble weight (\figref{fig:relative_sensitivity}b). For SEB closure, 77.7\% of sites favor no correction, while approximately 14\% prefer the Bowen ratio-preserving approach. The \GPPDT{} product is preferred at 83.7\% of sites over \GPPNT{}. Within the \Gveg{} modeling category, daily residual correction is almost never preferred, whereas the choice between fixing and fitting $m$ determines model performance, with 54\% of sites favoring a fitted $m$. For canopy temperature, 47\% of sites favor $\Ta$, while 43\% prefer $\Tc = T_{c,\mathrm{aero}}$.

The Supporting XGBoost + SHAP analysis to explore the spatial drivers of methodological sensitivity identified different patterns across the methodological categories, involving geographical, hydroclimate, vegetation structure, and landscape characteristics (Fig. S6, Fig. S7). These results provide additional context for understanding the physical drivers of model sensitivity, with modest cross-validation scores limiting the scope of interpretation (see Section S1.11 for cross-validation performance and SHAP analysis results of XGBoost model).

\section{Discussion}
\subsection{Origin of discrepancy: one-point method vs. optimality theory}
A substantial discrepancy is observed between one-point and optimality-based \Vcmaxst{} across both leaf and ecosystem scales. From site-level analysis (\figref{fig:Vcmax_timeseries_leaf}, \figref{fig:Vcmax_timeseries_eco}), we observed the seasonal change in one-point \Vcmaxleaf{} and \Vcmaxeco{} could differ to its corresponding optimality \Vcmaxst{}. While one-point \Vcmaxst{} may not necessarily follow the seasonal trend of LAI especially at the leaf level, optimality \Vcmaxst{} is phase-coherent with LAI for the selected six sites. The strong coupling of optimality \Vcmaxst{} (or \(\Delta V\) ) to LAI is also observed globally (\figref{fig:optimality_vs_one-point}.b, d, \figref{fig:Vcmax_bias}.a,f). Here we discuss the possible reasons for such discrepancy, focusing on the major differences in the formulation of the two approaches.

First, differences in the treatment of \X{} contribute to the discrepancy, although not as a primary driver. In the one-point framework, \X{} is directly inferred top-down from observed fluxes (through \Gs{} and GPP). In contrast, the optimality framework is a bottom-up approach: it infers \X{} from a theoretical expression based on carbon–water optimization, in which parameters such as the cost ratio ($\beta$) are typically prescribed (used in \eqnref{eq:chi_optimality}). In \citet{jiang2020}, seasonal variability of \X{} is introduced through temperature dependence, while $\beta$ is held constant. However, $\beta$ is known to vary across species and potentially across environmental gradients \citep{wang2017}, and could practically be modified to empirically reflect responses to soil water stress \citep{stocker2020}. We observe systematic site-level bias between $\X_{\mathrm{one\text{-}point}}$ and $\X_{\mathrm{optimality}}$ (Fig. S18). Notably, 90\% and 70\% of sites show higher mean $\X_{\mathrm{one\text{-}point}}$ than $\X_{\mathrm{optimality}}$ in spring and fall, respectively. Interestingly, we did not find a systematic bias in peak GS, indicating the observed bias in mean GS $\X_{\mathrm{one\text{-}point}}$ and $\X_{\mathrm{optimality}}$ is arising from sub-optimal $\X$ in the beginning and the end of the GS. Higher mean $\X_{\mathrm{one\text{-}point}}$ could explain the observed tendency of optimality \Vcmaxleaf{} exceeding its one-point counterparts, since the higher \Ci{} yields lower one-point \Vcmax{}. Furthermore, we compared the multi-year time series of daily $\X_{\mathrm{one\text{-}point}}$ and $\X_{\mathrm{optimality}}$ for selected sites (Fig S19) and find the diverging patterns in subseasonal changes across sites, which could potentially explain the local discrepancy in one-point and optimality \Vcmaxleaf.

Second, the two approaches differ fundamentally in how photosynthetic capacity is inferred and how canopy structure, particularly \LAItrue{}, enters the inference. The optimality framework estimates photosynthetic capacity based on the photosynthesis coordination hypothesis: it first infers the maximum rate of electron transport ($J_{\max}$) and then converts it to \Vcmax{} using an empirical relationship. In this framework, $J_{\max}$ is modeled using incoming radiation at the top of the canopy, while canopy-scale intrinsic quantum yield is parameterized as a function of \LAItrue{} (\eqnref{eq:Vcmax_optimality}). This formulation implies that higher \LAItrue{} enhances canopy-level light capture efficiency, thereby yielding higher \Vcmaxst{}. However, the increasingly negative \(\Delta V^{\mathrm{leaf}}\) with increasing \LAItrue{} (\figref{fig:Vcmax_bias}.a, f) suggests that this formulation may overestimate the 'effective' canopy-average \Vcmaxst{}, potentially through the prescribed $\varphi_0$ parameterization. One possible explanation is that the Beer--Lambert-type absorption term saturates as LAI increases. When $k_d \Omega \LAItrue$ is sufficiently large, additional leaf area contributes little to total absorbed PAR by the canopy and therefore the inferred light-harvesting efficiency in optimality framework converges to its maximum value. For dense forests in particular, the marginal contribution of additional shaded leaves to canopy carbon uptake may be much smaller than implied by bulk absorbed PAR. Although shaded leaves typically outnumber sunlit leaves and can absorb a substantial fraction of diffuse or transmitted radiation \citep{he2018, dehaldatdulys2023}, their realized photosynthetic contribution may be constrained by the canopy microclimate, including reduced direct radiation, cooler temperatures, diffusion-limited \carbon{} supply, and coordinated vertical allocation of leaf nitrogen and photosynthetic capacity \citep{Sellers1996, Bonan2014, Dai2004, jiang2016}. Thus, a canopy-scale quantum-yield parameterization based primarily on total light interception may treat shaded leaves as physiologically more effective than they are, thereby overestimating \Vcmaxst. This is consistent with the observed pattern of mean difference between one-point and optimality \Vcmaxst{} (\figref{fig:Vcmax_bias}.a,f) where the site-mean $\Delta V^{leaf}$ reaches ~-40 \Vunit{} as \LAItrue{} increases to 6. 

Third, limitations in the Penman–Monteith (PM) inversion used in the one-point method can lead to biased estimates of stomatal conductance (\Gs). In heterogeneous landscapes with substantial bare soil fraction, the turbulent heat flux signal reflects a mixture of hot soil and cooler vegetation surfaces. Within the PM framework, this mixed signal is implicitly translated into an effective surface temperature through a first-order approximation of sensible heat flux, leading to an overestimation of canopy temperature (c.f. not the \Tc{} used to estimate the photosynthetic parameters). Therefore, \Gs{} is underestimated, and coupled with overestimated \VPDl{} the underestimation on \Gveg{} amplifies. This in turn leads to overestimated one-point \Vcmax. Nevertheless, we did not observe a global effect of $f_{plant}$ or HHI on site-mean $\Delta V$ (\figref{fig:Vcmax_bias}.c,d,h,i). Still, the effect of poor PM-based \Gs{} retrieval could be locally amplified for shrublands and savanna-type ecosystems characterized with high landscape heterogeneity with high midday air temperature.

Together, the combination of (i) suboptimal \X{} derived from the one-point method, (ii) overestimated intrinsic quantum yield for dense canopies, and (iii) underestimated \Gs{} from PM inversion in landscapes with large bare soil fractions could explain the observed difference between the one-point and optimality \Vcmaxst{} products. Importantly, the disagreement between the two approaches is not only mediated by methodological differences, but is also strongly coupled to canopy structure and associated within-canopy leaf trait profiles.

\subsection{Implications for using EC measurement: one method for all?}
The sensitivity analysis reveals that the dominant sources of uncertainty in \Vcmaxst{} retrieval vary substantially across sites, raising the question of whether a single methodological configuration can be universally applied. Across the global dataset, SEB closure, NEE partitioning, and \Tc{} estimation frequently emerge as the primary drivers of model sensitivity, whereas the choice of VPD exponent ($m$) in the stomatal conductance formulation rarely constitutes the dominant source of uncertainty except for the four sites (IL-Yat, AU-GWW, AU-CpR, AU-Whr).

Among these, SEB closure exerts the strongest overall influence. For approximately 45\% of the sites, SEB closure accounts for more than 50\% of the total model sensitivity. Such strong influence is plausible because SEB correction is applied at the beginning of the workflow and its effects propagate through downstream steps (\figref{fig:schematic_ensemble_Vcmax}); the correction on turbulent fluxes not only affects \Gs{} estimation but also the subsequent estimates of \Gveg{} (through \VPDl) and \Tc{} (for $T_{c,aero}$) estimations. However, the optimal SEB closure choice is not temporally stationary. As illustrated in Fig. S15, the configuration yielding the highest weight can change on sub-seasonal timescales, and transient dominance of specific correction methods can significantly alter the ensemble \Vcmaxst{}. Despite this variability, configurations without SEB closure (i.e. no correction) are most frequently preferred on average for 78\% of sites (105 sites), followed by the Bowen-ratio preserving approach for 14\% of sites (\figref{fig:relative_sensitivity}.b). This likely reflects the fact that the analysis is restricted to periods with high-quality turbulent flux measurements (e.g., sufficient data coverage and bounded flux adjustments), combined with the weighting scheme that favors configurations supported by more reliable sub-daily data. In addition, our results may indicate that the major sources of SEB residuals are unresolved terms in the SEB equation that are difficult to quantify from single-tower measurements \citep{wanner2024, kadum2025, butterworth2024}, or terms that cannot be readily determined due to the lack of site-specific biome information \citep{meyers2004, lindroth2010, oliphant2004}, and thus the baseline practice for flux correction would be to apply no fixed correction approach but to use the raw measurements. These findings highlight the advantage of the proposed weighted ensemble framework, which improves robustness by dynamically leveraging methodological diversity rather than relying on a single methodological assumption that may not remain valid across sites, seasons, or data-quality conditions. 

The importance of NEE partitioning increases in highly productive ecosystems, particularly those with high LAI and canopy height. This pattern suggests that discrepancies between \GPPDT{} and \GPPNT{} become amplified under conditions of high photosynthetic activity. Consistent with this, approximately 84\% of sites favor \GPPDT{} over \GPPNT{} (\figref{fig:relative_sensitivity}.b). One likely explanation is the well-documented Kok effect, whereby daytime respiration is lower than nighttime respiration, leading to overestimation of GPP when nighttime-derived respiration is extrapolated to daytime \citep{wehr2016, wohlfahrt2015}. While the light-response-based partitioning (\GPPDT) could circumvent this issue, it is not without limitations, particularly under low light or strongly dynamic meteorological conditions that challenges estimating maximum rate of assimilation of ecosystem \citep{lasslop2010}. Overall, the results suggest that \GPPDT{} is generally more suitable for EC-based physiological inference, although further work is needed to better constrain the biases between the two partitioning approaches.

The role of \Tc{} estimation is twofold. First, the use of ecosystem-scale air temperature (\Ta{}) as a proxy for canopy temperature can introduce substantial bias, especially in heterogeneous landscapes where the measured signal reflects a mixture of vegetation and non-vegetated surfaces. Second, the validity of the poikilothermy assumption (\(\Tc \approx \Ta\)) depends strongly on canopy structure. In tall and dense forests, where a large fraction of leaves are shaded, canopy temperature tends to equilibrate with air temperature, reducing the need for explicit \Tc{} modeling. In contrast, under conditions where canopy thermoregulation is active, deviations between \Tc{} and \Ta{} become significant, increasing the sensitivity to \Tc{} formulation.

Taken together, these results demonstrate that no single methodological configuration is optimal across all sites and conditions. Instead, the dominant sources of uncertainty depend on site-specific hydroclimatic conditions, vegetation structure, and landscape heterogeneity. Nevertheless, we are able to evaluate the overall reliability of alternative methodological choices across the global dataset. We suggest that, as a first-order approach, it is desirable to use the uncorrected (raw) turbulent fluxes and daytime-partitioning for NEE, yet site-specific diagnostics remain necessary.

\subsection{Implications for land surface models}
The proposed framework provides a global, site-level dataset of \Vcmaxst{} at both leaf and ecosystem scales, derived directly from EC measurements. In addition to \Vcmaxst{}, the framework yields complementary ecophysiological information, including ET partitioning (T:ET), stomatal slope parameter \Gone{}, and $\Ci/C_a$, which together offer a more comprehensive basis for interpreting ecosystem function from flux observations. These products are particularly valuable for evaluating and constraining land surface models (LSMs). Growing EC tower networks offer an opportunity to further extend this framework across broader spatial and temporal domains. Coupling these data with site-level metadata provides a pathway to move beyond PFT-based global trait scaling, enabling improved diagnosis of LSM parameterizations and more mechanistic representation of ecosystem function.

It is important to note that the retrieved \Vcmaxst{} represents an \emph{apparent} parameter that implicitly incorporates the effects of mesophyll conductance (\gm{}). Most current-generation LSMs do not explicitly represent \gm, and instead rely on \Vcmax{} estimates derived from $A$--$\Ci$ measurements that similarly embed diffusion limitations. As discussed previously, separating biochemical capacity from mesophyll conductance remains an open challenge, and the incorporation of explicit \gm{} dynamics in LSMs will likely depend on the availability of more comprehensive observational constraints \citep{rogers2017, sabot2022}. In this context, the apparent \Vcmaxst{} derived here is consistent with the effective parameterization currently used in many models. Our results from ecosystem-scale measurements are consistent with leaf-level evidence of apparent \Vcmaxst{} downregulation under soil water limitation \citep{keenan2010, zhou2013, zhou2014}. However, studies suggest that the observed short-term downregulation of apparent \Vcmaxst{} is largely attributable to decreased \gm{}, particularly under mild water stress, where true biochemical downregulation may be absent for some species \citep{grassi2005, galmes2007, marquez2024}. Moreover, recent studies reveal that \gm{} downregulation under leaf water stress not only limits airspace-to-cell \carbon{} diffusion, but also constrains water transport and regulates the rate of evaporation at the mesophyll surface \citep{jain2025}. Therefore, greater efforts to quantify the spatiotemporal dynamics of \gm{} and \emph{true} \Vcmaxst{} in response to climatological stress are required to implement better non-stomatal representations and advance our understanding and prediction of climate--carbon--water feedbacks \citep{sun2014, lai2024}.

Our results further highlight the importance of representing short-term non-stomatal responses to changes in soil moisture. The leaf-level drydown analysis demonstrates that \Vcmaxst{} responds rapidly to declining SWC, at a faster timescale than the LAI-mediated changes observed in optimality-based \Vcmaxst{} (\figref{fig:optimality_vs_one-point}). At the ecosystem scale, this physiological response interacts with structural adjustments. Plants can partially recover leaf-level \Vcmaxst{} by reducing foliage area \citep{kelly2016, zhou2016}, although the resulting gross compensation effect has not been fully quantified. The presented leaf- and ecosystem-level \Vcmaxst{} products derived from EC measurements provide a foundation for understanding the dynamic interplay between structural and biochemical responses to drought.

In this study, we developed a generalized framework to derive physiologically consistent \Vcmaxst{} at both leaf and ecosystem scales from EC measurements. The process-based inversion captures short-term responses to soil moisture variability and provides ensemble-based estimates of key ecophysiological traits. By explicitly accounting for methodological uncertainty through adaptive weighting, the proposed ensemble framework enables robust estimation of ecosystem-scale physiological parameters at daily to weekly timescales, offering a practical pathway for improving model–data integration in land surface modeling.

\section*{Acknowledgments}
The authors thank the FLUXNET2015, AmeriFlux, OzFlux and ICOS communities for support in collecting and curating the global flux tower data. This study received funding from the European Research Council (ERC) Synergy Grant ‘Understanding and modeling the Earth System with Machine Learning’ (USMILE) (ERC CU18-3746). It also received funding from the National Science Foundation Science and Technology Center, Learning the Earth with Artificial intelligence and Physics, LEAP (AGS-2019625), and LEMONTREE project (Land Ecosystem Models based on New Theory, obseRvations and ExperimEnts), funded through the generosity of Eric and Wendy Schmidt by recommendation of the Schmidt Futures programme.

\section*{Competing interests}
The authors declare no conflict of interest.

\section*{Author contributions}
J.H. and P.G. conceived the study. J.H. developed the model and performed the analysis. W.Z., J.L., Y.R., F.G., B.D.S. contributed on data preprocessing and simulating auxiliary data. J.H. wrote the manuscript. All authors contributed to revising the manuscript.

\section*{Data availability}
Daily leaf- and ecosystem-scale \Vcmaxst{} estimates for 1,328 site-years across 135 eddy covariance sites, together with the ensemble standard deviation of the leaf-scale estimates and the data used to generate the figures, are archived on Zenodo (doi: 10.5281/zenodo.24730059). The analysis code and a worked example for the US-MMS site are available on GitHub (https://github.com/Jisu-Linnea-Han/ecosystem\_scale\_Vcmax25). Additional tower and MODIS inputs required to rerun the retrieval for all sites are available upon request, subject to the data providers’ redistribution policies.

\bibliographystyle{cas-model2-names}
\bibliography{references}


\printcredits
\clearpage
\end{document}


\let\WriteBookmarks\relax
\def\floatpagepagefraction{1}
\def\textpagefraction{.001}
\shorttitle{From Fluxes to Traits: estimating ecosystem-scale Vcmax25}
\shortauthors{J. Han et~al.}

\doublespacing  

{\Large\textbf{Supporting Information}}

\noindent{\large{[Article title] From fluxes to traits: uncertainty-aware one-point estimation of ecosystem-scale maximum carboxylation rate}}
\vspace{12pt}\newline
\noindent{\large{[Authors] Jisu Han, Weiwei Zhan, Jiangong Liu, Youngryel Ryu, Francesco Giardina, Pierre Gentine.}}





\addtocontents{toc}{\protect\renewcommand{\protect\cftchappresnum}{\appendixname\space}}
\addtocontents{toc}{\protect\renewcommand{\protect\cftchapnumwidth}{6em}}

\setcounter{section}{0}
\renewcommand{\thesection}{S\arabic{section}}

\setcounter{figure}{0}
\setcounter{table}{0}
\setcounter{equation}{0}

\renewcommand{\thefigure}{S\arabic{figure}}
\renewcommand{\thetable}{S\arabic{table}}
\renewcommand{\theequation}{S\arabic{equation}}
\renewcommand{\floatpagefraction}{0.5}
\renewcommand{\textfraction}{0.05}

\section{Supplementary text}
\subsection{LAI postprocessing}\label{app:LAI_postprocessing}
LAI time series data for each site was obtained from MODIS MCD15A3H Collection 6.1 product (500 m, 4-day composites). We used clear-sky retrievals from both the main radiative-transfer algorithm (SCF\_QC=0-1) and empirical backup algorithm (SCF\_QC=2-3), extracted from the tower-containing pixel. When the value is missing, the mean of valid neighboring pixels within a 250 m radius was used. Then the 4-day composite was postprocessed to obtain a temporally consistent and physically plausible time series suitable for leaf-level flux normalization. 
First, we identified and removed isolated spikes using two steps: candidate detection and evaluation. Each LAI point was compared with the nearest valid observations (within 8 days), before and after it. An observation is flagged as a candidate if the three neighboring points form a local peak or trough and the middle point differed from the mean of end points by more than unity. For sites with low LAI (i.e., 95$^{th}$ percentile of LAI $\leq$ 2), this spike-detection threshold was reduced to 0.5, or to 0.25 when the 95$^{th}$ percentile of LAI is below 1.
Next, candidates were evaluated against the median of monthly observations (points within a centered 30-day window, excluding candidate spikes). When there are fewer than five valid observations, points from the corresponding temporal window across all available years were pooled to calculate the median. A candidate was removed only when its absolute deviation from the monthly median exceeded the larger of (i) 50\% of that median or (ii) 1.5 times the median absolute deviation (MAD). This second step preserved observations that reflected actual seasonal changes in LAI.

After the spike detection, the filtered 4-day composite was smoothed using a centered 7-composite  moving window. Internal gaps of up to two missing composites were filled by linear interpolation, while longer gaps remained missing. LAI was then interpolated to daily resolution within continuous valid segments. The processed LAI was merged with the half-hourly eddy-covariance dataset by assigning a constant LAI value to all sub-daily observations within each calendar day. We discarded the site if the postprocessing failed to obtain a continuous and reasonable daily LAI composite.

\begin{figure}[pos=H]
    \centering
    \includegraphics[width=0.5\linewidth]{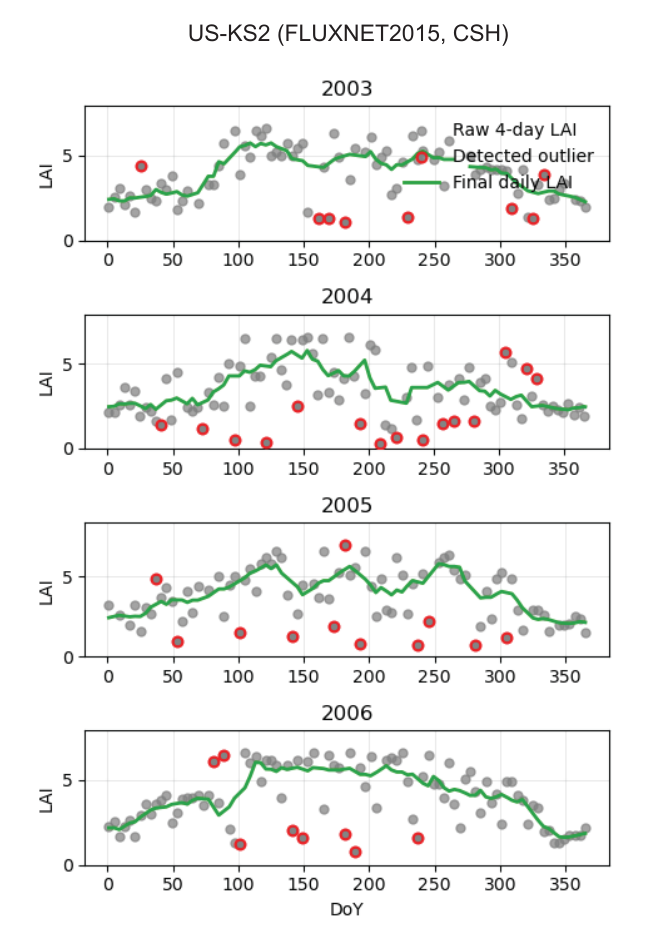}
    \caption{Time series of original (gray dot) and postprocessed (green solid lines) LAI for US-KS2 site. Observations detected as spikes are marked red.} 
    \label{fig:LAI_postprocessing}
\end{figure}

\subsection{Growing season detection}\label{app:GS_detection}
In this work, we paid special attention to developing a robust algorithm for seasonality detection that can be generally applied across sites. This is necessary for both static and dynamic analysis, as our results clearly show different downregulation behavior for \Vcmaxst{} and \Gone{} across seasons. Incorrect definition of phenology could contaminate the signal to SWC, and the conventional calendar month-based approach (i.e., summer from June to August) is insufficient to capture the spatio-temporal variation of seasonality. This subsection describes the methods for growing season detection, which are adapted from existing literature and modified for general applicability.

The growing season (GS) of a site is defined using GPP partitioned with a daytime-based method (\GPPDT). We first manually define the start of the year (SoY) based on the time series plot of daily daytime GPP composite (normalized by its annual 95th percentile) versus day of the year (DoY). Daytime is defined as hours between 5 AM to 20 PM local standard time that satisfies $SW_{in}\geq 20 \mathrm{W}/\mathrm{m}^2$. The baseline SoY is 1 and 180 for the sites located on the northern and southern hemispheres, respectively. For sites with distinct growing season characteristics (e.g. US-Ton has GS from October to April), SoY is defined as the DoY at the minimum point on the GPP composite time series plot. We then calculate phenological DoY and the year of a site using the SoY. The following GS detection process uses phenological DoY and the year, if not mentioned explicitly as calendar DoY and year.

\paragraph{Fitting against 7-parameter logistic function} 
For sites that have clear unimodal GS, we use a 7-parameter logistic function \citep{gonsamo2013} to define GS and the phenological seasons. The function reads

\begin{equation}
    f(x)=\frac{a_1}{1+\exp\!\left(-\delta_1(x-\beta_1)\right)}
-\frac{a_2}{1+\exp\!\left(-\delta_2(x-\beta_2)\right)}
+a_3 \label{eq:7-param_logistic_f}
\end{equation}

where the first logistic function term represents the green-up signal and the second logistic function term represents the brown-down signal, and the third term with a constant represents the background signal of GPP. Phenological seasons can be mathematically derived from the parameters in \eqnref{eq:7-param_logistic_f} as in \tabref{tab:season}. GS is defined as the days between SoS and EoS; phenological spring is between SoS and EoG, phenological summer (peak GS) is between EoG and SoB, and phenological autumn is between SoB and EoS. 

\begin{table}[pos=H]
\centering
\caption{Mathematical expression of season indicators derived from 7-parameter logistic function.}\label{tab:season}
\begin{tabular}{>{\raggedright\arraybackslash}m{5cm} >{\centering\arraybackslash}m{5cm}}
\hline
\textbf{Season indicator} & \textbf{Expression} \\
\hline
Start of Season (SoS) & $\beta_1 - 2.281/\delta_1$ \\
End of Season (EoS)   & $\beta_2 + 2.281/\delta_2$ \\
End of greenup (EoG)  & $\beta_1 + 1.317/\delta_1$ \\
Start of browndown (SoB) & $\beta_2 - 1.317/\delta_2$ \\
\hline
\end{tabular}
\end{table}

In many cases, annual GPP time series do not follow the ideal bell-shaped pattern due to large chunks of missing data points or unexpected patterns caused by noise or climatological interventions. To address this, we fit the function to GPP data collected across all observed years instead of per year, and use the fitted parameters to derive the season for years that (1) have fewer than 180 daily GPP data points, (2) have poor per-year fitting quality (p-value < 0.05), or (3) have season indicators (SoS, EoS, EoG, SoB) fitted on a per-year basis that differ from their multiyear counterparts by more than a month. EoG and SoB are further refined to ensure the length of phenological summer (SoB - EoG) is at least one-third of the growing season length. This is achieved by finding the solutions $x_1$ (=EoG) and $x_2$ (=SoB)  for $f(x)=t$ where $x_2-x_1=(\mathrm{EoS}-\mathrm{SoS})/3$. To avoid an unwanted temporal shift on $x_1$ and $x_2$ during the peak detection, we bounded $x_1$ and $x_2$ as $\mathrm{SoS}\leq x_1 \leq p$ and $p \leq x_1 \leq\mathrm{EoS}$, where $p$ is the peak day of the fitted 7-parameter logistic function.

\begin{figure}[pos=H]
    \centering
    \includegraphics[width=0.75\linewidth]{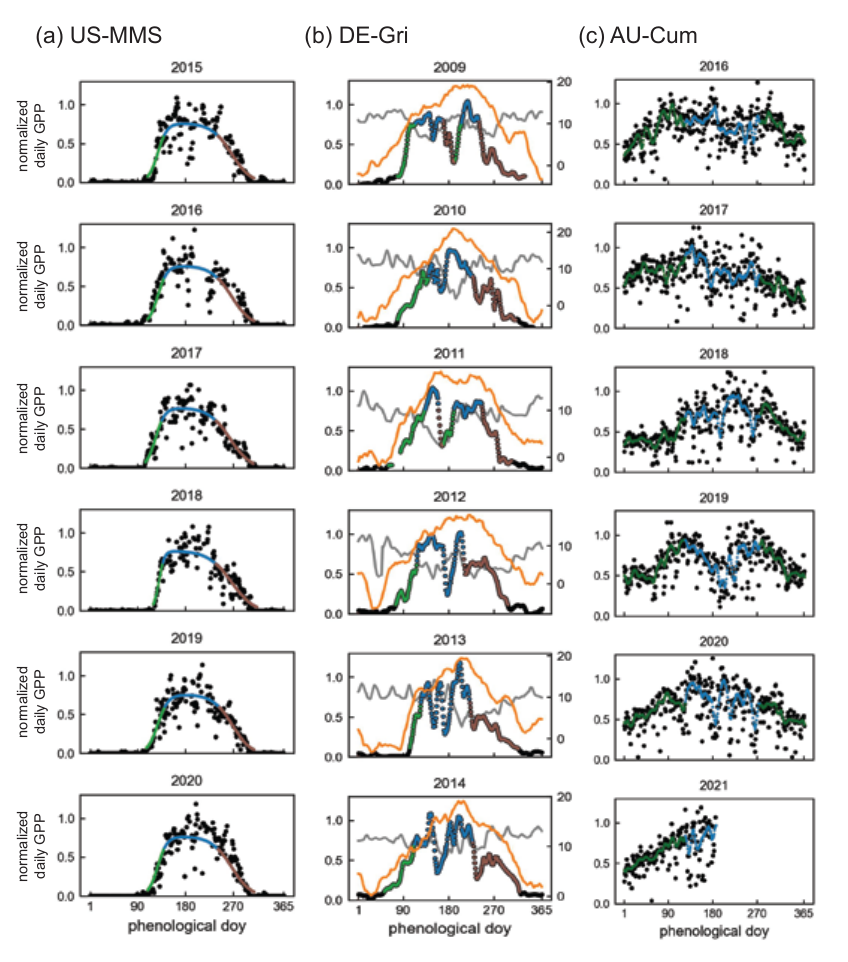}
    \caption{Example growing season detection from (a) US-MMS (DBF, logistic fit), (b) DE-Gri (GRA, GPP threshold), and (c) AU-Cum (EBF, prescribed season). Black dots and solid lines indicate daily GPP from daytime partitioning method. }
    \label{fig:GS_detection}
\end{figure}

One caveat of fitting the 7-parameter logistic function is that it may misleadingly classify reduced GPP due to climatological stress (i.e., drought) as a brown-down period. This is problematic since events of significant GPP downregulation are especially of interest and should not be confused with phenological downregulation. To solve this issue, further corrections to peak GS detection are made as follows: the baseline peak GS is set from June (DoY 151) to August (DoY 240) and compared to the result of multi-year fitting. If either end differs from the baseline by more than a month, we use the baseline as the reference for per-year fitting. This enabled us to accurately classify events of GPP drop as shown in \figref{fig:GS_detection}(a), where the case of US-MMS site is presented. A significant GPP decline was observed during peak GS during the historic 2012 drought that hit the U.S. Midwest. With this comprehensive GS detection algorithm, we are able to robustly define seasons, accounting for annual variability while remaining unbiased by extreme events.

\paragraph{Using GPP threshold}
For sites that have multimodal or pulse-like GS—that said, annual GPP trend is inconsistent across the years or significantly off from the bell-shaped function (e.g., grasslands, savannahs, shrublands), we defined the growing season as days with the normalized daily sum of GPP (defined earlier) higher than a threshold. This method is named The 30-day rolling mean of the daily GPP is used to extract the seasonality. The default threshold for the GS definition is set as 0.1 (i.e., 10\% of the annual 95th percentile GPP), but is increased up to 0.3 depending on the background noise of the GPP. To ensure continuous GS, the GS flag (0 for non-GS, 1 for GS) is gapfilled for the dates with missing GPP values from the nearest flag within 7 days. For unimodal GS, peak GS is defined as the dates with rolled GPP higher than its annual 66th percentile, ensuring the length of the peak GS is around one-third of the length of GS. 

A similar issue to that addressed for the logistic function fitting method may arise here, which becomes even more difficult to disentangle since phenology and climate response are complicated by the multimodality of the GPP signal. In the case of grasslands with management activities such as grazing and mowing, GPP decreases with these events, followed by a sharp increase if the disturbance occurs during the GS. If complete senescence (i.e., GPP hits the threshold for GS definition) and regrowth occur, the subsequent phenological cycle is treated as a new growing cycle. Otherwise, adjacent peaks are grouped as the same season. Another example is the woody savanna. Bimodal GPP signals with different peak magnitudes are observed when the grassy understory and woody overstory exhibit distinct phenological cycles. In such ecosystems, each peak is treated as an independent growth cycle. For the case of multiple growth cycles in a phenological year, peak GS is defined per cycle with a cycle-specific threshold for the peak GS definition. For rain pulse-driven ecosystems (i.e., semi-arid savannas), subseasons such as peak GS are not defined, and the entire GS is used for the seasonal analysis.

\paragraph{Prescribing monthly seasonal knowledge}
In some evergreen broadleaf sites (i.e., low-latitude tropical forests and Australian sclerophyll forests), GPP is consistent all year round, making GPP-based season definition not suitable. In such cases, we defined GS as the months of the wet season, and peak GS as the middle third of the GS period. Phenological SoY is set so that a phenological year starts with the wet season followed by the dry season.

\vspace*{1em}

We manually check the GPP time series of all sites and categorize each site for the appropriate GS detection method. Additionally, we drop (phenological) years whose annual profiles clearly disagree with the multi-year average, or whose data are too noisy. The site-specific metadata for GS detection (including SoY, GS detection method, years to drop, GPP thresholds for GS, and season definition) are summarized in the provided `metadata.csv` file.

\subsection{SWC product selection}\label{app:SWC_evaluation}
In this work, soil moisture content (SWC) is used as an important variable that quantitatively reflects the soil water stress of an ecosystem. Unfortunately, SWC can be missing at many sites since it is auxiliary information. Hence, we opt for SWC data products from two possible options. The first option is in-situ SWC probe measurements provided by the flux tower data (henceforth referred to as in-situ). If multiple soil layer measurements are available, we select the top-soil data (i.e., within 10 cm from the soil surface). Note that in-situ data may not temporally align with ecosystem flux measurements if probe installation occurred after site establishment, limiting temporal data availability. The second option is simulated SWC data from three different bucket-type models (henceforth model SWC). The methods and data are adopted from \citep{stocker2018}, where we fix the water-holding capacity to 220 mm for all three models (SPLASH, SWBM, and ET-driven bucket). Model SWC is computed at a daily resolution and represents the ecosystem average value. Simulated SWC is available for 114 sites and the temporal data coverage is the same as the length of FLUXNET2015.

Although not used in the final analysis stage, it is worth mentioning another type of direct measurement that utilizes the cosmic-ray neutron sensing method implemented in the Cosmic-ray Soil Moisture Observing System (COSMOS) project (henceforth CRNS). CRNS products provide depth-averaged SWC at hectometer horizontal scale \citep{baroni2018}, which could be a more suitable indicator of ecosystem water stress compared to single-point SWC probes, considering the footprint size of an EC tower. The current COSMOS network is mostly concentrated in the USA and the UK, while it aims to actively increase its global coverage \citep{Zreda2012}. We collected CRNS products for 11 sites that are collocated with the flux tower sites used in this study. Since the COSMOS project was launched well after most of the flux tower sites, temporal alignment of CRNS products with the flux tower data is poor compared to other SWC product options, significantly limiting the available data period. For this reason, we only used CRNS data as a reference standard during the cross-consistency evaluation discussed in the following. 

As SWC is used as the primary indicator for the ecosystem-scale water stress, considerable attention is paid to selecting the best SWC product. This involves evaluating the cross-consistency of products for each site. For sites that have only one available SWC product type, no cross-product evaluation is performed. Otherwise, the SWC product selection process involves checking four evaluation points. First, SWC time series of each product are rescaled to [0, 1] using min-max normalization. Then all normalized time series are plotted together to compare trend features, namely (1) timing of the major drydown/rewetting events, (2) magnitude of the SWC drop/recovery during major drydown/precipitation events, and (3) length of major soil moisture plateaus. An additional time series evaluation feature is (4) the length of the data. The in-situ product is selected when its trend is consistent with at least one of the other products. We choose model SWC if in-situ data show significantly contrasting trend features to other products, given that at least two of the other products have similar trends. Also, model SWC product is preferred over in-situ product when the temporal coverage of in-situ product is shorter. When we cannot narrow down to one option, we retain both in-situ and model SWC and make the final selection during the process discussed in section 2.4.

For sites with only model SWC products available, all three products often show consistent trends, or alternatively, exhibit such diverse patterns that selecting the best option becomes difficult. In such cases, we filtered out the options that exhibit unphysical features (e.g. rewetting phase is too long). If no significant difference is observed, the ET-driven bucket model is preferred over SPLASH and SWBM models. The selected SWC product type for each site is presented in \tabref{tab:summary}, with the corresponding model type indicated for sites using model SWC.

\subsection{SWC drydown-event selection}
SWC dry-down is defined as a long period without rainfalls following a rainfall event, during which soil moisture decreases \citep{akbar2018, feldman2018, fu2022}. Dry-down events provide a natural experiment to evaluate ecosystem response as SWC declines (Fu et al. 2021). In this work, dry-down events are used for two purposes. First is to define an SWC threshold that represents the transition point between energy-limited and water-limited regimes. This is done by examining the relationship between evaporative fraction and SWC (discussed in section 2.4). The second is to investigate the degree of regulation on \Vcmaxst\ and \Gone\ as SWC declines, especially as ecosystem transitions from energy-limited to water-limited states. 

Identification of SWC dry-down events follows \citep{fu2022}, where a dry-down is defined as when SWC decreases consecutively for at least 10 days after rainfall. We calculate the daily sum of precipitation and check rainfall events with precipitation higher than 1st percentile of non-zero precipitation (i.e., precipitation of rainy days). SWC may not necessarily consecutively decrease during the dry-down due to the measurement error. Thus, we relaxed the definition of a consecutively decreasing part so that the dry-down detection algorithm ignores mild SWC fluctuation during the course of dry-down. We calculated Kendall-tau coefficient and its associated p-value to evaluate if the SWC shows monotonically decreasing trend. A period is considered as dry-down only if the coefficient (slope) is smaller than -0.3 and its p-value is less than 0.05. 

\subsection{Detecting energy vs. water limited regime}\label{app:EF-SWC}
We used evaporative fraction (EF), the ratio of latent heat flux to the sum of latent and sensible heat fluxes, to define energy-limited and water-limited regimes of the ecosystem using observation data. It is well documented that SWC directly constrains EF—with EF decreasing as SWC decreases—only when SWC drops below a critical SWC threshold (\SWCcrit) while SWC exerts no control over EF above this threshold. Using this criterion, ecosystem is categorized as water-limited for SWC below the critical value, and energy-limited for SWC above it. This EF-SWC relationship is characterized from a linear-and-plateau model following \citep{fu2022}. The model mathematically reads:

\begin{equation}
EF =
\begin{cases}
a + b(\mathrm{SWC} - \SWCcrit), & \text{if } \mathrm{SWC} < \SWCcrit, \\
a, & \text{if } \mathrm{SWC} \geq \SWCcrit .
\end{cases}
\label{eq:EF-SWC}
\end{equation}

where $a$ is the value of EF at the plateau (energy-limited stage), $b$ is the slope of the linear response phase (water-limited stage). Site-specific $a$, $b$ and \SWCcrit\ are estimated by fitting the function to daily-averaged daytime EF and daily-averaged SWC of a site during the dry-down events during peak-GS. We used \textit{scipy.optimize.curve\_fit} for the curve fitting.

Following data fitting, we visually inspected the results and classified them into three categories: (1) sites exhibiting a clear increasing-and-plateau EF-SWC relationship, indicating distinct water-limited and energy-limited regimes; (2) sites showing a linear EF-SWC relationship, suggesting the ecosystem remains consistently water-limited; and (3) sites where no detectable relationship exists. For sites in the second category, we assigned the critical threshold as the maximum observed SWC value, resulting in three bins in total. The third category typically occurs under three conditions: when ecosystems never experience water stress, when insufficient dry-down events are available for detection, or when EF and SWC data quality is inadequate. For these sites, we did not establish \SWCcrit\ and defined the six SWC bins for the full SWC range. 

Among the 135 sites analyzed, 67 sites (54\%) exhibited a clear water-stressed regime (Cases 1 and 2) based on the EF--SWC relationship. We acknowledge that, in reality, a larger number of sites are likely to experience water stress. One major limitation in detecting the characteristic increasing--plateau relationship is the insufficient number of EF--SWC data points associated with identified SWC drydown events. For sites where no clear relationship is detected (Case 3), the bottom two SWC bins are classified as the water-limited regime, while the remaining bins are treated as energy-limited.

\begin{figure}[pos=H]
    \centering
    \includegraphics[width=0.9\linewidth]{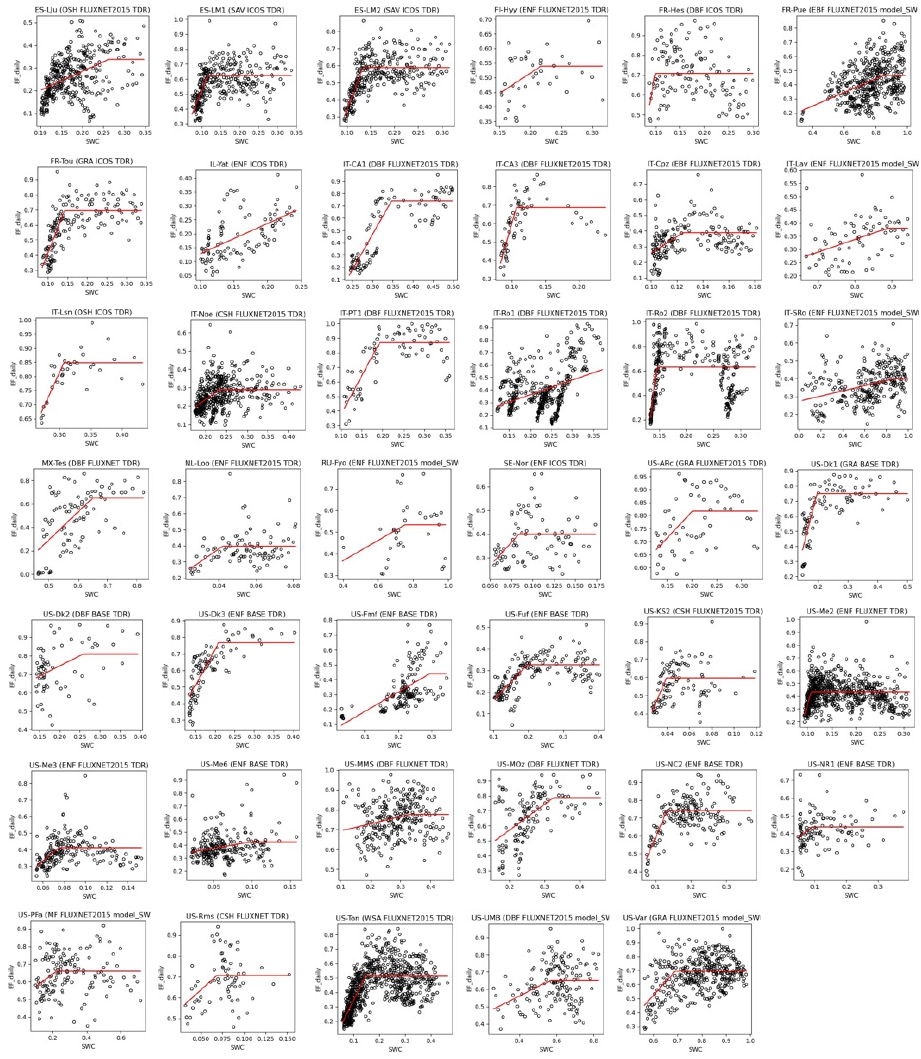}
    \caption{Fitted daily EF-SWC relationship during peak GS for 69 sites that showed clear water-limited response.}
    \label{fig:EF-SWC_1}
\end{figure}

\begin{figure}[pos=H]
    \centering
    \includegraphics[width=0.9\linewidth]{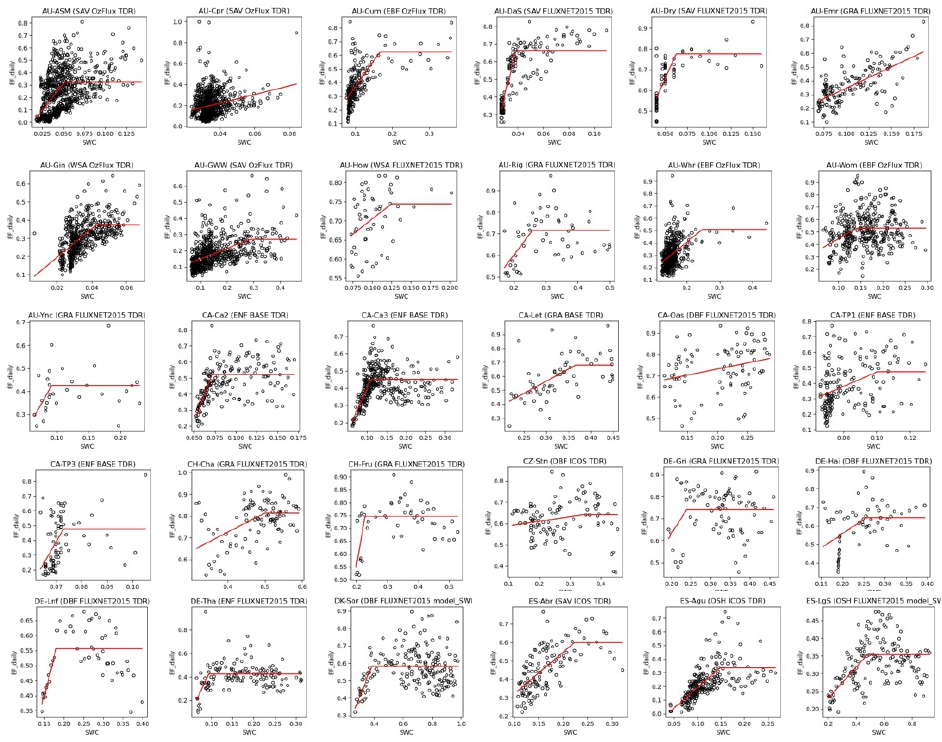}
    \caption{Fitted daily EF-SWC relationship, continued}
    \label{fig:EF-SWC_2}
\end{figure}

\subsection{Detecting light-saturated condition at ecosystem scale}\label{app:light-saturated}
In C3 plants, carbon assimilation is limited by two distinct physiological constraints. Light-limited response reflects ATP and NADPH availability from the light reactions, while the Rubisco-limited rate reflects the enzyme capacity of Rubisco (Ribulose-1,5-bisphosphate carboxylase/oxygenase) in the Calvin cycle. These different reactions are mathematically formulated following Farquhar-von Caemmerer-Berry (FvCB) model \citep{farquhar1980b}. In this work, we focus on \Vcmaxst, the rate of carboxylation by Rubisco standardized to a leaf temperature of $25\degC$, for the ecosystem’s biogeochemical capacity for carbon assimilation. \Vcmaxst{} is the key parameter used in Farquhar C3 photosynthesis model for light-saturated condition. In leaf gas exchange experiments, a light response curve is generated by varying the light intensity to identify light-saturated condition. However, this approach is not feasible for observational data where experimental manipulation is not possible. To define light-saturated conditions at the ecosystem scale from the observational data, we used the maximum photosynthetic assimilation rate of the ecosystem, $A_{max}$. $A_{max}$ appears in the rectangular hyperbolic light-response curve for the daytime GPP partitioning (\GPPDT), which reads:
\begin{equation}
    GPP = \frac{\alpha \beta SW_{in}}{\alpha SW_{in} + \beta}\label{eq:GPP_DT}
\end{equation}
where $SW_{in}$ is the incoming shortwave radiation, and $\alpha$ is the canopy-scale light use efficiency and quantifies the initial slope of the light-response curve. As $\alpha$ reaches to infinity, GPP asymptotically approaches $\beta$, the maximum CO2 uptake rate of the canopy under light saturation, which accounts for the downregulation due to atmospheric water stress, as shown in \eqnref{eq:Amax_VPD_limitation}.
\begin{equation}
    \beta =
        \begin{cases}
        \beta_0 \exp\left(-k (\mathrm{VPD} - \mathrm{VPD}_0)\right), & \mathrm{VPD} > \mathrm{VPD}_0 \\
        \beta_0, & \mathrm{VPD} \le \mathrm{VPD}_0
        \end{cases}\label{eq:Amax_VPD_limitation}
\end{equation}
We estimated the $\alpha$, $\beta_0$, and $k$ by fitting $SW_{in}$, \GPPDT and VPD to \eqnref{eq:GPP_DT} using a 4-day moving average window. $A_{max}$ is obtained by setting $SW_{in}$ to the maximum value observed at each site. Note that $\beta$ should theoretically represent the $A_{max}$, but in practice, we adjust this definition because setting incoming shortwave radiation to infinity would yield $A_{max}$ values that fall outside the realistic range of observed GPP. 
The light-saturated condition is defined as conditions when
\begin{equation}
    |A_{max}-\GPPDT|<\epsilon A_{max}
\end{equation}
where $\epsilon$ is set as 0.15. A key limitation of this GPP-based approach is that it may overlook periods when GPP is downregulated by environmental stressors other than VPD. To address this issue, we calculated the 5th percentile of the $SW_{in}$ that falls within the light-saturated regime using a 7-day rolling window. This weekly threshold value is used to define the light-saturated condition.

\subsection{Estimating aerodynamic conductance, $G_a$}\label{app:Ga}
Aerodynamic conductance for scalar ($G_a$) is calculated using Monin-Obukhov similarity theory (MOST). The equation reads,
\begin{equation}
    G_a =
        \frac{\kappa^2 u_m}
        {
        \left(
        \log\left(\frac{h_m - d}{z_{0c}}\right)
        - \Psi_C\left(\frac{h_m - d}{L}\right)
        + \Psi_C\left(\frac{z_{0c}}{L}\right)
        \right)
        \left(
        \log\left(\frac{h_m - d}{z_{0m}}\right)
        - \Psi_M
        + \Psi_M\left(\frac{z_{0m}}{L}\right)
        \right)
        }\label{eq:g_a}    
\end{equation}
where $\kappa$ is von Karman constant (set to 0.41, unitless), $u_m$ (m/s) represents the air flow velocity measured at the flux tower measurement height $h_m$ (m), $d$ is displacement height (m), set to two-thirds of the canopy height $h_c$. $z_{0c}$ and $z_{0m}$ are the roughness heights for thermal and momentum, respectively (set as $z_{0m}=0.1 h_c$ and $z_{0c}=0.1 z_{0m}$). $\Psi_C$ and $\Psi_M$ are stability correction functions for scalar and momentum, respectively. The stability correction functions reads:
\begin{equation}
\begin{aligned}
    \Psi_M &=
        \begin{cases}
        2 \log\left(\frac{1 + x}{2}\right)
        + \log\left(\frac{1 + x^2}{2}\right)
        - 2 \tan^{-1}(x)
        + \frac{x}{2}, & \zeta < 0 \\
        -5\zeta, & \zeta \ge 0
        \end{cases}, \\
    \Psi_C &=
        \begin{cases}
        2 \log\left(\frac{1 + x^2}{2}\right), & \zeta < 0 \\
        -5\zeta, & \zeta \ge 0
        \end{cases}
        \end{aligned}
    \label{eq:stability_correction_f}
\end{equation}
where $\zeta=(h_m -d)/L$ and $x=(1-16\zeta)^{0.25}$. L is the Obuhkov length scale, defined as
\begin{equation}
    L = -\frac{u_*^3 \theta_v \rho c_p}{\kappa g H_v}\label{eq:obuhkov_length_scale}
\end{equation}
where $u_*$ is friction velocity (m/s), $\theta_v$ is virtual potential temperature (m/s), $g$ is gravitational acceleration (m/$\mathrm{s}^2$), $H_v$ is virtual sensible heat flux (W/$\mathrm{m}^2$), approximated by $H_v=H(1+0.06q)$ where $q$ is the specific humidty.

\subsection{SWC sensitive \Gveg{} partitioning}
The total number of SWC quantile bins is six as default, set as 0-15th, 15th-30th, 30th-50th, 50th-70th, 70th-90th, 90th-100th percentiles, consistent with prior work \citep{novick2016, zhang2019}. If it fails for six bins due to distinct SWC density distribution, we reduced the total number of bins until it achieves SWC bins with even sizes. Sites with less than 3 SWC quantile bins were discarded. \Gveg{} partitioning is passed when $R^2>0.3$, otherwise \Gsoil{} and \Gveg{} are not defined for that SWC bin. To evaluate the pass-fail metric $R^2$, we first denoised the data by filtering out points with standardized residuals ($z$) greater than a threshold ($|z| > 3$, corresponding to the central 99.7\% range). If $R^2$ after denoising failed to pass the criteria, we reiterate the fitting process once using the filtered data and re-evaluate the $R^2$, again removing the outliers for the new fit. An example fitting result is shown in Fig. S6.

\subsection{Ensemble model configuration options}
\subsubsection*{Surface energy balance (SEB) correction}\label{sec:SEB_correction}
SEB non-closure is a general phenomenon and challenge across the flux tower sites \citep{wilson2002, stoy2013, mauder2024}, which is even more prominent at instantaneous (30 min or 1 hr) timescales \citep{stoy2013, reed2018}. In this study, turbulent heat fluxes are used to estimate \Gs, directly affecting key variables such as \Gone{} and \Vcmaxst{}. SEB closure is therefore critical, particularly because ecosystem conductance is derived using the Penman--Monteith equation, which assumes complete energy balance closure. Turbulent heat fluxes and \Gs{} are further used to estimate \Tc{} and \VPDl{}, complicating the interpretation of the dependencies. We tested the sensitivity of SEB non-closure to estimated \Vcmaxst{} by considering SEB closure as a configurable component within the ensemble framework. We considered four methodological options regarding how to attribute the residual of SEB closure at daily scale.

1. No correction made (denoted as 'no correction'). This is identical to attributing the residual entirely to the available energy ($R_{net}-G$) since we replaced the same term in Eq. 8 (main text) as the sum of turbulent fluxes.

2. Redistributing the half-hourly residuals by preserving the daily daytime Bowen ratio (Bowen ratio preserving, imbalance ratio $R^B$). The daily energy imbalance ratio for the $i^{th}$ day then is
\begin{equation}
R_i^{B} = 
\frac{\sum_{t \in \mathrm{daytime}} \paren{H_t + LE_t}}
{\sum_{t \in \mathrm{daytime}} \paren{R_{\mathrm{net},t} - G_t}},
\end{equation}
where the subdaily fluxes at time $t$ are summed up over the daytime. 

3. All residuals to $H$ ($H$-based, $R^H$). $R_{net}$, $G$ and $LE$ are assumed to be correctly measured, and the residual is entirely attributed to $H$. The energy imbalance ratio is
\begin{equation}
R_i^{H} = 
\frac{\sum_{t \in \mathrm{daytime}} H_t}
{\sum_{t \in \mathrm{daytime}} \paren{R_{\mathrm{net},t} - G_t - LE_t}},
\end{equation}

4. All residuals to $LE$ ($LE$-based, $R^{LE}$). $R_{net}$, $G$ and $H$ are assumed to be correctly measured, and the residual is entirely attributed to $LE$. The energy imbalance ratio reads
\begin{equation}
R_i^{LE} = 
\frac{\sum_{t \in \mathrm{daytime}} LE_t}
{\sum_{t \in \mathrm{daytime}} \paren{R_{\mathrm{net},t} - G_t - H_t}}.
\end{equation}

For all correction methods, sub-daily fluxes are adjusted to enforce energy balance closure by scaling with the corresponding imbalance ratio:
\begin{equation}
H_t^{\mathrm{corr}} = \frac{H_t}{R_i}, 
\qquad
LE_t^{\mathrm{corr}} = \frac{LE_t}{R_i}.
\end{equation}
SEB closure options are implemented as configurable components in \Gs{} estimation step (both in $G_a$ and \Gs{} estimation).

\subsubsection*{NEE partitioning}
EC flux tower provides direct measurement of net \carbon{} flux of ecosystem (net ecosystem exchange, NEE), which is a combined signal of gross primary production (GPP) and ecosystem respiration ($R_{eco}$). To account for uncertainties associated with this partitioning, we utilize two GPP products provided within the flux tower data, derived from nighttime (NT, \cite{reichstein2005}) and daytime (DT, \cite{lasslop2010}) partitioning methods. The NT approach estimates $R_{eco}$ from nighttime NEE under the assumption of negligible photosynthesis and extrapolates it to daytime conditions, whereas the DT approach separates GPP and respiration by fitting light-response relationships during daytime periods. These methods can yield systematically different GPP estimates due to their underlying assumptions and sensitivities to data quality. We considered the uncertainty of NEE partitioning method by treating GPP product selection as configurable options within the ensemble framework (with only \GPPNT{} available for OzFlux sites). The selected GPP product is then used consistently in both the one-point \Vcmaxst{} retrieval and the \Gveg{} partitioning steps.

\subsubsection*{\Tc{} estimation}
\Tc{} estimation options are implemented as configurable components in one-point \Vcmaxst{} inversion step. We tested the sensitivity of estimating \Tc{} to the output \Vcmaxst{} considering three different methods. Note that these methods uses big-leaf approach, thus the estimated \Tc{} represents a vertically averaged thermal state of a canopy. Aerodynamic- and radiative-based methods are considered alongside the poikilothermy assumption (\ie, $T_{c,\mathrm{aero}}$, $T_{c,\mathrm{LW}}$, and \Ta{}), as described below. The aerodynamic- and radiative-based canopy temperature estimates are defined as
\begin{equation}
T_{c,\mathrm{aero}} = \frac{H}{\rho c_p G_a} + \Ta{},
\end{equation}

\begin{equation}
T_{c,\mathrm{LW}} = \left[ \frac{1}{\epsilon \sigma} \left( LW_{\uparrow} - (1 - \epsilon) LW_{\downarrow} \right) \right]^{1/4},
\end{equation}
where $\epsilon$ is the emissivity derived from the MODIS emissivity product (MOD21A2), and $LW_{\uparrow}$ and $LW_{\downarrow}$ are the upward and downward longwave radiation measured at the tower level.

\subsubsection*{\Gveg{} modeling}
One issue with \Gs{} partitioning is that residuals may arise between the observed \Gs{} and the sum of modeled \Gsoil{} and \Gveg, indicating that the partitioning method fails to perfectly reproduce the observed \Gs. To account for this imbalance, we incorporated daily-scale \Gs{} imbalance correction as a configurable option within the ensemble model framework (i.e., corrected versus uncorrected). This option is implemented independently of the $m$-modeling choice addressed in Sec 2.3 in main text (i.e., fixed vs. fitted), resulting in a total of four modeling configurations for \Gveg{} partitioning step. The \Gs{} imbalance correction logic is analogous to the SEB closure correction, where the imbalance ratio $R$ for the $i^{th}$ day is:
\begin{equation}
    R_i^{G_s} =
    \frac{
    \sum_{t \in \mathrm{daytime}} \paren{\Gveg + \Gsoil}
    }{
    \sum_{t \in \mathrm{daytime}} G_{s,\mathrm{observed}}
    }
\end{equation}
and the half-hourly \Gnot{} and \Gone{} is corrected, divided by $R$:
\begin{align}
    G_{0,t}^{corr}&=G_{0,t}/R_i ,\\
    G_{1,t}^{corr}&=G_{1,t}/R_i.
\end{align}

\begin{figure}[pos=!htbp]
    \centering
    \includegraphics[width=1\linewidth]{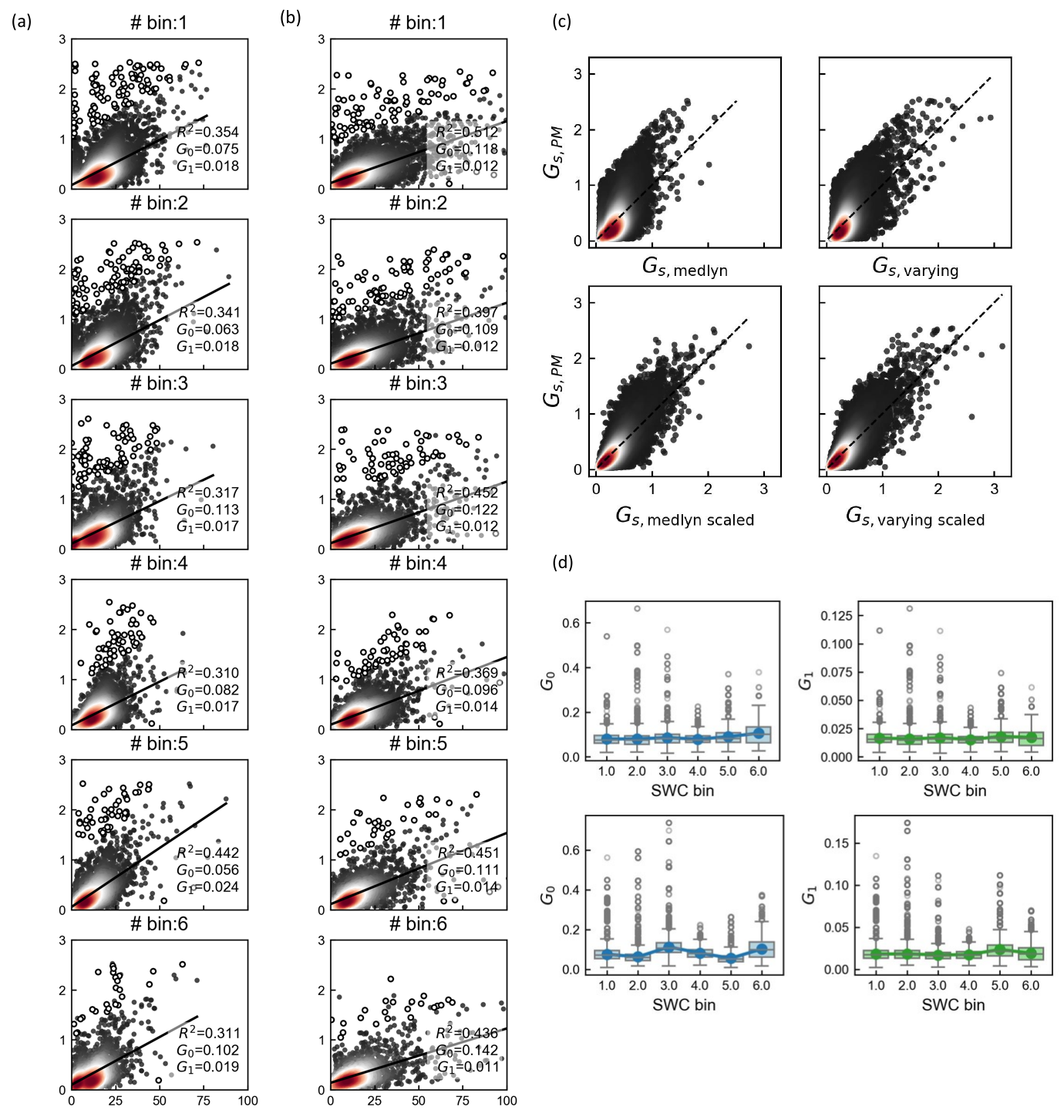}
    \caption{\Gveg{} partitioning results with different model configurations at IT-Ren site. (a-b) Gveg partitioning per SWC bin with different modeling configurations. Left is from uncorrected SEB with \GPPDT, right is from Bowen ratio-preserved SEB correction with \GPPNT. (c) Effect of residual correction method on reconstructing \Gs{} when $m=0.5$ (Medlyn model). Left is \Gs{} used for partitioning ($G_{s,PM}$) versus reconstructed \Gs{} with no residual correction, right is with residual correction.(d) Change in \Gnot{} (left) and \Gone{} (right) against SWC bin. line with dots represents the per-bin value without daily residual correction, and boxplot represents values from residual correction. Uncorrected SEB and \GPPDT{} is used for (c-d).}
    \label{fig:Gveg_fitting}
\end{figure}

Note that after the imbalance correction, perfect reproduction of observed \Gs{} at half-hourly resolution may not be possible because the correction is applied on a daily scale. This approach maintains resolution consistency with the target variables, \Gone{} and \Vcmaxst. \figref{fig:Gveg_fitting}.c shows improved residuals with the \Gs{} imbalance correction, but non-negligible degree of residual still exists at hourly scales after the correction.
An example of how different model configuration affects estimated \Gveg{}, \Gnot{} and \Gone{} is shown in \figref{fig:Gveg_fitting} for a sample site (IT-Ren).

\subsection{Ensemble weight gapfilling for ET partitioning}\label{app:weight_gapfilling}
The weighting-based ensemble averaging can, in principle, be extended to ET partitioning since vegetation and soil conductance are explicitly separated within the \Vcmaxst{} processing pipeline. However, direct application of linear weighting to upstream variables is not appropriate, as flux partitioning and subsequent corrections are performed through multiple nonlinear processing steps. As a result, linear weighting cannot be consistently applied to variables such as fluxes (i.e., $LE$, $H$, and GPP), \Gveg{}, and \Tc{}. Instead, the ensemble weighting scheme was applied to the ratio of daily sums of daytime $E$ to $T$ ($E:T$). For each ensemble member, half-hourly $E$ and $T$ were obtained by scaling ET using the conductance ratio $\Gsoil{}:\Gveg{}$. Daily $E:T$ for each ensemble member was then computed by aggregating half-hourly $E$ and $T$, partitioned from half-hourly ET using the corresponding $\Gsoil{}:\Gveg{}$ ratio. Note that the ensemble weights from \Vcmaxst{} evaluation step may required temporal gapfilling to be extended for ET partitioning.

Ensemble weights may be undefined on days when a given configuration fails to yield a valid \Vcmaxst{} estimate. However, such failures do not necessarily invalidate the underlying vegetation--soil conductance partitioning used to derive $T:\mathrm{ET}$. To ensure temporally continuous estimation of evapotranspiration partitioning, ensemble weights were gap-filled on days with no valid score information prior to ensemble averaging of $T:\mathrm{ET}$. Ensemble weights were first gap-filled using a nearest-neighbor approach within a $\pm 7$-day window to preserve short-term temporal coherence. For longer gaps, where no valid \Vcmaxst{} estimate was available, ensemble weighting for $T:\mathrm{ET}$ partitioning was performed at the group level, aggregating ensemble members by surface energy balance correction and GPP partitioning scheme. Group-level weights were then uniformly distributed among members within each group and renormalized.

\subsection{XGBoost modeling for understanding spatial drivers of methodological sensitivity}\label{app:sensitivity_model_inputs}
Here we provide details on the site-level metrics used as predictor variables in the XGBoost model for identifying the drivers of methodological sensitivity. The XGBoost model takes 25 input columns grouped into five categories--hydroclimatic, landscape, geographical, canopy structure, and vegetation type. Three metrics were used to characterize site aridity and water-stress conditions. The aridity index was defined as the ratio of mean annual net radiation to mean annual precipitation, $\overline{R_{\mathrm{net}}}/\overline{P}$. The site mean EF was computed from daytime daily averages and then averaged over the growing season. The indicator variable \texttt{is\_water\_stressed} was used to represent detectable water-stress behavior inferred from the EF--SWC relationship: it was assigned a value of 1 when a critical soil moisture threshold, \SWCcrit{}, was identified, and 0 otherwise. Other climatological features include mean $R_{\mathrm{net}}$, $T_{air}$ statistics (mean, IQR, maximum). Landscape configuration metrics were derived from the MODIS vegetation continuous fields product (MOD44B). The vegetation fraction, $f_{\mathrm{plant}}$, was defined as the sum of tree-like and non-tree-like vegetation fractions, $f_{\mathrm{plant}} = f_{\mathrm{tree}} + f_{\mathrm{nontree}}$, which is identical as $ 1 - f_{\mathrm{nonveg}}$. Landscape heterogeneity was quantified using a Herfindahl--Hirschman index (HHI), defined as $\mathrm{HHI} = f_{\mathrm{tree}}^2 + f_{\mathrm{nontree}}^2 + f_{\mathrm{nonveg}}^2$. Values of HHI approaching unity indicate more homogeneous land-cover composition, whereas values approaching one third indicate greater heterogeneity among the three landscape components. Geographical features include latitude, longitude (degrees), and elevation (m). Canopy structure features contains canopy height (m) and LAI statistics (median, IQR, and maximum). Lastly, vegetation type takes nine PFT variables into nine one-hot encoded columns, including PFT\_DBF, PFT\_ENF, PFT\_EBF, PFT\_MF, PFT\_SAV, PFT\_WSA, PFT\_OSH, PFT\_CSH, and PFT\_GRA.

For the four methodological groups (SEB closure, NEE partitioning, \Tc{} estimation, and \Gveg{} modeling), separate XGBoost regression models were fitted using their respective variance-based sensitivity (see 2.6 in the main text). All models are trained to minimize the mean squared error using the histogram-based tree algorithm. Choices of hyperparameters for each regressor are summarized in \tabref{tab:xgboost_parameters}. 

\begin{table}[pos=H]
\centering
\caption{XGBoost hyperparameters used for each methodological category. All models used a squared-error objective and histogram-based tree construction, with no L1 regularization, row and predictor sampling fractions of 1.0, and a random seed of 4147.}
\label{tab:xgboost_parameters}
\begin{tabular}{lcccc}
\hline
Parameter & SEB closure & NEE partitioning & \Tc{} estimation & \Gveg{} modeling \\
\hline
Number of trees      & 150  & 100   & 100  & 200  \\
Maximum tree depth   & 3    & 3     & 3    & 4    \\
Learning rate        & 0.05 & 0.075 & 0.05 & 0.05 \\
L2 regularization    & 30   & 25    & 5    & 25   \\
Minimum child weight & 5    & 5     & 3    & 10   \\
\hline
\end{tabular}
\end{table}

Predictive performance was evaluated using shuffled 5-fold cross-validation (CV) \tabref{tab:cross_validation}. We calculated pooled out-of-fold (oof) $R^2$ from model prediction (model oof $R^2$ in \tabref{tab:cross_validation}) and compared it against baseline (i.e., pooled oof $R^2$ from training-mean, baseline oof $R^2$ in \tabref{tab:cross_validation}). Model performance is better than baseline for all methodological categories, but the predicted pooled oof $R^2$ has low score especially for SEB closure and NEE partitioning. We additionally tested an environmentally stratified splitting scheme to assess whether predictive performance depended on random fold composition, while ensuring that similar site environments were represented across training and validation sets. We used average-linkage hierarchical clustering based on geographical location, elevation, air temperature, and PFT, while limiting the maximum group size to 10. Clustering produced 30 groups: 15 containing 5–10 sites (105 sites in total), whose members were distributed across the five validation folds, and 15 containing fewer than five sites (29 sites in total), which were retained exclusively for training. With stratified folding, model performance did not improve, except for \Tc{} estimation category. Therefore, we used the calibrated hyperparameters from the random fold CV results for the following SHAP analysis.

\begin{table}[pos=H]
\centering
\caption{Cross-validation performance of the XGBoost models under random and environmentally stratified five-fold splitting. Model OOF $R^2$ and mean absolute error (MAE) were calculated by pooling predictions for held-out sites across the five folds. Baseline OOF $R^2$ was calculated using the corresponding training-fold mean response as the prediction for each held-out site. $n$ denotes the number of evaluated sites with available responses.}
\label{tab:cross_validation}
\begin{tabular}{llrrrr}
\hline
CV scheme & Methodological category & $n$ & Model oof $R^2$ & Baseline oof $R^2$ & MAE \\
\hline
Random & SEB closure      & 131 &  0.087 & -0.013 & 0.245 \\
       & NEE partitioning & 126 &  0.093 & -0.048 & 0.180 \\
       & \Tc{} estimation & 134 &  0.168 & -0.008 & 0.157 \\
       & \Gveg{} modeling & 134 &  0.159 & -0.008 & 0.080 \\
\hline
Environmental & SEB closure      & 104 &  0.003 & -0.011 & 0.267 \\
              & NEE partitioning &  98 & -0.003 & -0.028 & 0.183 \\
              & \Tc{} estimation & 105 &  0.215 & -0.015 & 0.156 \\
              & \Gveg{} modeling & 105 &  0.120 & -0.017 & 0.078 \\
\hline
\end{tabular}
\end{table}

\begin{figure}[pos=H]
    \centering
    \includegraphics[width=1\linewidth]{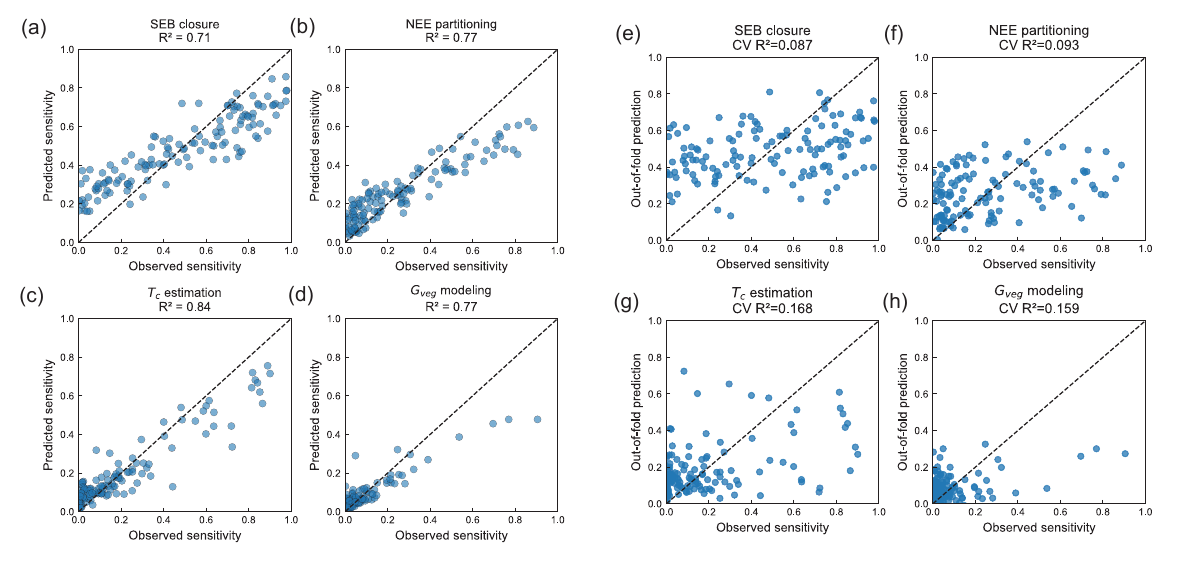}
    \caption{Prediction skill of XGBoost models for site-specific relative sensitivity of four methodological categories; SEB closure (a, e), NEE partitioning (b, f), \Tc{} estimation (c, g), and \Gveg{} modeling (d, h). Panels (a–d) show in-sample predictions from models fitted to all available labeled sites for each category, used for SHAP value evaluation. Panels (e–h) show pooled out-of-fold predictions from random five-fold cross-validation, with each site predicted by a model trained without that site. Black dashed line represents the 1:1 line.
    }
    \label{fig:cross_validation}
\end{figure}

\begin{figure}[pos=H]
    \centering
    \includegraphics[width=0.9\linewidth]{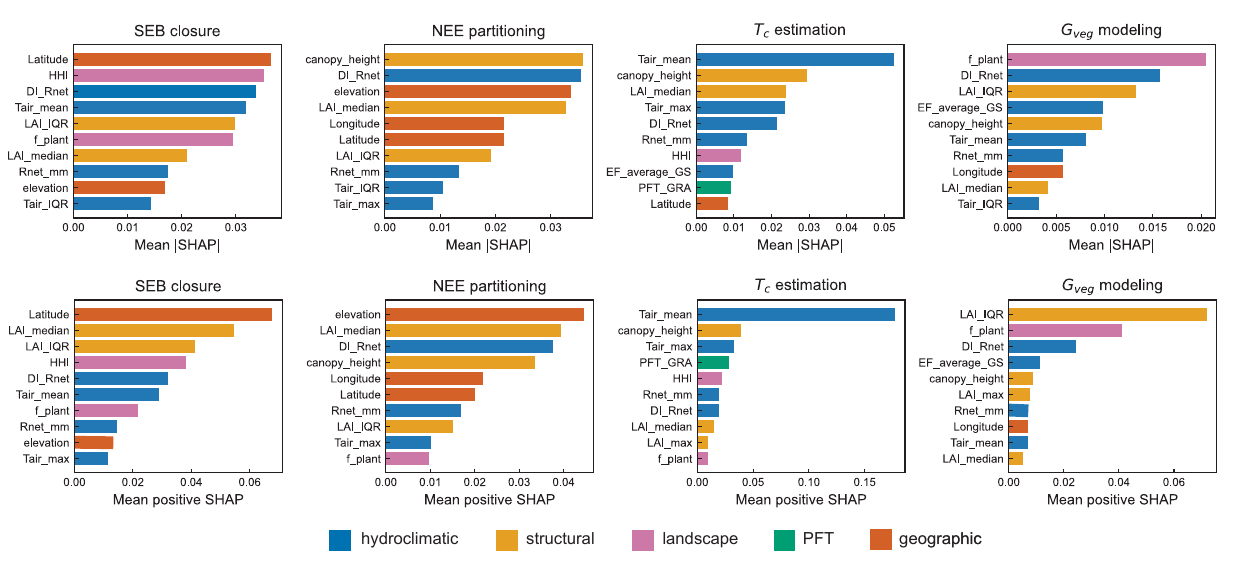}
    \caption{Top 10 features ranked by (top) mean absolute SHAP and (bottom) mean positive SHAP for each methodological categories, from left to right, surface energy balance closure, NEE partitioning, canopy temperature modeling, and \Gveg{} modeling.}
    \label{fig:SHAP}
\end{figure}

\begin{figure}[pos=H]
    \centering
    \includegraphics[width=0.8\linewidth]{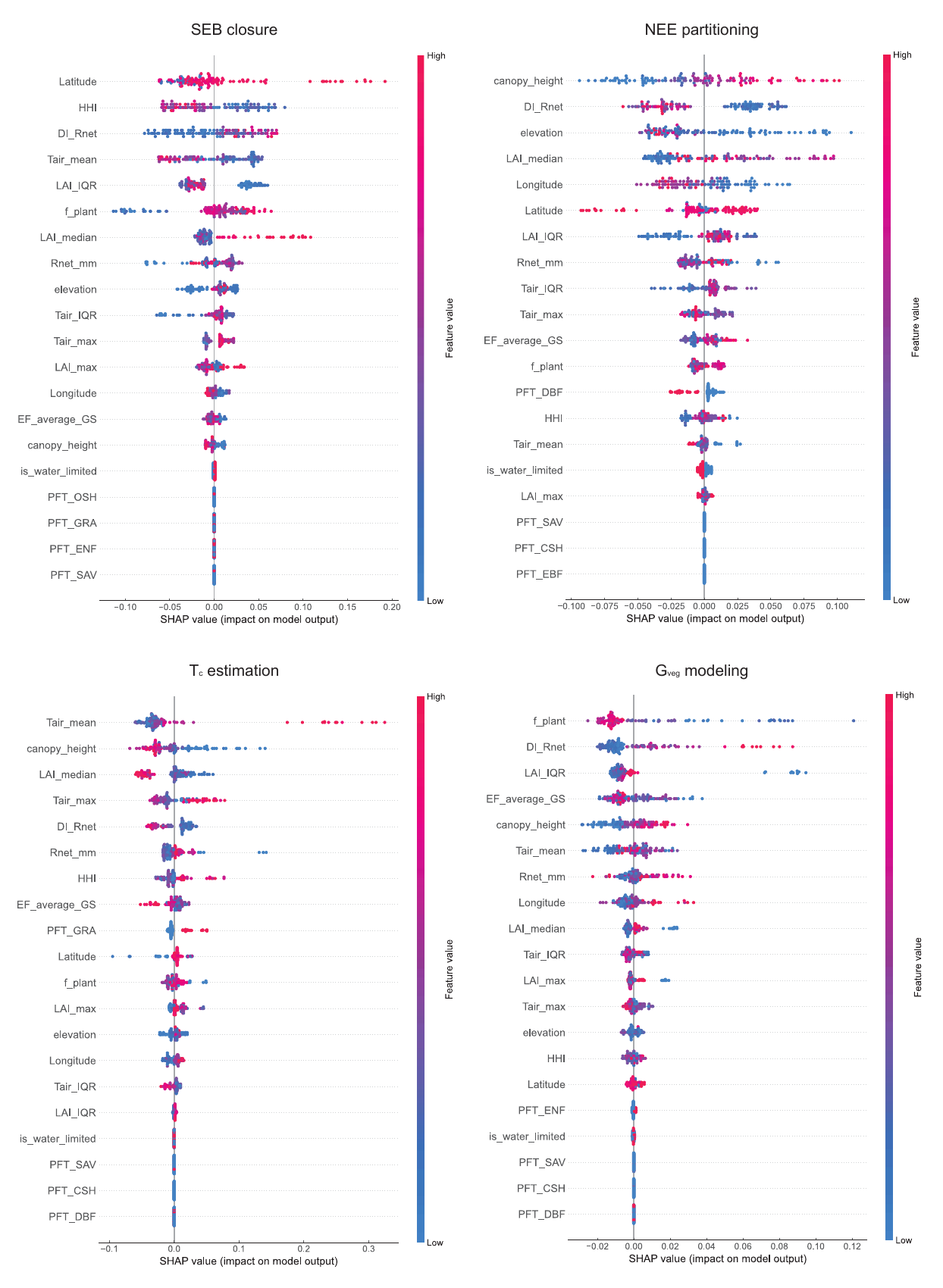}
    \caption{Beeswarm plot of SHAP values of feature importance for modeling option sensitivity of four methodological categories.}
    \label{fig:beeswarm}
\end{figure}

For SHAP analysis, we fitted a final XGBoost model for each methodological category using all sites (i.e., without splitting train and test data) and applied TreeSHAP \citep{lundberg2020} to quantify each predictor's contribution to the fitted model predictions. Positive SHAP values indicate contributions toward higher predicted methodological sensitivity relative to the model's expected prediction, suggesting that the associated feature contributes to higher methodological sensitivity. We calculated the mean absolute SHAP value and mean positive SHAP value (i.e. averaging SHAP values that are positive) (\figref{fig:SHAP}), and additionally used beeswarm plot (\figref{fig:beeswarm}) to assess the direction and variability of these contributions. 

Sensitivity to SEB closure is primarily controlled by latitude, landscape (HHI and $f_{plant}$), structural ($\text{LAI}_{median}$ and $\text{LAI}_{IQR}$), dryness index (DI), and mean \Ta{}. Higher sensitivity is associated with lower mean \Ta{} and HHI, higher DI and $f_{plant}$, and higher $\text{LAI}_{median}$ but lower $\text{LAI}_{IQR}$. Some high-latitude sites also show particularly large positive SHAP values. Togeether, these patterns suggest that the choice of SEB closure scheme could be particularly important at colder, drier sites with heterogeneous landscapes, and have high vegetation biomass with mild seasonality. NEE partitioning is most sensitive in productive systems with high biome productivity; $h_c$ and $\text{LAI}_{median}$ are the top features with positive association, whereas DI and elevation have negative associations. These patterns suggest greater sensitivity under conditions favorable for ecosystem production and reduced sensitivity under less favorable conditions. Latitude and longitude also rank highly, although their SHAP patterns do not have a straightforward physical interpretation. Choice of \Tc{} modeling is important for sites with higher mean and maximum \Ta, lower canopy height and $\text{LAI}_{median}$, lower DI and high HHI (i.e. homogeneous landscape). Also, \Tc{} modeling option has high sensitivity for grasslands; of the 17 sites where \Tc{} estimation is the dominant methodological category, 8 (47\%) are grasslands. Finally, for sensitivity to \Gveg{} modeling, lower $f_{plant}$ and high DI are associated with large positive SHAP values.

\subsection{Validation of the ensemble T:ET product}
In the proposed one-point \Vcmaxst{} inversion pipeline, \Gveg{} partitioning (i.e., fitting \Gveg{} and \Gsoil{} from \Gs) step provides half-hourly (or hourly) T:ET from Eq. 13 and Eq. 14 in the main text. Applying the same ensemble weighting averaging with 7-day window moving averaging as done for \Vcmaxst{} provides daily T:ET. We validated this ensemble T:ET product against the sap flow measurement from SAPFLUXNET database \citep{poyatos2021}. Sub-daily sap flow measurements were upscaled to daily stand-level transpiration (\Tsap) following \citep{nelson2020}, with the modification that only daytime sap flow was considered to ensure consistency with transpiration estimates derived from EC measurements. Sub-daily sap flow data were first aggregated to daily totals for each tree, retaining only days with sufficient temporal coverage. Sap flow was then normalized by tree basal area and averaged at the species level. Species-level values were scaled to the stand using species-specific basal area fractions and subsequently summed across species to obtain stand-level transpiration. We selected five sites for validation; FR-Fon, US-UMB, FR-Pue, AU-Cum, and CA-TP4. 

\begin{figure}[pos=H]
    \centering
    \includegraphics[width=1\linewidth]{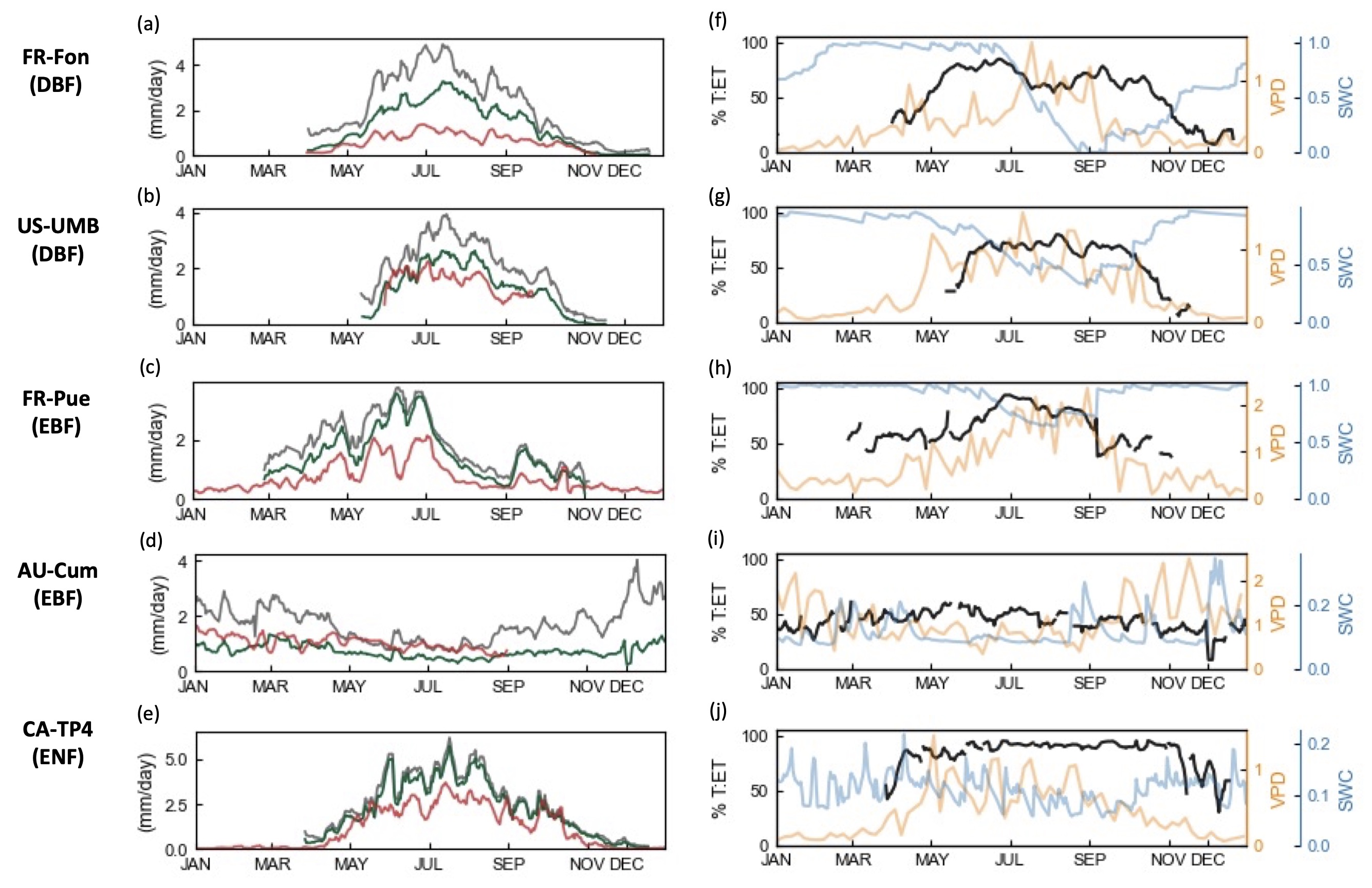}
    \caption{Site-level comparison of transpiration and evapotranspiration across representative sites. (a–e) Time series of sap flow–derived transpiration ($T_{sap}$), ensemble one-point transpiration ($T$), and measured evapotranspiration (ET). (f–j) Corresponding ensemble transpiration fraction (T:ET). In (a–e), black lines denote $T_{sap}$, red lines denote ensemble one-point $T$, and green lines denote ET. In (f–j), black lines denote ensemble T:ET. Blue and orange lines indicate soil water content (SWC) and vapor pressure deficit (VPD), respectively.}
    \label{fig:sapfluxnet_validation}
\end{figure}

\begin{table}[pos=H]
\centering
\renewcommand{\arraystretch}{0.85}
\setlength{\tabcolsep}{5pt}
\caption{Summary statistics of the comparison against stand-level transpiration derived from SAPFLUXNET ($T_{\mathrm{sap}}$) for the ensemble one-point transpiration ($T$) and measured evapotranspiration (ET) at five co-located sites. Reported are mean annual $R^2$ ($R^2_{\mathrm{mean}}$), minimum and maximum annual $R^2$ across years, and multi-year mean bias ($T - T_{\mathrm{sap}}$ and $\mathrm{ET} - T_{\mathrm{sap}}$).}
\label{tab:T_R2}
\begin{tabular}{lccccccccc}
\toprule
Site & $n_{\mathrm{years}}$ & $R^2_{T,\mathrm{mean}}$ & $R^2_{T,\mathrm{min}}$ & $R^2_{T,\mathrm{max}}$ 
& $R^2_{\mathrm{ET},\mathrm{mean}}$ & $R^2_{\mathrm{ET},\mathrm{min}}$ & $R^2_{\mathrm{ET},\mathrm{max}}$ 
& Bias$_{T,\mathrm{mean}}$ & Bias$_{\mathrm{ET},\mathrm{mean}}$ \\
\midrule
AU-Cum & 1  & 0.44  & --    & --    & 0.532 & --    & --    & -0.417 & 0.416 \\
CA-TP4 & 5  & 0.583 & 0.426 & 0.752 & 0.592 & 0.428 & 0.767 & 1.329  & 1.588 \\
FR-Fon & 9  & 0.701 & 0.569 & 0.817 & 0.723 & 0.583 & 0.833 & 0.737  & 1.53 \\
FR-Pue & 13 & 0.582 & 0.232 & 0.782 & 0.604 & 0.23  & 0.826 & 0.62   & 0.963 \\
US-UMB & 4  & 0.511 & 0.417 & 0.564 & 0.502 & 0.437 & 0.54  & 0.223  & 1.072 \\
\bottomrule
\end{tabular}
\end{table}

\begin{figure}[pos=H]
    \centering
    \includegraphics[width=0.5\linewidth]{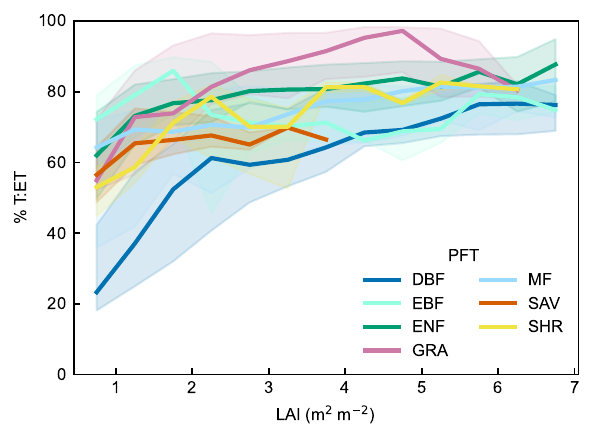}
    \caption{Relationship between the ratio of transpiration to evapotranspiration (T:ET) vs. leaf area index (LAI) across plant functional types (PFTs). Within each PFT, T:ET is grouped by LAI bins; solid line represents medians and shaded bands denote the interquartile range. SHR denotes shrublands (open and closed), and SAV includes savanna and woody savanna.}
    \label{fig:TET_LAI}
\end{figure}

Partitioned transpiration (\Tonepoint) was derived from uncorrected evapotranspiration (ET) using a weighted ensemble estimate of T:ET, and evaluated against stand-level transpiration (\Tsap) upscaled from sap flow measurements from the SAPFLUXNET database.

Across sites, T:ET exhibited substantial seasonal variability (\figref{fig:sapfluxnet_validation}f-j), ranging from approximately 20\% during early canopy development to 80\%, and up to $\sim$90\% at CA-TP4 during peak growing season. Most sites showed a pronounced seasonal cycle, with T:ET increasing during green-up, peaking at maximum canopy development, and declining toward senescence. This seasonal pattern was particularly evident in deciduous broadleaf forest (DBF) sites. In contrast, evergreen broadleaf forest (EBF) sites, such as AU-Cum, exhibited relatively flat T:ET throughout the year.

The observed seasonality of T:ET was strongly linked to canopy development and closely followed an exponential relationship with leaf area index (LAI), consistent with the form \( T:ET = a \exp(b \cdot LAI ) \) reported by \cite{wei2017} (\figref{fig:TET_LAI}). This relationship held across most plant functional types (PFTs), except for evergreen forests, where T:ET was constant across LAI. Overall, the cross-site scaling of T:ET with LAI was consistent with previous studies \citep{wei2017, nelson2020}, indicating that the partitioning framework captures key structural controls on evapotranspiration.

Despite the noticeable contribution of $E$ to $ET$ during the growing season inferred from T:ET, \Tonepoint{} was often higher than \Tsap, particularly during peak growing season. This discrepancy was most pronounced at sites such as FR-Fon and FR-Pue, where a consistent gap between \Tonepoint{} and \Tsap{} was observed.

A closer examination of site-level dynamics revealed that \Tonepoint{} did not always reproduce short-term responses observed in \Tsap. For example, at FR-Fon, a decline in T:ET{} was observed during a period of soil moisture depletion from mid-June to mid-July. However, this reduction was insufficient to offset concurrent increases in $ET$, resulting in increasing \Tonepoint, whereas \Tsap{} decreased over the same period. Similar inconsistencies were observed at other sites, suggesting that short-term responses of T:ET{} to soil moisture and atmospheric demand were conditional and not uniformly captured across environments.

Table S4 shows that at the daily scale, correlation coefficients ($R^2$) between \Tonepoint{} and \Tsap{} ranged from approximately 0.5 to 0.8 across site-years. Improvements in $R^2$ relative to observed $ET$ were generally negligible and in some cases slightly lower. Although localized reductions in T:ET{} were occasionally associated with soil moisture decline and increased VPD, these responses were not consistent across sites and were often secondary to the dominant influence of $ET$ variability (\figref{fig:sapfluxnet_validation}). This suggests that the partitioning primarily reflects canopy structural controls rather than strong short-term hydrological sensitivity.

Overall, the T:ET{} product derived from the one-point method exhibited physically reasonable behavior and consistency with established canopy-scale relationships. However, notable discrepancies between \Tonepoint{} and \Tsap{} remained. These differences can be attributed to two primary factors. First, uncertainties in eddy covariance measurements, particularly in latent heat flux ($LE$), directly propagate into $ET$ and thus dominate the magnitude of \Tonepoint, even when T:ET{} is modulated. Second, sap flow--derived transpiration may be systematically underestimated during daytime due to both methodological and physiological factors. Sap flow reflects water transport within the xylem and is subject to delays associated with hydraulic transport and internal stem water storage. Applying the same daytime filtering criteria to both EC flux data and sap flow data may therefore exclude portions of sap flow associated with post-sunset refilling processes. In addition, stand-level upscaling based on basal area from a limited number of sampled trees could introduce further uncertainty.

\FloatBarrier
\newpage
\section{Supplementary figures}

\begin{figure}[pos=!htbp]
    \centering
    \includegraphics[width=0.8\linewidth]{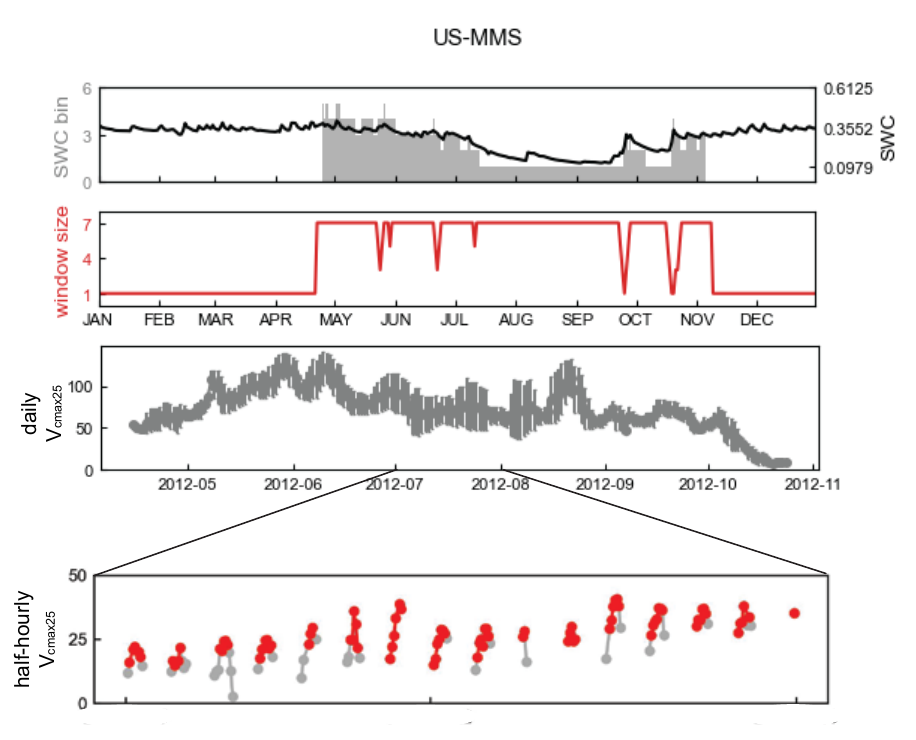}
    \caption{Example of obtaining daily \Vcmaxst{} from half-hourly one-point measurement (US-MMS, 2012). Top panel shows the time series of SWC and corresponding SWC bin, and the second panel is the size of moving window determined by the change in SWC bin. The bottom panel shows the full half-hourly \Vcmaxst{} (gray) and at light-saturated condition (red). Third panel is the mean and standard deviation of daily \Vcmaxst{} from the moving-averaged \Vcmaxst{} at light saturated condition. Model configuration is (no SEB correction, \GPPDT, no $m$-fitting x no residual correction, and $T_c=T_a$).}
    \label{fig:Vcmax_upscaling}
\end{figure}

\begin{figure}[pos=!htbp]
    \centering
    \includegraphics[width=1\linewidth]{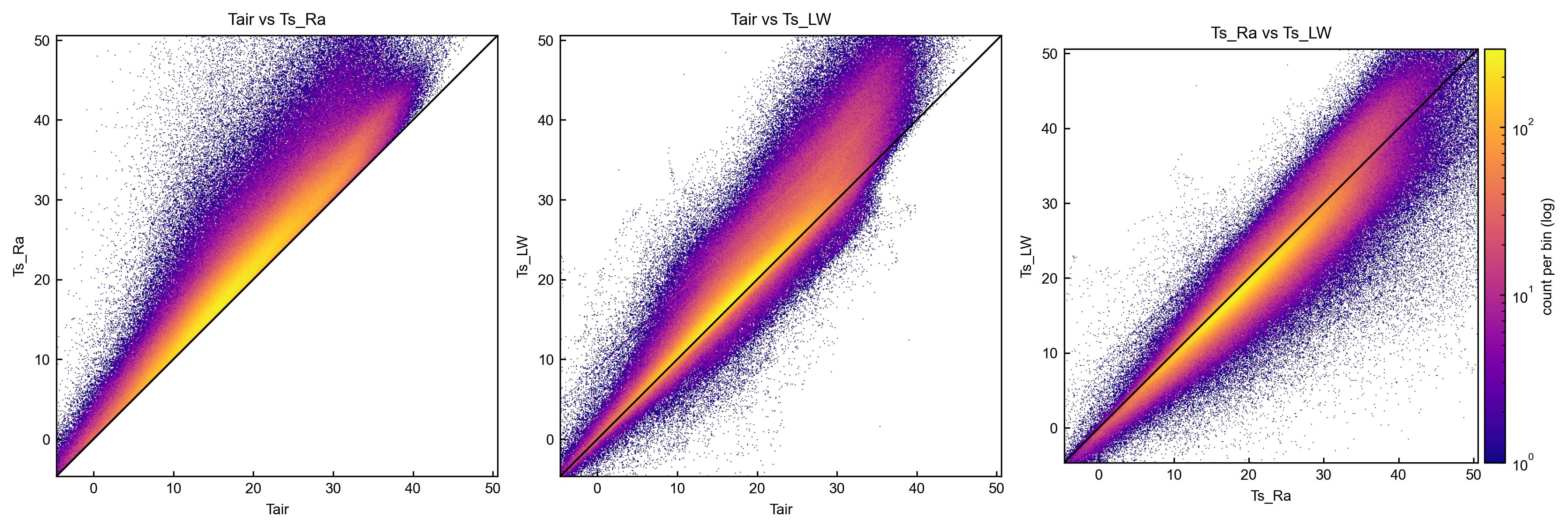}
    \caption{Comparison of different $T_{canopy}$ estimations, aggregated across 135 sites.}
    \label{fig:Tc_scatter}
\end{figure}

\begin{figure}[pos=!htbp]
    \centering
    \includegraphics[width=1\linewidth]{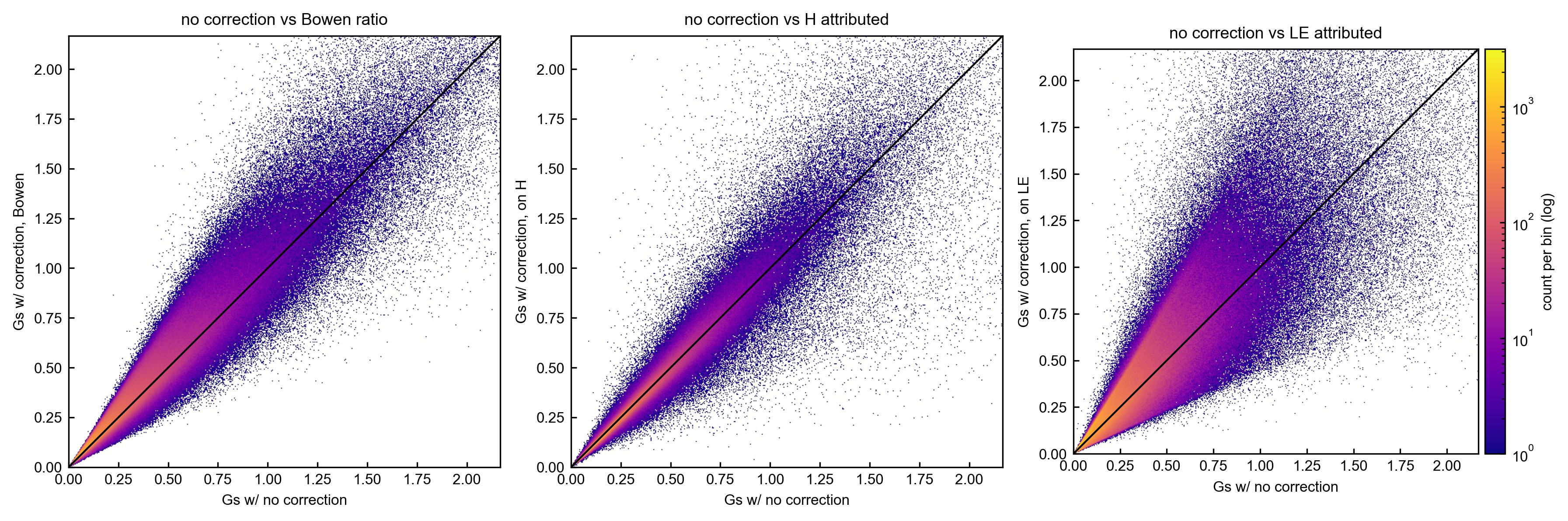}
    \caption{Comparison of \Gs{} from different SEB correction methods, aggregated across 135 sites.}
    \label{fig:Gs_scatter}
\end{figure}

\begin{figure}[pos=!htbp]
    \centering
    \includegraphics[width=1\linewidth]{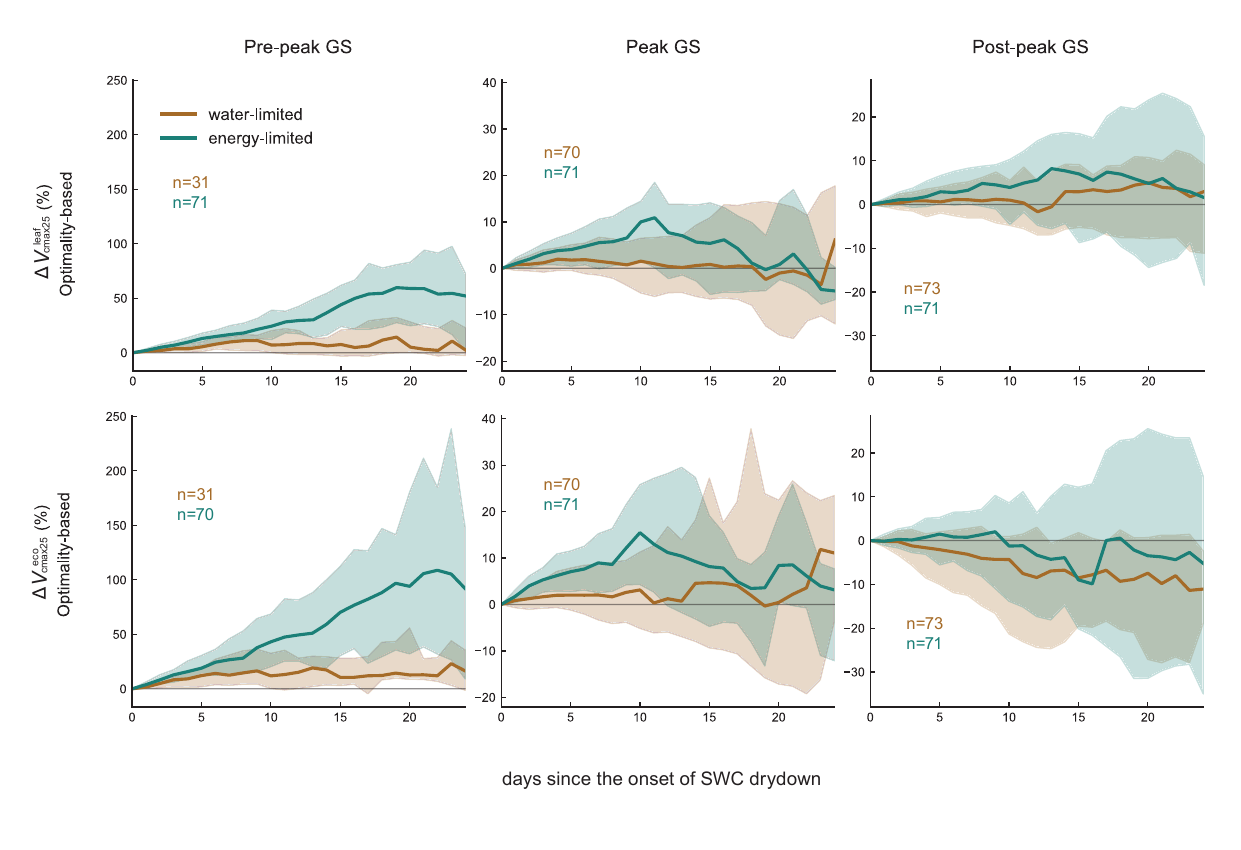}
    \caption{Optimality \Vcmaxst{} (top row: leaf-level, bottom row: ecosystem-level) response to soil water content (SWC) drydown, grouped by phenological stage (pre-peak, peak, and post-peak growing season). The x-axis shows days since the onset of SWC drydown, and the y-axis shows the relative change (\%) in \Vcmaxst{} from its value at drydown onset. The top row presents estimates from the ensemble one-point method, and the bottom row shows optimality-based estimates. Curves represent the ensemble of individual drydown events; solid lines denote the median response, and shaded envelopes indicate the interquartile range (25th–75th percentiles). Results are separated into water-limited (brown) and energy-limited (green) regimes. Numbers indicate the sample size (number of drydown events) in each panel.}
    \label{fig:Vcmax_optimality_drydown}
\end{figure}

\begin{figure}[pos=!htbp]
    \centering
    \includegraphics[width=0.57\linewidth]{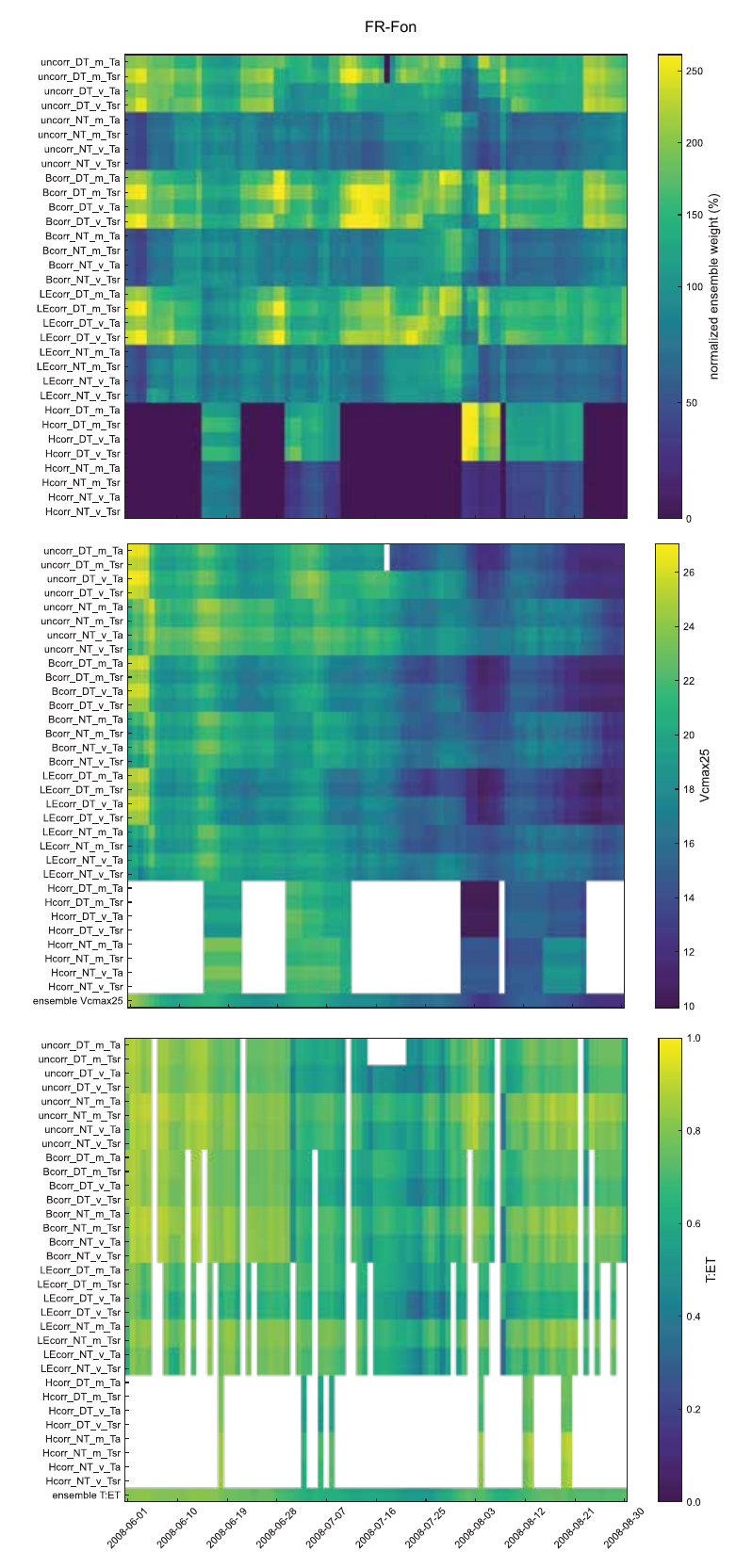}
    \caption{Heatmap comparing the variation across different ensemble configurations along with time, from peak GS in year of 2008, FR-Fon site (a) normalized ensemble weights (i.e. divided by number of total configurations), (b) daily \Vcmaxst and (c) daily T:ET}
    \label{fig:FR-Fon_heatmap}
\end{figure}

\begin{figure}[pos=!htbp]
    \centering
    \includegraphics[width=1\linewidth]{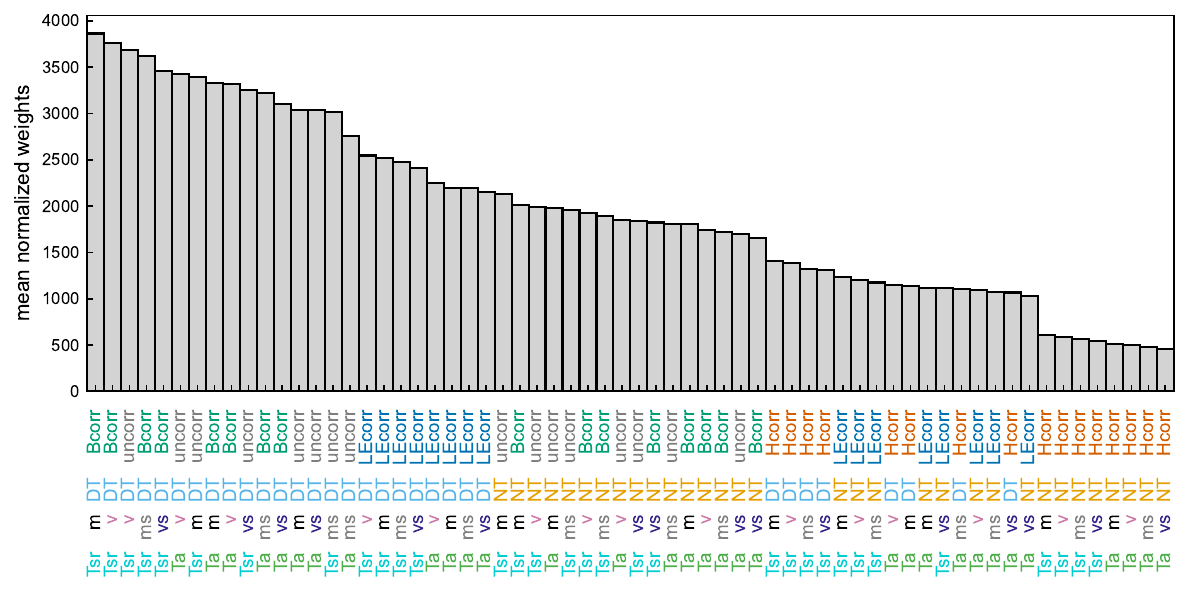}
    \caption{Ranked mean normalized ensemble weights and their associated model configurations (FR-Fon).}
    \label{fig:FR-Fon_rank}
\end{figure}

\begin{figure}[pos=!htbp]
    \centering
    \includegraphics[width=1\linewidth]{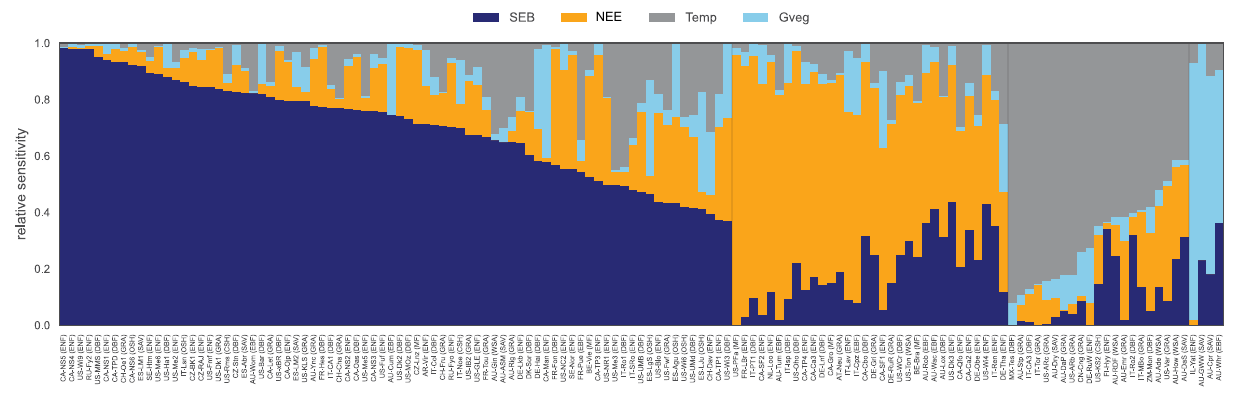}
    \caption{Relative sensitivity of four methodological category to model predictions across 135 sites. Stacked bars show the relative sensitivity of surface energy balance option (SEB), NEE partitioning (NEE), \Gveg{} modeling option (\Gveg), and $T_{c}$ modeling option (Temp) to the total signal at each site. Sites are ordered along the x-axis according to the most dominant option, transitioning from SEB-dominated, NEE-dominated, Temp-dominated, and \Gveg-dominated regimes. Colors denote SEB (blue), NEE (orange), \Gveg{} (light blue), and Temp (gray).}
    \label{fig:relative_sensitivity_bar}
\end{figure}

\begin{figure}[pos=!htbp]
    \centering
    \includegraphics[width=0.7\linewidth]{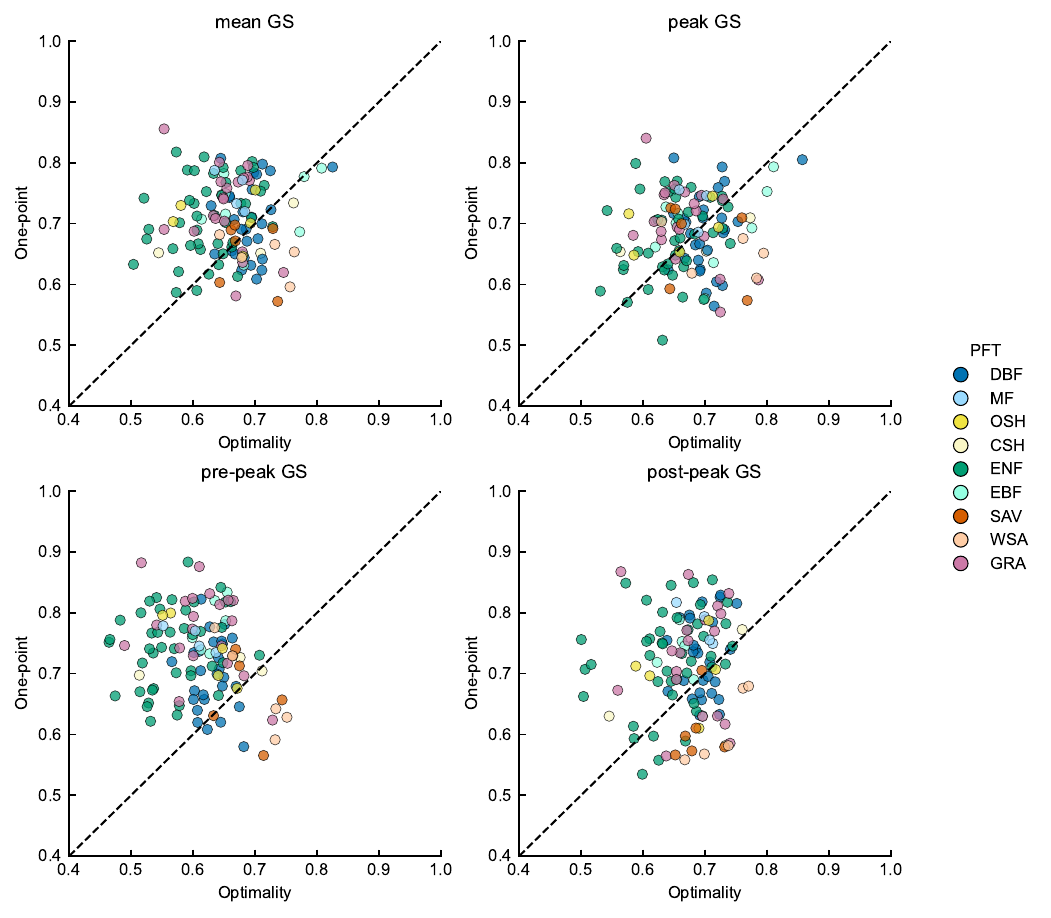}
    \caption{Comparison of site-mean $c_i/c_a$ estimated from optimality theory (x-axis) and the one-point method (y-axis) for growing season (mean GS), peak GS, pre-peak GS, and post-peak GS. Points are colored by plant functional type (PFT), and the black dashed line represents the 1:1 line.}
    \label{fig:chi_bias}
\end{figure}

\begin{figure}[pos=!htbp]
    \centering
    \includegraphics[width=0.97\linewidth]{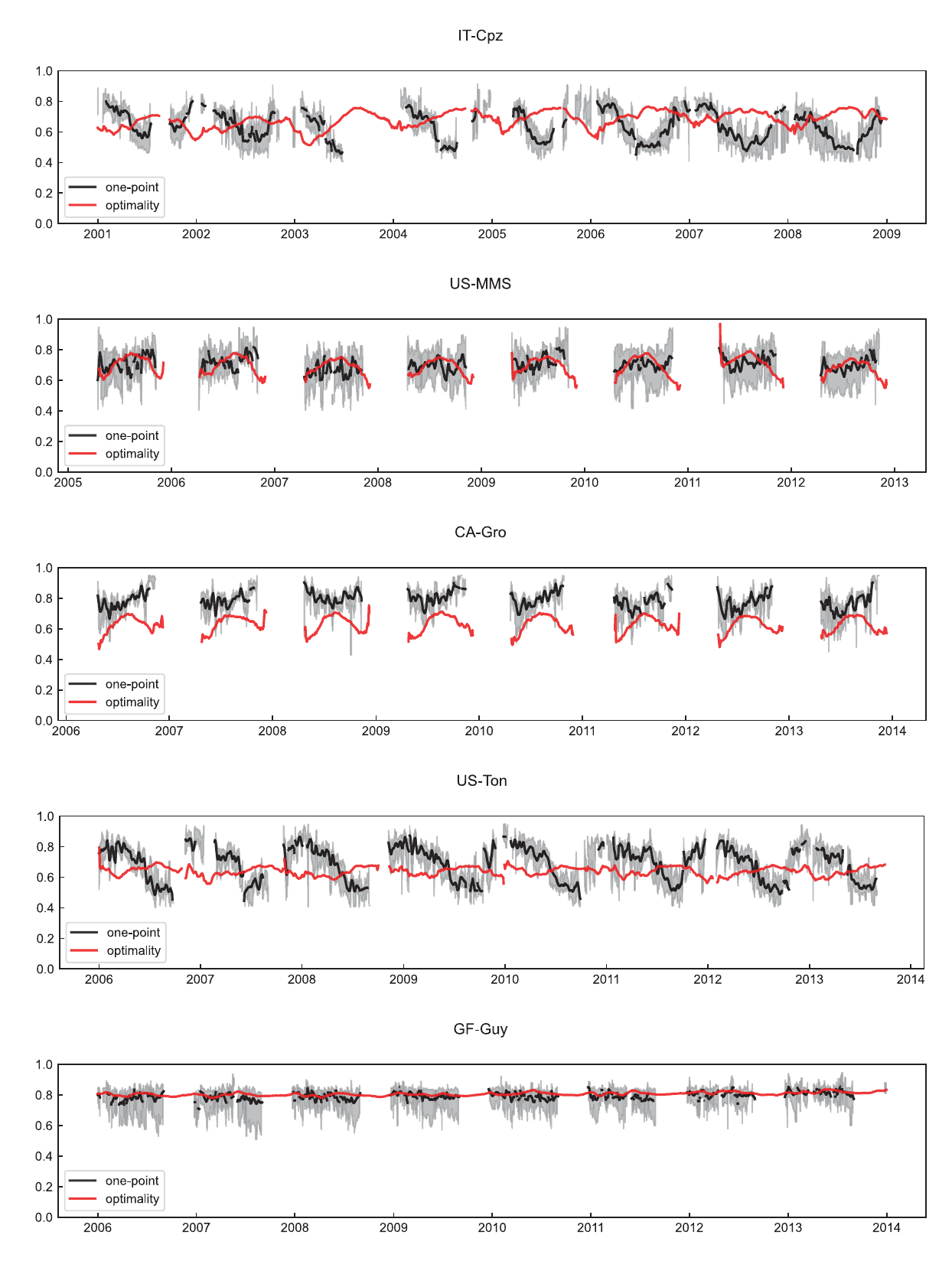}
    \caption{Time series of \X{} derived from ensemble one-point method and optimality theory for 5 sample sites.}
    \label{fig:chi_timeseries}
\end{figure}

\clearpage
\section{Supplementary tables}

{
\captionsetup{font=normalsize}
\footnotesize
\setlength{\tabcolsep}{2pt}
\renewcommand{\arraystretch}{1.1}
\setlength{\LTcapwidth}{\textwidth}

\begin{longtable}{T{1.4cm} Q{1.2cm} Q{1.2cm} Q{1.2cm} T{2.1cm} T{2.1cm} T{2.5cm} Q{1.3cm} Q{1.3cm}}
\caption{Information of the 135 eddy covariance sites used in the study. From left to right, columns report latitude and longitude, plant functional types, sources of EC datasets (FLUXNET: FLUXNET2015 dataset, AmeriFlux: AmeriFlux FLUXNET dataset, BASE: AmeriFlux BASE dataset, ICOS: Integrated Carbon Observation System dataset, OzFlux: OzFlux dataset), sources of soil water content data (model SWC: SWC from bucket type model—detailed model method is in ‘metadata.csv’, in-situ: in-situ SWC measurements provided by EC dataset), growing season detection method, critical soil moisture (\SWCcrit) threshold defined by evaporativefraction (EF)-SWC relationship, and the RMSE of the EF-SWC fitting. }\label{tab:summary}\\
\hline
Site & Lat & Lon & PFT & Source & SWC source & GS method & \SWCcrit & RMSE \\
\hline
\endfirsthead

\hline
Site & Lat & Lon & PFT & Source & SWC source & GS method & \SWCcrit & RMSE \\
\hline
\endhead

\hline
\endfoot

\hline
\endlastfoot

AR-Vir & -28.24 & -56.19 & ENF & FLUXNET & model\_SWC & prescribed\_season &  &  \\
AT-Neu & 47.12 & 11.32 & GRA & FLUXNET & in-situ & GPP\_threshold &  &  \\
AU-ASM & -22.28 & 133.25 & SAV & OzFlux & in-situ & GPP\_threshold & 0.052 & 0.021 \\
AU-Ade & -13.08 & 131.12 & WSA & FLUXNET & in-situ & GPP\_threshold &  &  \\
AU-Cpr & -34.00 & 140.59 & SAV & OzFlux & in-situ & GPP\_threshold & 0.084 & 0.013 \\
AU-Cum & -33.62 & 150.72 & EBF & OzFlux & in-situ & prescribed\_season & 0.167 & 0.010 \\
AU-DaP & -14.06 & 131.32 & GRA & FLUXNET & in-situ & GPP\_threshold &  &  \\
AU-DaS & -14.16 & 131.39 & SAV & FLUXNET & in-situ & GPP\_threshold & 0.038 & 0.006 \\
AU-Dry & -15.26 & 132.37 & SAV & FLUXNET & in-situ & GPP\_threshold & 0.062 & 0.004 \\
AU-Emr & -23.86 & 148.47 & GRA & FLUXNET & in-situ & GPP\_threshold & 0.186 & 0.009 \\
AU-GWW & -30.19 & 120.65 & SAV & OzFlux & in-situ & GPP\_threshold & 0.286 & 0.006 \\
AU-Gin & -31.38 & 115.71 & WSA & OzFlux & in-situ & GPP\_threshold & 0.042 & 0.006 \\
AU-How & -12.49 & 131.15 & WSA & FLUXNET & in-situ & GPP\_threshold & 0.125 & 0.005 \\
AU-Lox & -34.47 & 140.66 & DBF & FLUXNET & in-situ & logistic &  &  \\
AU-RDF & -14.56 & 132.48 & WSA & FLUXNET & in-situ & GPP\_threshold &  &  \\
AU-Rig & -36.65 & 145.58 & GRA & FLUXNET & in-situ & GPP\_threshold & 0.259 & 0.009 \\
AU-Rob & -17.12 & 145.63 & EBF & FLUXNET & in-situ & prescribed\_season &  &  \\
AU-Stp & -17.15 & 133.35 & GRA & FLUXNET & in-situ & GPP\_threshold &  &  \\
AU-Tum & -35.66 & 148.15 & EBF & FLUXNET & in-situ & logistic &  &  \\
AU-Wac & -37.43 & 145.19 & EBF & FLUXNET & in-situ & logistic &  &  \\
AU-Whr & -36.67 & 145.03 & EBF & OzFlux & in-situ & logistic & 0.247 & 0.009 \\
AU-Wom & -37.42 & 144.09 & EBF & OzFlux & in-situ & logistic & 0.142 & 0.017 \\
AU-Ync & -34.99 & 146.29 & GRA & FLUXNET & in-situ & GPP\_threshold & 0.091 & 0.007 \\
BE-Bra & 51.31 & 4.52 & MF & FLUXNET & model\_SWC & logistic &  &  \\
BE-Vie & 50.30 & 6.00 & MF & FLUXNET & in-situ & logistic &  &  \\
CA-Ca2 & 49.87 & -125.29 & ENF & BASE & in-situ & logistic & 0.071 & 0.008 \\
CA-Ca3 & 49.53 & -124.90 & ENF & BASE & in-situ & logistic & 0.110 & 0.006 \\
CA-Cbo & 44.32 & -79.93 & DBF & AmeriFlux & in-situ & logistic &  &  \\
CA-Gro & 48.22 & -82.16 & MF & FLUXNET & in-situ & logistic &  &  \\
CA-Let & 49.71 & -112.94 & GRA & BASE & in-situ & GPP\_threshold & 0.366 & 0.014 \\
CA-Man & 55.88 & -98.48 & ENF & FLUXNET & model\_SWC & logistic &  &  \\
CA-NS1 & 55.88 & -98.48 & ENF & FLUXNET & in-situ & logistic &  &  \\
CA-NS2 & 55.91 & -98.52 & ENF & FLUXNET & model\_SWC & logistic &  &  \\
CA-NS3 & 55.91 & -98.38 & ENF & FLUXNET & in-situ & logistic &  &  \\
CA-NS4 & 55.91 & -98.38 & ENF & FLUXNET & model\_SWC & logistic &  &  \\
CA-NS5 & 55.86 & -98.48 & ENF & FLUXNET & model\_SWC & logistic &  &  \\
CA-NS6 & 55.92 & -98.96 & OSH & FLUXNET & in-situ & GPP\_threshold &  &  \\
CA-Oas & 53.63 & -106.20 & DBF & FLUXNET & in-situ & logistic & 0.288 & 0.011 \\
CA-Ojp & 53.92 & -104.69 & ENF & BASE & in-situ & logistic &  &  \\
CA-Qfo & 49.69 & -74.34 & ENF & FLUXNET & in-situ & logistic &  &  \\
CA-SF1 & 54.48 & -105.82 & ENF & FLUXNET & in-situ & logistic &  &  \\
CA-SF2 & 54.25 & -105.88 & ENF & FLUXNET & in-situ & logistic &  &  \\
CA-TP1 & 42.66 & -80.56 & ENF & BASE & in-situ & logistic & 0.101 & 0.020 \\
CA-TP3 & 42.71 & -80.35 & ENF & BASE & in-situ & logistic & 0.073 & 0.021 \\
CA-TP4 & 42.71 & -80.36 & ENF & FLUXNET & in-situ & logistic &  &  \\
CA-TPD & 42.64 & -80.56 & DBF & AmeriFlux & in-situ & logistic &  &  \\
CH-Cha & 47.21 & 8.41 & GRA & FLUXNET & in-situ & GPP\_threshold & 0.500 & 0.007 \\
CH-Dav & 46.82 & 9.86 & ENF & FLUXNET & model\_SWC & logistic &  &  \\
CH-Fru & 47.12 & 8.54 & GRA & FLUXNET & in-situ & GPP\_threshold & 0.227 & 0.005 \\
CH-Oe1 & 47.29 & 7.73 & GRA & FLUXNET & in-situ & GPP\_threshold &  &  \\
CN-Cng & 44.59 & 123.51 & GRA & FLUXNET & model\_SWC & GPP\_threshold &  &  \\
CZ-BK1 & 49.50 & 18.54 & ENF & FLUXNET & in-situ & logistic &  &  \\
CZ-Lnz & 48.68 & 16.95 & MF & ICOS & in-situ & logistic &  &  \\
CZ-RAJ & 49.44 & 16.70 & ENF & ICOS & in-situ & logistic &  &  \\
CZ-Stn & 49.04 & 17.97 & DBF & ICOS & in-situ & logistic & 0.340 & 0.007 \\
DE-Gri & 50.95 & 13.51 & GRA & FLUXNET & in-situ & GPP\_threshold & 0.239 & 0.010 \\
DE-Hai & 51.08 & 10.45 & DBF & FLUXNET & in-situ & logistic & 0.256 & 0.012 \\
DE-Lkb & 49.10 & 13.30 & ENF & FLUXNET & in-situ & logistic &  &  \\
DE-Lnf & 51.33 & 10.37 & DBF & FLUXNET & in-situ & logistic & 0.181 & 0.005 \\
DE-Obe & 50.79 & 13.72 & ENF & FLUXNET & in-situ & logistic &  &  \\
DE-RuR & 50.62 & 6.30 & GRA & FLUXNET & model\_SWC & GPP\_threshold &  &  \\
DE-RuW & 50.50 & 6.33 & ENF & ICOS & in-situ & logistic &  &  \\
DE-Tha & 50.96 & 13.57 & ENF & FLUXNET & in-situ & logistic & 0.094 & 0.010 \\
DK-Sor & 55.49 & 11.64 & DBF & FLUXNET & model\_SWC & logistic & 0.381 & 0.009 \\
ES-Abr & 38.70 & -6.79 & SAV & ICOS & in-situ & GPP\_threshold & 0.223 & 0.007 \\
ES-Agu & 36.94 & -2.03 & OSH & ICOS & in-situ & GPP\_threshold & 0.148 & 0.008 \\
ES-LJu & 36.93 & -2.75 & OSH & FLUXNET & in-situ & GPP\_threshold & 0.263 & 0.006 \\
ES-LM1 & 39.94 & -5.78 & SAV & ICOS & in-situ & GPP\_threshold & 0.117 & 0.008 \\
ES-LM2 & 39.93 & -5.78 & SAV & ICOS & in-situ & GPP\_threshold & 0.134 & 0.006 \\
ES-LgS & 37.10 & -2.97 & OSH & FLUXNET & model\_SWC & GPP\_threshold & 0.481 & 0.003 \\
FI-Hyy & 61.85 & 24.29 & ENF & FLUXNET & in-situ & GPP\_threshold & 0.217 & 0.005 \\
FR-Fon & 48.48 & 2.78 & DBF & FLUXNET & model\_SWC & logistic &  &  \\
FR-Hes & 48.67 & 7.06 & DBF & ICOS & in-situ & logistic & 0.100 & 0.014 \\
FR-LBr & 44.72 & -0.77 & ENF & FLUXNET & model\_SWC & logistic &  &  \\
FR-Pue & 43.74 & 3.60 & EBF & FLUXNET & model\_SWC & GPP\_threshold & 0.850 & 0.014 \\
FR-Tou & 43.57 & 1.37 & GRA & ICOS & in-situ & GPP\_threshold & 0.143 & 0.009 \\
IL-Yat & 31.35 & 35.05 & ENF & ICOS & in-situ & GPP\_threshold & 0.243 & 0.004 \\
IT-CA1 & 42.38 & 12.03 & DBF & FLUXNET & in-situ & logistic & 0.347 & 0.014 \\
IT-CA3 & 42.38 & 12.02 & DBF & FLUXNET & in-situ & logistic & 0.107 & 0.006 \\
IT-Col & 41.85 & 13.59 & DBF & FLUXNET & model\_SWC & logistic &  &  \\
IT-Cpz & 41.71 & 12.38 & EBF & FLUXNET & in-situ & logistic & 0.125 & 0.008 \\
IT-Isp & 45.81 & 8.63 & DBF & FLUXNET & in-situ & logistic &  &  \\
IT-Lav & 45.96 & 11.28 & ENF & FLUXNET & model\_SWC & logistic & 0.889 & 0.005 \\
IT-Lsn & 45.74 & 12.75 & OSH & ICOS & in-situ & GPP\_threshold & 0.308 & 0.002 \\
IT-MBo & 46.01 & 11.05 & GRA & FLUXNET & model\_SWC & GPP\_threshold &  &  \\
IT-Noe & 40.61 & 8.15 & CSH & FLUXNET & in-situ & GPP\_threshold & 0.233 & 0.005 \\
IT-PT1 & 45.20 & 9.06 & DBF & FLUXNET & in-situ & logistic & 0.193 & 0.010 \\
IT-Ren & 46.59 & 11.43 & ENF & FLUXNET & in-situ & logistic &  &  \\
IT-Ro1 & 42.41 & 11.93 & DBF & FLUXNET & in-situ & prescribed\_season & 0.372 & 0.025 \\
IT-Ro2 & 42.39 & 11.92 & DBF & FLUXNET & in-situ & logistic & 0.146 & 0.032 \\
IT-SRo & 43.73 & 10.28 & ENF & FLUXNET & model\_SWC & logistic & 0.865 & 0.008 \\
IT-Tor & 45.84 & 7.58 & GRA & FLUXNET & in-situ & GPP\_threshold &  &  \\
MX-Tes & 27.84 & -109.30 & DBF & AmeriFlux & in-situ & GPP\_threshold & 0.649 & 0.037 \\
NL-Loo & 52.17 & 5.74 & ENF & FLUXNET & in-situ & logistic & 0.042 & 0.008 \\
RU-Fy2 & 56.45 & 32.90 & ENF & ICOS & in-situ & logistic &  &  \\
RU-Fyo & 56.46 & 32.92 & ENF & FLUXNET & model\_SWC & logistic & 0.754 & 0.014 \\
SE-Htm & 56.10 & 13.42 & ENF & ICOS & in-situ & logistic &  &  \\
SE-Nor & 60.09 & 17.48 & ENF & ICOS & in-situ & logistic & 0.084 & 0.008 \\
US-ARb & 35.55 & -98.04 & GRA & FLUXNET & in-situ & GPP\_threshold &  &  \\
US-ARc & 35.55 & -98.04 & GRA & FLUXNET & in-situ & GPP\_threshold & 0.201 & 0.009 \\
US-Bar & 44.06 & -71.29 & DBF & BASE & in-situ & logistic &  &  \\
US-Blo & 38.90 & -120.63 & ENF & FLUXNET & in-situ & logistic &  &  \\
US-Dk1 & 35.97 & -79.09 & GRA & BASE & in-situ & GPP\_threshold & 0.197 & 0.009 \\
US-Dk2 & 35.97 & -79.10 & DBF & BASE & in-situ & logistic & 0.259 & 0.014 \\
US-Dk3 & 35.98 & -79.09 & ENF & BASE & in-situ & logistic & 0.210 & 0.007 \\
US-Fmf & 35.14 & -111.73 & ENF & BASE & in-situ & logistic & 0.294 & 0.012 \\
US-Fuf & 35.09 & -111.76 & ENF & BASE & in-situ & logistic & 0.197 & 0.003 \\
US-Fwf & 35.45 & -111.77 & GRA & BASE & in-situ & GPP\_threshold &  &  \\
US-GLE & 41.37 & -106.24 & ENF & AmeriFlux & in-situ & logistic &  &  \\
US-Ha1 & 42.54 & -72.17 & DBF & AmeriFlux & model\_SWC & logistic &  &  \\
US-IB2 & 41.84 & -88.24 & GRA & FLUXNET & in-situ & GPP\_threshold & 0.149 & 0.005 \\
US-KLS & 38.77 & -97.57 & GRA & AmeriFlux & in-situ & GPP\_threshold &  &  \\
US-KS2 & 28.61 & -80.67 & CSH & FLUXNET & in-situ & logistic & 0.039 & 0.008 \\
US-MMS & 39.32 & -86.41 & DBF & AmeriFlux & in-situ & logistic & 0.330 & 0.008 \\
US-MOz & 38.74 & -92.20 & DBF & AmeriFlux & in-situ & logistic & 0.326 & 0.020 \\
US-Me2 & 44.45 & -121.56 & ENF & AmeriFlux & in-situ & logistic & 0.111 & 0.009 \\
US-Me3 & 44.32 & -121.61 & ENF & FLUXNET & in-situ & logistic & 0.075 & 0.006 \\
US-Me5 & 44.44 & -121.57 & ENF & FLUXNET & in-situ & logistic &  &  \\
US-Me6 & 44.32 & -121.61 & ENF & BASE & in-situ & logistic & 0.099 & 0.011 \\
US-NC2 & 35.80 & -76.67 & ENF & BASE & in-situ & logistic & 0.132 & 0.006 \\
US-NR1 & 40.03 & -105.55 & ENF & BASE & in-situ & logistic & 0.093 & 0.007 \\
US-Oho & 41.55 & -83.84 & DBF & FLUXNET & in-situ & logistic &  &  \\
US-PFa & 45.95 & -90.27 & MF & FLUXNET & model\_SWC & logistic & 0.223 & 0.012 \\
US-Rms & 43.06 & -116.75 & CSH & AmeriFlux & in-situ & GPP\_threshold & 0.069 & 0.010 \\
US-Ton & 38.43 & -120.97 & WSA & FLUXNET & in-situ & GPP\_threshold & 0.147 & 0.010 \\
US-UMB & 45.56 & -84.71 & DBF & FLUXNET & model\_SWC & logistic & 0.569 & 0.012 \\
US-UMd & 45.56 & -84.70 & DBF & FLUXNET & in-situ & logistic &  &  \\
US-Var & 38.41 & -120.95 & GRA & FLUXNET & model\_SWC & GPP\_threshold & 0.690 & 0.013 \\
US-WCr & 45.81 & -90.08 & DBF & FLUXNET & in-situ & logistic &  &  \\
US-Wi3 & 46.63 & -91.10 & DBF & FLUXNET & model\_SWC & logistic &  &  \\
US-Wi4 & 46.74 & -91.17 & ENF & FLUXNET & model\_SWC & logistic &  &  \\
US-Wi6 & 46.62 & -91.30 & OSH & FLUXNET & model\_SWC & logistic &  &  \\
US-Wi9 & 46.74 & -91.07 & ENF & FLUXNET & model\_SWC & prescribed\_season &  &  \\
US-xBR & 44.06 & -71.29 & DBF & AmeriFlux & in-situ & logistic &  &  \\
ZM-Mon & -15.44 & 23.25 & DBF & FLUXNET & in-situ & logistic &  &  \\
\bottomrule
\end{longtable}
}

\normalsize
\begin{table}[pos=!htbp]
\centering
\renewcommand{\arraystretch}{1.}
\setlength{\tabcolsep}{8pt}
\caption{Biochemical parameters used in the Farquhar photosynthesis model and their temperature response parameters.}
\label{tab:temp_response_params}
\begin{tabular}{lccccl}
\hline
Parameter & $\Delta H_a$ & Value at 25$^\circ$C & $\Delta H_d$ & $\Delta S$ & Reference \\
\hline
$K_c$         & 79{,}430 & 404.9  & --      & --  & Bernacchi et al.\ (2001, 2003) \\
$\Gamma^*$    & 37{,}830 & 42.75  & --      & --  & -- \\
$R_d$         & 46{,}390 & --     & --      & --  & -- \\
\Vcmaxst   & 72{,}000 & --     & 200{,}000 & 641 & Kattge \& Knorr (2007) \\
\hline
\end{tabular}
\end{table}


\bibliographystyle{cas-model2-names}
\bibliography{references}